\documentclass[a4paper,11pt,english,dvipsnames]{article}
\usepackage[english]{babel}

\usepackage[letterpaper,top=2cm,bottom=3cm,left=3cm,right=3cm,marginparwidth=1.75cm]{geometry}

\usepackage[normalem]{ulem}
\usepackage{amscd,amsfonts,amsmath,amssymb,amsthm,bbm,bm,latexsym,mathrsfs}
\usepackage{graphicx}
\usepackage{enumerate}
\usepackage{natbib}
\usepackage[colorlinks=true, allcolors=blue]{hyperref}
\usepackage{verbatim}
\usepackage{setspace}
\usepackage{multirow}

\usepackage{epsfig,epstopdf,graphics,graphicx,subfigure,longtable}
\graphicspath{{./figures/}}
\usepackage{tkz-berge}

\newtheorem*{proposition*}{Proposition}
\newtheorem{lemma}{Lemma}[]
\newtheorem{proposition}{Proposition}[]
\newtheorem{corollary}{Corollary}[]
\newtheorem{definition}{Definition}[]

\theoremstyle{remark}
\newtheorem{rem}{Remark}
\newtheorem*{rem*}{Remark}

\theoremstyle{remark}

\theoremstyle{plain}

\title{Generalised Autoregressive Gamma Processes\thanks{We thank the participants of the CFE-CMStat Meeting (Berlin, December 2026), the Virtual Time Series Seminar (London, November 2026), and the Score-driven and Nonlinear Time Series Models Workshop at Ca’ Foscari University (Venice, May 2026) for their valuable comments.}}
\author{
Federico Bassetti\thanks{Polytechnic University of Milan, Italy.
\color{blue}\texttt{f.bassetti@polimi.it}}
\and
Roberto Casarin\thanks{Ca' Foscari University of Venice, Italy.
\color{blue}\texttt{r.casarin@unive.it}
}
\and
Antonio Peruzzi\thanks{Ca' Foscari University of Venice, Italy.
\color{blue}\texttt{antonio.peruzzi@unive.it}
}}
\begin{document}
\maketitle

\begin{abstract}
A new class of autoregressive gamma processes is introduced based on Generalised Poisson mixtures of gamma variables. The model is both flexible and parsimonious, yet still tractable, and includes the standard autoregressive gamma as a special case. In the literature, mixture truncation has been employed to approximate the gamma autoregressive likelihood. This paper establishes new optimal truncation results based on exponential concentration bounds. Several other useful properties are derived, including stationarity, a thinning representation, a continuous-time limit, and the conditional Laplace function in an exponentially affine form. This demonstrates that the process can be easily employed for modelling, forecasting, and inference purposes in various fields, particularly in economics, insurance, and finance. Exact stochastic filtering and smoothing results for commonly used gamma state-space models, such as stochastic duration, stochastic volatility, and stochastic counts, are extended to our class of Generalised gamma state-space models, thereby providing additional inference tools. Simulated data illustrations and realised and stochastic volatility applications are developed to study the prediction ability of the new process. 
\end{abstract}

\section{Introduction}
In time series analysis, gamma processes have been employed to model positive-valued variables in various fields including climate science \citep{tol1997autoregressive,BlaauwChristen2011},  hydrology \citep{fernandez1986periodic,fernandez1990gamma,Duca2019}, meteorology \citep{CAPORIN20123459,HARVEY202033}, operations research \citep{tomanova2021clustering}, insurance \citep{YounAhn28052023}, and finance \citep{bauwens2004comparison,Gourieroux2006,luca2008time,le2010discrete,corsi2013realizing,blasques2024zero,Creal2013,majewski2015smile,creal2015estimation,creal2017class,Bormetti01102020}. Their flexibility comes from the ability of the Gamma distribution to capture positive, skewed data while preserving analytical tractability. In this paper, we focus on autoregressive constructions and their stochastic modelling applications, including some commonly used state space models.

The introduction of Gamma autoregressive processes dates back to the seminal work of \citet{GaverLewis1980}, who used an additive difference equation to construct a first-order Markov process with Gamma stationary marginals. The additive structure makes the process not tractable. \citet{Lawrance1982} further investigated the probabilistic properties of this model, including characterising its innovation distribution as a compound Poisson process. In a short note, \cite{walker2000note} provided a direct representation in terms of latent variables and density functions. Gamma processes can be obtained as a discrete-time version of Ornstein-Uhlenbeck processes driven by Gamma Lévy subordinators \citep[e.g., see][]{BarndorffNielsenShephard2001,BarndorffNielsenShephard2003}. Alternative autoregressive constructions preserving Gamma marginals include \citet{McKenzie1982,LewisMcKenzieHugus1989}, who defined a multiplicative autoregressive process with a Gamma stationary distribution. \citet{Sim1990} proposed an alternative class of first-order Gamma autoregressive processes based on a different dependence mechanism with Gamma marginal distributions. In this paper, we build on the autoregressive gamma (ARG) process proposed by \cite{Gourieroux2006}. Their construction uses a compound Poisson process representation, corresponding to the thinning construction given in \cite{sim1990first,sim1994modelling} and the state-space constructions in \cite{pitt2002constructing}. The continuous--time limit of the ARGs is a square root mean-reverting diffusion \citep{Gourieroux2006}. ARGs share Gamma stationary marginals and geometrically
decaying autocorrelations with other processes, but they have a non-central gamma transition kernel.  Because of this transition kernel, ARGs have a tractable stochastic representation and various analytical properties, making them appealing for a wide range of time series applications. More explicitly,  a process $(X_t)_{t\geq 0}$ is a ARG$(1)$, if its transition kernel is $f_{X_{t+1}|X_t}(x_{t+1}|x_t)
=
f_{\mathcal{NG}a}(x_{t+1};\nu,\beta x_t,c)$, where the 
\begin{equation}\label{def.non-central-gamma-density}
f_{\mathcal{NG}a}(x;\nu,\theta,c)
=
\sum_{z=0}^{\infty}
f_{\mathcal{G}a}(x;\nu+z,c)
g_{\mathcal P}(z;\theta)
\qquad (\nu,\theta,c>0)
\end{equation}
denotes the density of a non-central gamma distribution ($\mathcal{NG}a$),  $g_{\mathcal P}$ being a Poisson distribution and $f_{\mathcal{G}a}$ a gamma density (see next section for details). 

In our paper, we extend the ARG class to a new class of processes by replacing the Non-central Gamma transition kernel with 
a newly defined  Generalised Non-central Gamma ($\mathcal{GNG}a$) distribution with tails heavier than those of the $\mathcal{NG}a$. Despite the added flexibility, the resulting  Generalised ARG (GARG) process retains many tractable features of the ARG model, including hierarchical latent representations, linear conditional moments, and an exponentially affine conditional Laplace transform.
 
Our definition of the $\mathcal{GNG}a$ distribution builds on the Poisson mixture representation of the non-central gamma distribution. By replacing a simple Poisson with a Generalised Poisson (GP) as the mixing variable, we obtain the $\mathcal{GNG}a$. The literature includes other generalisations based on gamma mixtures, but they have received little attention, mainly because of their lack of tractability. For example, the Generalised Planck distribution introduced by \cite{nadarajah2006Generalised} is a Generalised gamma distribution that admits a gamma mixture representation with a Lerch mixing distribution, as shown in \cite{pakes2021structural}. The Generalised Planck family offers a flexible model; however, its moment-generating function and moments are expressed in terms of the Lerch zeta function, making them less tractable for statistical modelling. Our gamma mixture model based on GP mixing is more tractable, particularly for building dynamic models, studying their theoretical properties, and providing inference tools. GP can capture overdispersion and excess kurtosis, and has the Poisson as a special case. The GP has been introduced by \cite{ConJai1973}, studied further in \cite{Consul01011985,Consul1986,ConFam1986,ConFam1992,Fam1993} and applied in count time series modelling \citep{ShaMoy2014,CheLee2016,CARALLO20241359}. See \cite{ConFam2006}, ch. 9, for an introduction to GP and their properties, \cite{Con1989} for further details and \cite{FamLee2020} for an up--to--date review.

We exploit the GP's tractability to derive theoretical properties of the GARG process. First, we derive optimal truncation based on exponential Chernoff bounds for our $\mathcal{GNG}a$, which can be used in likelihood-based inference methods for both ARG \citep[e.g., see][]{creal2017class} and GARG models.  Furthermore, we show that GARG can be represented as a mixture of ARGs with a Borel--Tanner mixing distribution. This shows that GARG naturally provides a robust parametric version of the ARG which naturally allows fatter tails while preserving likelihood tractability, and recovers the ARG as a special case. We study the conditional Laplace transform, stationarity and the continuous-time limit of the process. We show how existing results for Gamma state-space models in the literature, e.g., \cite{creal2017class, Bormetti01102020}, extend to this new family of processes, including the conditional likelihood, the marginal transition distribution, and useful equivalent state-space representations. We use these results to derive the filtered and smoothed probabilities, which are useful for inference.

The paper is organised as follows. Section \ref{sec:Gnon-central-gamma} proposes the new $\mathcal{GNG}a$ and studies its properties, including stochastic representations, tail behaviour, and the Laplace transform. Section \ref{Sec:GARG} introduces our new GARG process with a $\mathcal{GNG}a$ conditional distribution, and studies its properties. Section \ref{sec:inf} develops inference for parameters and hidden states. Section \ref{sec:numerical} provides some numerical illustrations on simulated data and realised volatility, and Section \ref{sec:conclusion} concludes.

\section{Generalised non-central gamma}\label{sec:Gnon-central-gamma}

In this section, we introduce the Generalised Non--central Gamma distribution, a natural extension of the Non--central Gamma distribution
obtained by replacing the Poisson mixing distribution with its Generalised Poisson counterpart. We then investigate its main probabilistic and
analytical properties. We derive its moment generating
function and moments, discuss numerical evaluation through truncation of
its infinite mixture representation, and finally establish its
asymptotic tail behaviour.

\subsection{Definition and hierarchical representations}

A random variable $Z$ follows a Generalised Poisson distribution,
denoted by $\mathcal{GP}(\lambda,\theta)$, with parameters
$\theta>0$ and $\lambda\in[0,1)$, if its probability mass function (pmf) is
\begin{equation}
g_{\mathcal{GP}}(z;\lambda,\theta)
=
\frac{\theta}{z!}
(\theta+\lambda z)^{z-1}
e^{-(\theta+\lambda z)},
\qquad
z=0,1,2,\ldots
\end{equation}
Its first two moments are
\begin{equation}\label{mom1&2GP}
\mathbb{E}(Z)=\frac{\theta}{1-\lambda},
\qquad
\mathbb{V}(Z)=\frac{\theta}{(1-\lambda)^3}
\end{equation}
\cite[][Chapter~9]{ConFam2006}. The Generalised Poisson distribution
reduces to the Poisson distribution when $\lambda=0$.
Throughout the paper we denote the Poisson pmf by $g_{\mathcal P}(z;\theta)=g_{\mathcal{GP}}(z;0,\theta)$.

Let $f_{\mathcal{G}a}(x;a,b)$ denote the density of a Gamma distribution
$\mathcal{G}a(a,b)$ with shape parameter $a>0$ and rate parameter
$b>0$, so that $\mathbb E(X)=a/b$
(see also Definitions \ref{distr:gig} and \ref{distr:ncga}).
Replacing the Poisson mixing distribution with a Generalised Poisson
in \eqref{def.non-central-gamma-density}
distribution naturally leads to the following extension.

\begin{definition}
A random variable $X$ follows a
Generalised Non--central Gamma distribution ($\mathcal{GNG}a$),
denoted by
$\mathcal{GNG}a(\nu,\theta,c,\lambda)$,
if its pdf is
\begin{equation}\label{mix:MGAgp}
f_{\mathcal{GNG}a}(x;\nu,\theta,c,\lambda)
=
\sum_{z=0}^{\infty}
f_{\mathcal{G}a}(x;\nu+z,c)
g_{\mathcal{GP}}(z;\lambda,\theta),
\end{equation}
with support $x>0$ and parameters $\nu,\theta,c>0$ and $\lambda\in[0,1)$.
\end{definition}

Clearly,
$\mathcal{GNG}a(\nu,\theta,c,\lambda)$ reduces to
$\mathcal{NG}a(\nu,\theta,c)$ when $\lambda=0$.
The definition immediately yields the equivalent hierarchical representations
\begin{eqnarray}
&&X\mid Z
\sim
\mathcal{G}a(\nu+Z,c),
\qquad
Z
\sim
\mathcal{GP}(\lambda,\theta),\\
&&X
=
U+\sum_{j=1}^{Z}X_j,
\qquad
U\sim\mathcal{G}a(\nu,c),
\qquad
X_j\stackrel{\mathrm{i.i.d.}}{\sim}\mathcal{G}a(1,c),\label{eq:compount}
\end{eqnarray}
with $U$, $(X_j)$ and $Z$ mutually independent.
Besides providing an efficient simulation scheme,
this representation also gives a natural probabilistic interpretation
of the proposed model.

The hierarchical representation above can be further refined by exploiting
the representation of the Generalised Poisson distribution as
a Poisson--Borel--Tanner mixture. A Borel--Tanner distribution, originally introduced in queueing theory \cite[e.g., see][]{Haight1960,liang2009empirical,Ghosh03042023} has pmf
\begin{equation}
g_{\mathcal{BT}}(z;\lambda,n)
=
\frac{n}{z}
\frac{(\lambda z)^{z-n}}{(z-n)!}
e^{-\lambda z},
\qquad
z=n,n+1,\ldots
\end{equation}
with parameters $n\in\mathbb N$ and
$\lambda\in[0,1)$. In the following, it is denoted by $\mathcal{BT}(\lambda,n)$ with
$\mathcal{BT}(\lambda,0)$ denoting the degenerate distribution at $0$. The following hierarchical representation of the $\mathcal{GNG}a$ distribution provides additional insight into its probabilistic structure.

\begin{proposition}[Poisson--Borel--Tanner representation]
\label{prop:mixture}
Suppose that
\begin{equation}\label{prop:compound}
X\mid Z\sim\mathcal{G}a(\nu+Z,c),\qquad
Z\mid N\sim\mathcal{BT}(\lambda,N),\qquad
N\sim\mathcal{P}oi(\theta),
\end{equation}
where where $X$ and $N$ are conditionally independent given 
$Z$.
Then $X\sim\mathcal{GNG}a(\nu,\theta,c,\lambda)$, and its density admits the representation
\begin{equation}
f_{\mathcal{GNG}a}(x;\nu,\theta,c,\lambda)
=
\sum_{n=0}^{\infty}
f_{\mathcal{MG}a}(x;\nu,c,\lambda,n)\,
g_{\mathcal P}(n;\theta),
\end{equation}
where the gamma mixture $\mathcal{MG}a(\nu,c,\lambda,n)$
\begin{equation}
\label{mix:MGA}
f_{\mathcal{MG}a}(x;\nu,c,\lambda,n)
=
\sum_{z=n}^{\infty}
f_{\mathcal{G}a}(x;\nu+z,c)\,
g_{\mathcal{BT}}(z;\lambda,n)
\end{equation}
is the conditional density of $X$ given $N=n$.
\end{proposition}
The representation in Eq. \ref{prop:compound} provides a natural stochastic simulation method for generating random numbers from the $\mathcal{GNG}a$ and is useful for deriving distributional properties. The proposition shows that $\mathcal{GNG}a$ can be viewed as a two-stage Gamma mixture, where the additional Borel--Tanner layer adds flexibility controlled by the tail parameter $\lambda$.  This suggests that $\mathcal{GNG}a$ can serve as a likelihood-robustification mechanism for $\mathcal{NG}a$ based on distribution mixtures.

\subsection{Moment generating function and moments}

The moment generating function (mgf) of the $\mathcal{GNG}a$ distribution can be expressed
in terms of the Lambert $W$ function
\citep[e.g., see][]{corless1996lambert},
defined implicitly by
\[
W(v)\exp(W(v))=v.
\]
Throughout the paper we use the principal branch $W_0$ of the Lambert
$W$ function, together with the standard condition
$z>-1/e$, ensuring that the mgf is well defined.
Although the Lambert $W$ function cannot be expressed in elementary
terms, it is implemented in all major scientific computing environments
and several of its analytical properties are well understood
\citep[e.g., see][]{mezo2022lambert}.
\begin{proposition}[Moment generating function]
\label{prop:moments1}
Let $X\sim\mathcal{GNG}a(\nu,\theta,c,\lambda)$ with $\lambda \in (0,1)$.
The mgf of $X$, for
$u<c(1-\lambda\exp(1-\lambda))$, is
\begin{equation}
   M_{X}(u)=\varphi(u;\nu,c)\exp\!\left(
   -\frac{\theta}{\lambda}
   \bigl(W(-\lambda e^{-\lambda}\varphi(u;1,c))+\lambda\bigr)
   \right),
\end{equation}
where
$\varphi(u;a,b)=(b/(b-u))^{a}$.
Moreover, as $\lambda\to0$,
\[
M_X(u)\longrightarrow
\varphi(u;\nu,c)
\exp\bigl(-\theta(1-\varphi(u;1,c))\bigr),
\]
which is the mgf of the Non--central Gamma distribution
$\mathcal{NG}a(\nu,\theta,c)$.
\end{proposition}
The explicit expression of the mgf allows us to derive recursive expressions for the moments of the $\mathcal{GNG}a$ distribution.

\begin{proposition}[Moments]
\label{prop:moments2}

Let $X\sim\mathcal{GNG}a(\nu,\theta,c,\lambda)$.
The following statements hold.

\begin{itemize}

\item[(i)]
The $k$th non--central moment is
\[
\mu_{X}^{(k)}
=
\frac{1}{c^k}
\sum_{j=0}^{k}
S_1(k,j)\,
\xi(j;\theta,\lambda),
\]
where $S_1(k,j)$ denotes the unsigned Stirling numbers of the first kind
\citep[][p.~822]{abramowitz1972handbook} and
\[
\xi(j;\theta,\lambda)
=
\sum_{\ell=0}^{j}{j\choose \ell}
\mu^{(\ell)}
\nu^{\,j-\ell},
\]
with $\mu^{(\ell)}=\mathbb E(Z^\ell)$ the $\ell$th non--central moment
of a GP random variable
\citep{Con1989}.

\item[(ii)]
The moments satisfy the recursion
\[
\mu_{X}^{(k)}
=
\frac{k-1}{c}\mu_{X}^{(k-1)}
+
\frac{1}{c^k}
\sum_{j=0}^{k-1}
S_1(k-1,j)\,
\xi(j+1;\theta,\lambda),
\]
where $\xi(j;\theta,\lambda)$ satisfies
\[
(1-\lambda)\xi(j;\theta,\lambda)
=
((1-\lambda)\nu+\theta)\xi(j-1;\theta,\lambda)
+
\theta
\frac{\partial\xi(j-1;\theta,\lambda)}{\partial\theta}
+
\lambda
\frac{\partial\xi(j-1;\theta,\lambda)}{\partial\lambda},
\]
with initial condition
$\xi(0;\theta,\lambda)=1$.

\end{itemize}

\end{proposition}

As an immediate consequence, explicit expressions for the mean,
variance and dispersion index are readily obtained.

\begin{corollary}
\label{cor:moments}

Let $X\sim\mathcal{GNG}a(\nu,\theta,c,\lambda)$.
Then
\begin{align}
\mathbb{E}(X)
&=
\frac{\nu}{c}
+
\frac{\theta}{c(1-\lambda)},
\quad
\mathbb{V}(X)
=
\frac{\nu}{c^2}
+
\frac{\theta}{c^2(1-\lambda)}
+
\frac{\theta}{c^2(1-\lambda)^3},
\\
\mathbb{D}(X)
&=
\frac{\mathbb V(X)}{\mathbb E(X)}
=
\frac{1}{c}
\left(
1+
\frac{\theta}
{(1-\lambda)^2(\nu(1-\lambda)+\theta)}
\right).
\end{align}

\end{corollary}
The parameter $\theta$ primarily controls the location of
the distribution through the mean, whereas $\lambda$ governs the
additional variability introduced by the Generalised Poisson mixing.
According to the dispersion index, the distribution is over--dispersed
whenever $c<1$. Alternatively, in terms of the squared coefficient of
variation, over--dispersion occurs whenever $\mathbb V(X)>\mathbb E(X)^2$, which is equivalent to $
\theta^2(1-\lambda)
+\theta\bigl((1-\lambda)^2(2\nu-1)-1\bigr)
+\nu(\nu-1)(1-\lambda)^3<0$. This condition is satisfied for some values of $\theta$ whenever
$(1-\lambda)^4
-
2(2\nu-1)(1-\lambda)^2
+
1>0$, which is implied by $\nu<1$.

These effects are illustrated in the top panels of
Figures~\ref{fig:mixtureGP} and \ref{fig:mixtureBT}. Increasing $\lambda$ spreads the distribution and results in a heavier right tail of the Gamma mixture distribution,
whereas increasing $\theta$ shifts the probability mass towards larger
values. In the alternative Borel--Tanner representation, a similar role
is played by the parameter $N$. Indeed, the first two conditional
moments of $X\mid N=n$ are
\begin{align}
\mathbb{E}(X|N=n)
&=
\frac{\nu}{c}
+
\frac{n}{c(1-\lambda)},\quad
\mathbb{V}(X|N=n)
=
\frac{\nu}{c^2}
+
\frac{n}{c^2(1-\lambda)}
\left(
1+\frac{\lambda}{(1-\lambda)^2}
\right),
\\
\mathbb{D}(X|N=n)
&=
\frac{1}{c}
\left(
1+
\frac{n\lambda}
{(1-\lambda)^2(\nu(1-\lambda)+n)}
\right),
\end{align}
showing that the conditional distribution is likewise
over--dispersed whenever $c<1$.

\subsection{Finite mixture approximations and tail asymptotics}

The densities of the $\mathcal{GNG}a$ and $\mathcal{M}G a$
distributions are defined through the infinite mixture
representations \eqref{mix:MGAgp} and \eqref{mix:MGA}. In practice,
these series must be truncated after a finite number of terms.
The following concentration inequalities provide explicit upper bounds
for the truncation error and yield a principled criterion for selecting
the truncation level.

\begin{proposition}\label{prop:bound} 
Let $Z\sim\mathcal{BT}(\lambda,n)$ and
$X\sim\mathcal{GP}(\lambda,\theta)$, with $0<\lambda<1$.
Set $u(t)=-\gamma e^{t}$, $\gamma=\lambda e^{-\lambda}$ and
$\bar t=\lambda-\log(\lambda)-1$.
Then the following exponential upper bounds are obtained for the right
tails of $Z$ and $X$.
\begin{enumerate}[i)]
\item For $R>n/(1-\lambda)$, let $v(t)=-n\log(\lambda)+n\log (-W(u(t)))-Rt$, then
$$\mathbb{P}(Z>R)
\le
\inf_{0\le t\le\bar t}
e^{v(t)}=
e^{
(R-n)\log\left(\frac{\lambda}{1-n/R}\right)
+R(1-\lambda)-n}.$$

For $R\le n/(1-\lambda)$ the minimum over $0\le t\le\bar t$
is attained at $t=0$, yielding the trivial bound $\mathbb{P}(Z>R)\le1$.
\item
For $R>\theta/(1-\lambda)$, let
$c_R=R/(R+\theta/\lambda)=\lambda R/(\lambda R+\theta)$ and $v(t)=-\theta/\lambda (W(u(t))+\lambda)-Rt$. Then
$$\mathbb{P}(X>R)
\le
\inf_{0\le t\le\bar t}
e^{v(t)}
=
e^{
R-\theta
+
R\log\left(\frac{\gamma}{c_R}\right)
}.$$
For $R\le\theta/(1-\lambda)$, the minimum over $0\le t\le\bar t$
is attained at $t=0$, yielding the trivial bound $\mathbb{P}(X>R)\le1$.

\end{enumerate}
\end{proposition}

For a prescribed error probability $\alpha$, the  truncation level can be determined by solving 
\begin{equation}\label{opt.eq.BT}
\log\alpha
=(R-n)\log\left(\frac{\lambda}{1-n/R}\right)
+R(1-\lambda)-n,
\end{equation}
for the Borel--Tanner mixing,
and \begin{equation}\label{opt.eq.GP}
\log\alpha
= R-\theta +R\log\left(\frac{\gamma}{c_R}\right),
\end{equation}
with $\gamma = \lambda\exp\{-\lambda\}$ and $c_R = R/(R+\theta/\lambda)$ for the Generalised Poisson mixing.

\begin{rem}\label{rem:boundR}
For large values of $R$, using
$\log(1 + x)\simeq x$ as $x\to0$, approximate analytical
solutions to
\eqref{opt.eq.BT}--\eqref{opt.eq.GP}
are obtained as follows.
\begin{enumerate}[i)]

\item
For the Borel--Tanner mixing,
$R$ approximately solves
$AR^2-BR-n^2=0$, where
$A=1+\log(\lambda)-\lambda<0$ and
$B=n\log(\lambda)+\log(\alpha)$.
Hence
$R_{1,2} \simeq
\left(B\pm\sqrt{B^2+4An^2}\right)/(2A)$,
with the admissible solution satisfying
$R>n/(1-\lambda)$.

\item
For the Generalised Poisson mixing,
$R\simeq
(\log\alpha + \theta - \theta/\lambda)/(1+\log\lambda - \lambda)$,
with $R>\theta/(1-\lambda)$.

\end{enumerate}
The detailed derivation is given in
\ref{AppendixProofSecGNGa} of the Appendix.
\end{rem}

\begin{figure}[p]
    \centering
    \setlength{\tabcolsep}{-2pt}
    \begin{tabular}{cc}    \includegraphics[width=0.49\linewidth,height=105pt]{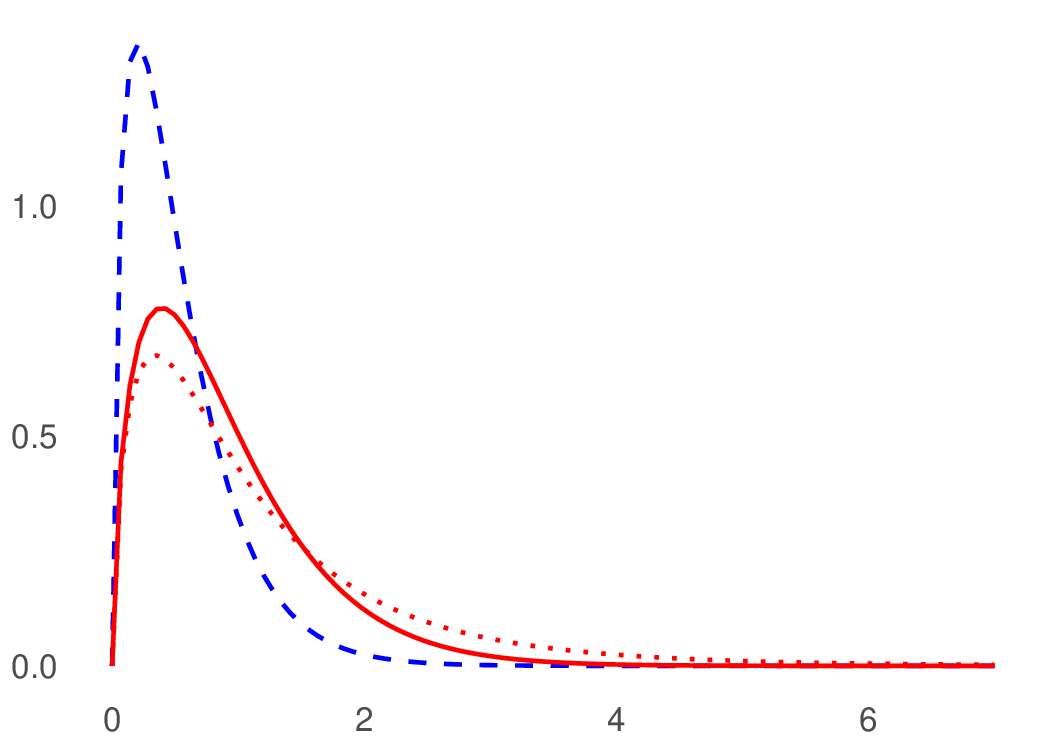}&\includegraphics[width=0.49\linewidth,height=105pt]{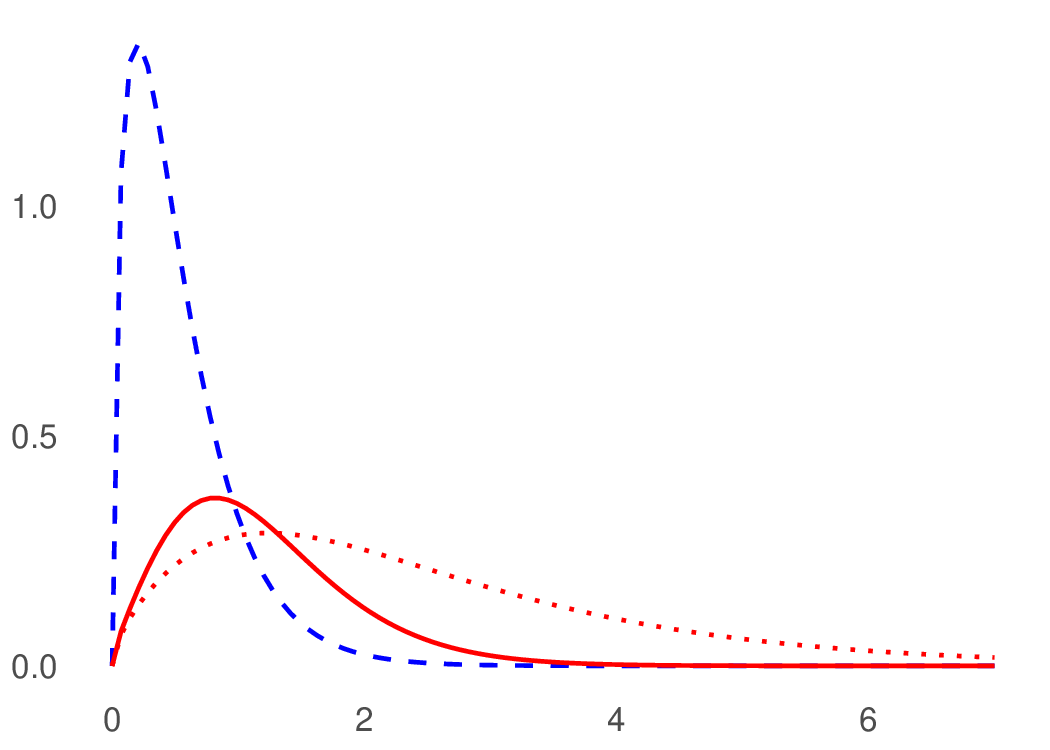}\\
    \includegraphics[width=0.49\linewidth,height=105pt]{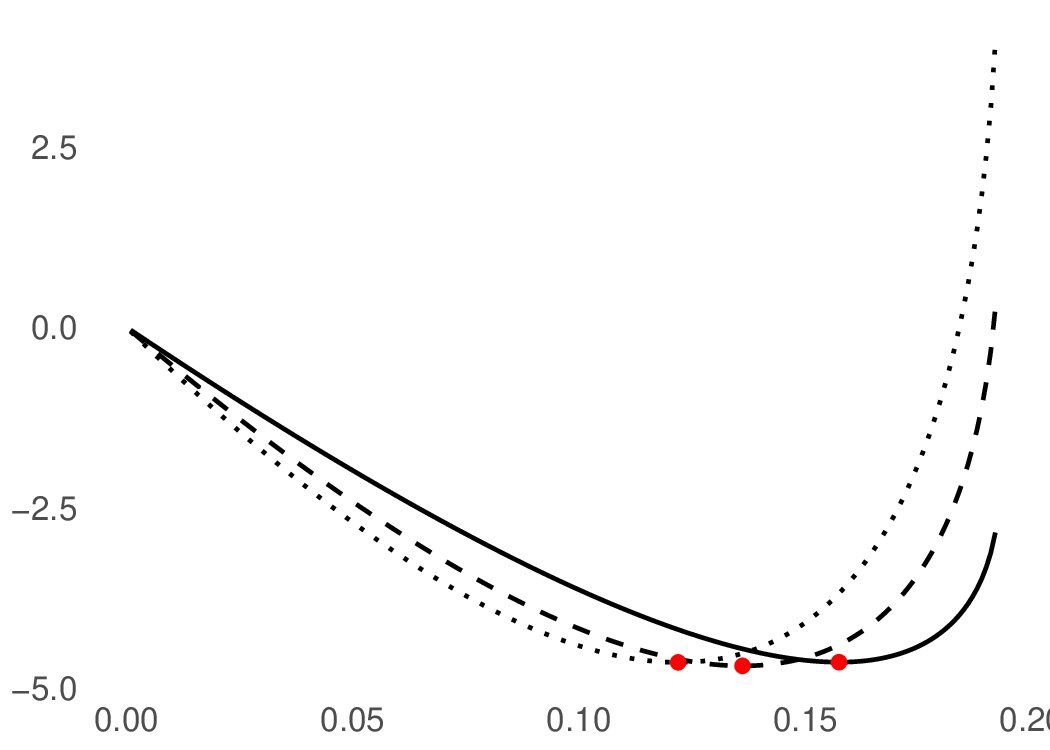}&\includegraphics[width=0.49\linewidth,height=105pt]{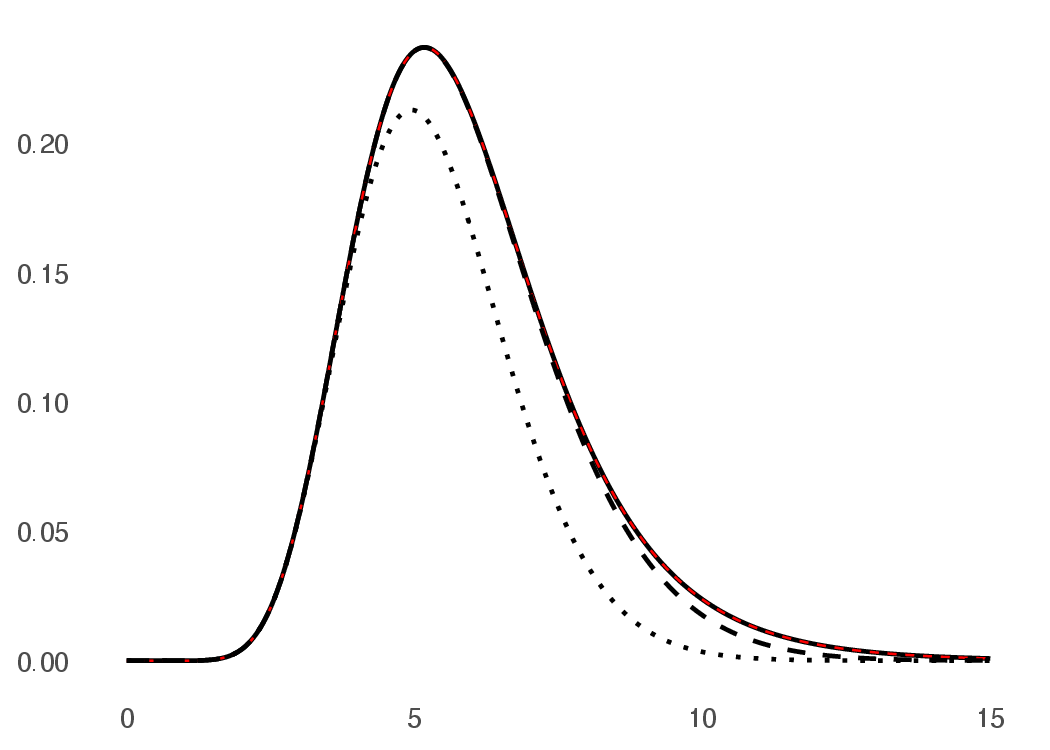}
    \end{tabular}
    \caption{Generalised Poisson Gamma mixture density. Top: $\mathcal{G}a(\nu=1.6,c=3)$ ({\color{blue}\protect\tikz[baseline]{\protect\draw[line width=0.2mm, dashed] (0,.6ex)--++(0.5,0) ;}}) and $\mathcal{GNG}a(\nu=1.6,\theta,c=3,\lambda)$ densities for $\theta=1$ (left plot), $\theta=3$ (right plot) and two dispersion settings $\lambda=0.1$ ({\color{red}\protect\tikz[baseline]{\protect\draw[line width=0.2mm] (0,.6ex)--++(0.5,0) ;}}) and $\lambda=0.7$ ({\color{red}\protect\tikz[baseline]{\protect\draw[line width=0.2mm, dotted] (0,.6ex)--++(0.5,0);}}). Bottom: concentration bound $v(t)$ of Proposition \ref{prop:bound} (left, lines) and optimal bound (left, dots) for probability level $\alpha=10^{-2}$, $\nu=13.8$, $c=3$, $\lambda=0.5$ and $\theta=10$ ({\color{black}\protect\tikz[baseline]{\protect\draw[line width=0.2mm] (0,.6ex)--++(0.5,0) ;}}), $\theta=20$ ({\color{black}\protect\tikz[baseline]{\protect\draw[line width=0.2mm, dashed] (0,.6ex)--++(0.5,0) ;}}), and $\theta=30$ ({\color{black}\protect\tikz[baseline]{\protect\draw[line width=0.2mm, dotted] (0,.6ex)--++(0.5,0) ;}}) and the $\mathcal{GNG}a(\nu=13.8,\theta=10,c=3,\lambda=0.5)$ approximated using the optimal truncation $R=62$  ({\color{black}\protect\tikz[baseline]{\protect\draw[line width=0.2mm, solid] (0,.6ex)--++(0.5,0) ;}}), and three non-optimal truncations: $R=133$ ({\color{red}\protect\tikz[baseline]{\protect\draw[line width=0.2mm, dashed] (0,.6ex)--++(0.5,0) ;}}), $R=13$ ({\color{black}\protect\tikz[baseline]{\protect\draw[line width=0.2mm, dashed] (0,.6ex)--++(0.5,0) ;}}), $R=5$ ({\color{black}\protect\tikz[baseline]{\protect\draw[line width=0.2mm, dotted] (0,.6ex)--++(0.5,0) ;}}).}
    \label{fig:mixtureGP}
\end{figure}

\begin{figure}[p]
    \centering
    \setlength{\tabcolsep}{-2pt}
    \begin{tabular}{cc}    \includegraphics[width=0.49\linewidth,height=105pt]{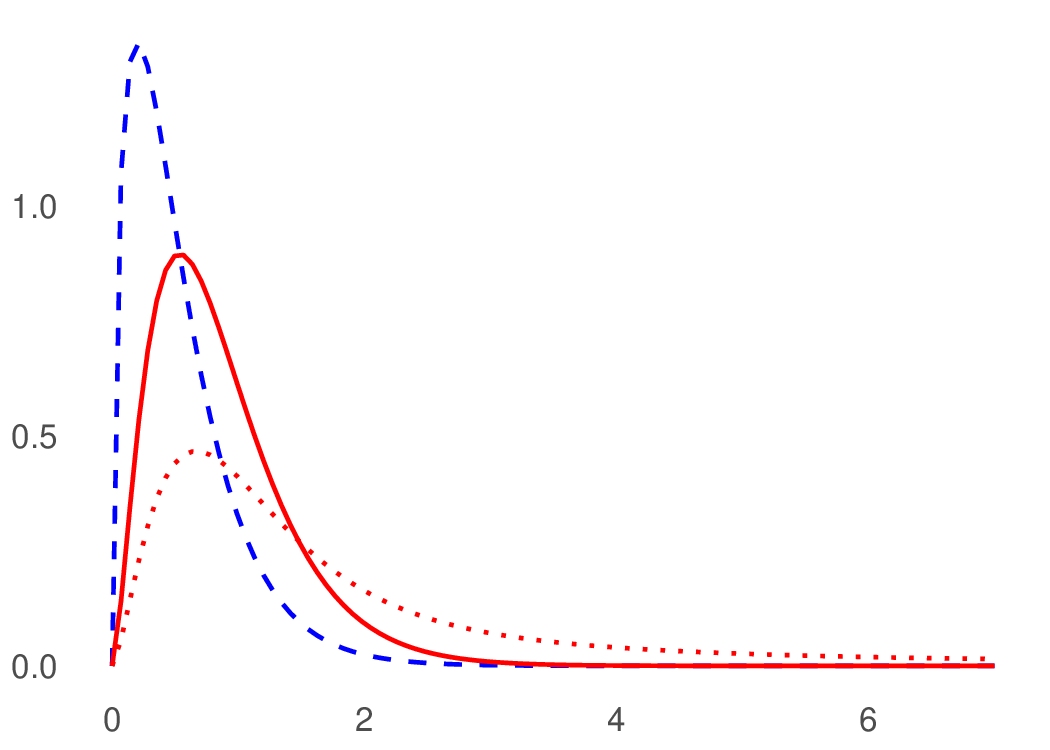}&\includegraphics[width=0.49\linewidth,height=105pt]{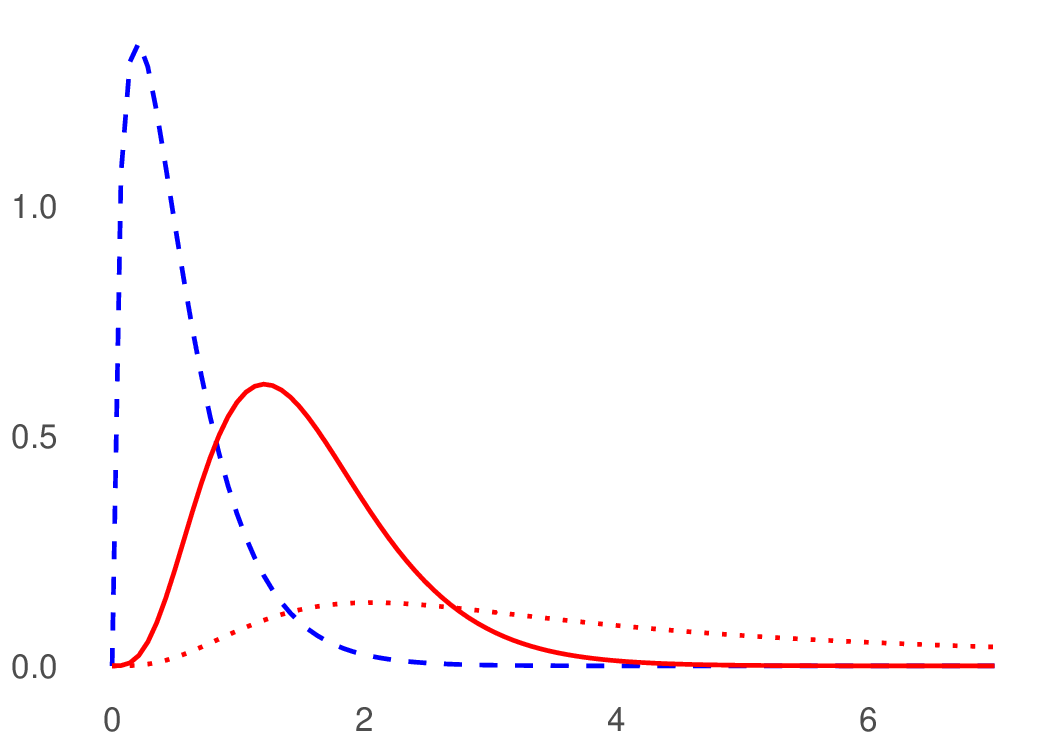}\\
    \includegraphics[width=0.49\linewidth,height=105pt]{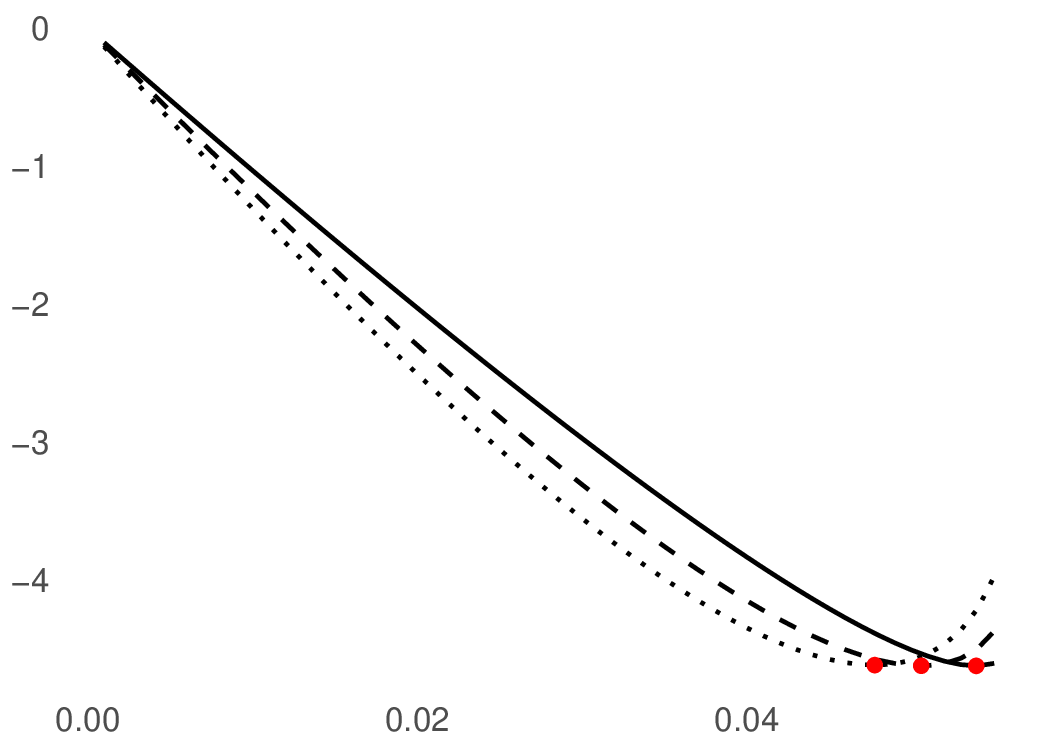}&\includegraphics[width=0.49\linewidth,height=105pt]{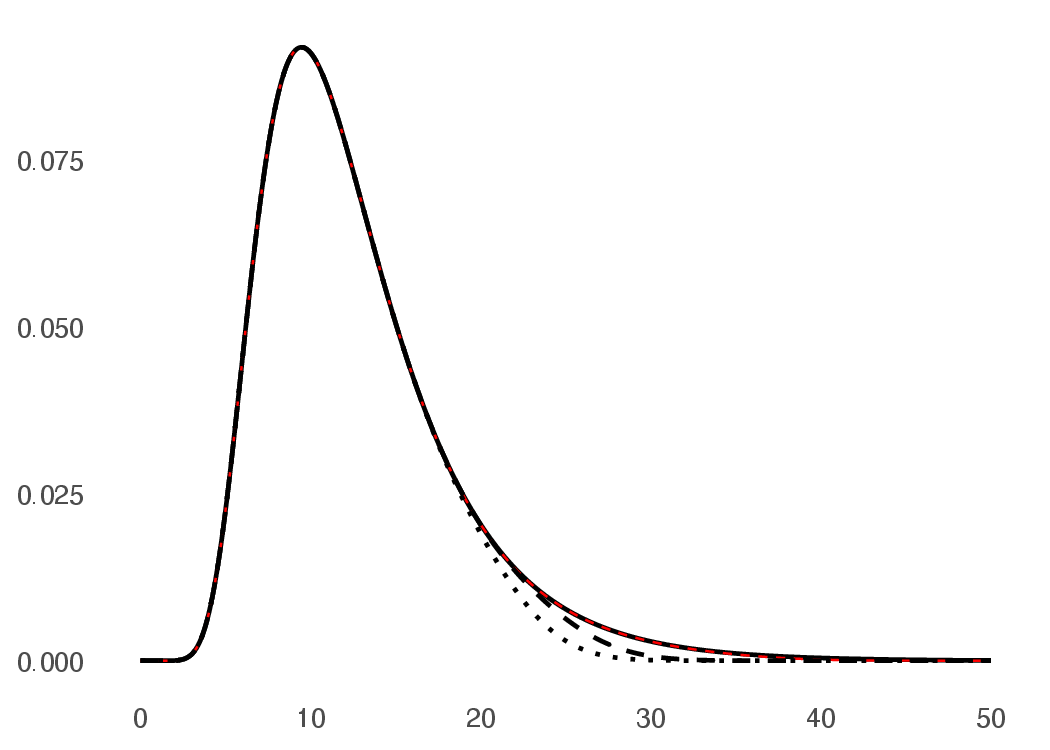}
    \end{tabular}
    \caption{Borell-Tanner Gamma mixture density. Top: $\mathcal{G}a(\nu=1.6,c=3)$ ({\color{blue}\protect\tikz[baseline]{\protect\draw[line width=0.2mm, dashed] (0,.6ex)--++(0.5,0) ;}}) and $\mathcal{MG}a(\nu=1.6,c=3,\lambda,N)$ densities for $N=1$ (left plot), $N=3$ (right plot) and two dispersion settings $\lambda=0$ ({\color{red}\protect\tikz[baseline]{\protect\draw[line width=0.2mm] (0,.6ex)--++(0.5,0) ;}}) and $\lambda=0.95$ ({\color{red}\protect\tikz[baseline]{\protect\draw[line width=0.2mm, dotted] (0,.6ex)--++(0.5,0);}}). Bottom: concentration bound $v(t)$ of Proposition \ref{prop:bound} (left plot, lines) and  optimal bound (left plot, dots) for probability level $\alpha=10^{-2}$ and $\lambda=0.7$ and $N=10$ ({\color{black}\protect\tikz[baseline]{\protect\draw[line width=0.2mm] (0,.6ex)--++(0.5,0) ;}}), $N=20$ ({\color{black}\protect\tikz[baseline]{\protect\draw[line width=0.2mm, dashed] (0,.6ex)--++(0.5,0) ;}}), and $N=30$ ({\color{black}\protect\tikz[baseline]{\protect\draw[line width=0.2mm, dotted] (0,.6ex)--++(0.5,0) ;}}) and the $\mathcal{MG}a(\nu=5,c=3,\lambda=0.7, N=10)$ (right plot) approximated using the optimal truncation $R=138$ ({\color{black}\protect\tikz[baseline]{\protect\draw[line width=0.2mm, solid] (0,.6ex)--++(0.5,0) ;}}), and three non-optimal truncations: $R=105$ ({\color{red}\protect\tikz[baseline]{\protect\draw[line width=0.2mm, dashed] (0,.6ex)--++(0.5,0) ;}}), $R=73$ ({\color{black}\protect\tikz[baseline]{\protect\draw[line width=0.2mm, dashed] (0,.6ex)--++(0.5,0) ;}}), $R=63$ ({\color{black}\protect\tikz[baseline]{\protect\draw[line width=0.2mm, dotted] (0,.6ex)--++(0.5,0) ;}}).}
    \label{fig:mixtureBT}
\end{figure}

The bottom-left panels of Figures~\ref{fig:mixtureGP}
and \ref{fig:mixtureBT} illustrate the exponential upper bounds
as functions of the Chernoff parameter $t$, together with the minimizing
values (red dots). The bottom-right panels compare the corresponding
Gamma mixture densities obtained using the truncation level determined
by the optimized bound (solid lines) with three alternative truncation
levels: two smaller (black dashed and dotted lines) and one larger
(red dashed line). The figures show that increasing the truncation level
beyond the optimized value yields only negligible improvements in the
resulting approximation.

Beyond their computational relevance, the previous concentration
inequalities also motivate the study of the asymptotic behaviour of the
tails of the $\mathcal{NG}a$ and
$\mathcal{GNG}a$ distributions.

\begin{proposition}[Tail asymptotics]
\label{prop:tail}
Let
$\overline F_X(x)=\mathbb P(X>x)$
denote the survival function of a random variable $X$. Then, for $x \to +\infty$, the following 
asymptotics hold:
\begin{enumerate}[i)]
\item
If $X\sim\mathcal{G}a(\alpha,\beta)$, then $\overline F_X(x)
\sim
Kx^{\alpha-1}e^{-\beta x}$.
\item
If $X\sim\mathcal{NG}a(\alpha,\theta,\beta)$, then
$\overline F_X(x)
\sim
Kx^{\alpha/2-3/4}
\exp\!\left(
-\beta x
+
2\sqrt{\theta\beta x}
\right).$
\item If $X\sim\mathcal{GNG}a(\alpha,\theta,\beta,\lambda)$, then $
\overline F_X(x)
\sim
Kx^{-3/2}
e^{-\beta(1-q)x},
\qquad
q=\lambda e^{1-\lambda}\in(0,1)$.
\end{enumerate}
\end{proposition}

Proposition~\ref{prop:tail} reveals three light-tailed asymptotic forms with different corrections. For fixed values of the parameters $\alpha$ and $\beta$, the Gamma and Non-central Gamma distributions share the same dominant exponential
decay $e^{-\beta x}$, whereas the $\mathcal{GNG}a$ distribution has
exponential decay $e^{-\beta(1-q)x}$, where
$q=\lambda e^{1-\lambda}\in(0,1)$. Thus, the parameter $\lambda$
provides an additional mechanism for controlling the tail behaviour:
increasing $\lambda$ decreases the exponential decay rate, resulting in
heavier tails (see red solid and dashed lines in the top plots of Fig. \ref{fig:mixtureGP}). We will refer to $\lambda$ as the $\mathcal{GNG}a$ tail parameter.

After extracting the leading exponential term in each case, the remaining correction terms take different forms. The Gamma distribution has a polynomial factor $x^{\alpha-1}$; thus, it is exponentially light-tailed and rapidly varying \cite[e.g., see][ for a definition]{Bingham_Goldie_Teugels_1987,BINGHAM2020123610} with a modulation of index $\alpha-1$. The Non-central Gamma distribution has a sub--exponential correction $e^{2\sqrt{\theta\beta x}}$ together with polynomial factor $x^{\alpha/2-3/4}$. It has heavier tails than the Gamma distribution. The asymptotic expansion of the $\mathcal{GNG}a$ distribution involves the polynomial factor $x^{-3/2}$, which, unlike the previous two cases, is independent of the
shape parameter $\alpha$. In conclusion, $\mathcal{GNG}a$ has light tails, heavier than those of the Gamma and the Non-central Gamma for $q<1$ (compare the blue and red lines in the top plots of Fig. \ref{fig:mixtureGP}).

\section{Generalised Autoregressive Gamma Processes}\label{Sec:GARG}

The $\mathcal{GNG}a$ distribution naturally leads to a new class of autoregressive Gamma processes extending the classical ARG
model of \cite{Gourieroux2006}. The key idea is to replace the
Non-central Gamma transition kernel of the ARG process with the
$\mathcal{GNG}a$ distribution. Despite this additional flexibility, the resulting process retains many of the tractable features of the classical model, including hierarchical latent representations, linear
conditional moments, and an exponentially affine conditional Laplace transform.

\subsection{Definition of the process}
\label{subsec:def_process}
\begin{definition}[GARG of order 1]\label{def:GARG1}
The process $X_t\in\mathbb{R}_+$, $t\in\mathbb{Z}$, is called a
Generalised Autoregressive Gamma process of order one, denoted
GARG$(1)$, if it is a Markov process with transition kernel
\[
f_{X_{t+1}|X_t}(x_{t+1}|x_t)
=
f_{\mathcal{GNG}a}(x_{t+1};\nu,\beta x_t,c,\lambda).
\]
\end{definition}

For $\lambda=0$, the transition kernel reduces to the Non-central Gamma distribution and the model coincides with the classical ARG$(1)$ process introduced in \cite{Gourieroux2006}. As in the classical case, the GARG$(1)$ admits convenient hierarchical representations together with a latent count process. From the representations in Eq. \ref{eq:compount} and \ref{prop:compound}, the following can be proved.

\begin{proposition}[Hierarchical representations]\label{prop:state}
The GARG$(1)$ process admits the following equivalent representations.

\begin{enumerate}
\item[(i)]
$X_t|Z_t\sim\mathcal{G}a(\nu+Z_t,c)$,
$Z_t|N_t\sim\mathcal{BT}(\lambda,N_t)$,
$N_t|X_{t-1}\sim\mathcal{P}(\beta X_{t-1})$;
\item[(ii)]
$X_t|N_t\sim\mathcal{MG}a(\nu,c,\lambda,N_t)$,
$N_t|X_{t-1}\sim\mathcal{P}(\beta X_{t-1})$,
\end{enumerate}
where $\mathcal{MG}a(\nu,c,\lambda,n)$ has been defined in Prop. \ref{prop:mixture}. Moreover, the latent count process is itself Markov and satisfies
\[
N_t|N_{t-1}
\sim
\mathcal{MNB}
\left(
\frac{\beta}{\beta+c},
\nu,
\lambda,
N_{t-1}
\right),
\]
where $\mathcal{MNB}(p,\omega,\lambda,m)$ denotes the mixture of
Negative Binomial distributions
$\mathcal{NB}(\omega+N, p)$ with mixing distribution
$N\sim\mathcal{BT}(\lambda,m)$.
\end{proposition}

Using  the previous proposition, one can prove that a GARG$(1)$ belongs to the general family of discrete-time continuous-state branching processes, also known as Ji\v{r}ina branching processes \citep{boxma2011levy}, with gamma immigration and Borel--gamma clusters
\begin{eqnarray}
&&X_{t}=\sum_{j=1}^{N_t}C_{jt}+G_{0t},\quad G_{0t}\sim\mathcal{G}a(\nu,c),
\qquad N_t|X_{t-1}\sim\mathcal{P}(\beta X_{t-1})
\\ &&C_{jt}=\sum_{i=1}^{B_{jt}}W_{ij,t},\qquad\quad  W_{ijt}\sim\mathcal{G}a(1,c),\qquad  B_{jt}\sim\mathcal{BT}a(\lambda,1). 
\end{eqnarray}
Here, $G_{0t}$ represents the immigration process, while $N_t$ is the number of independent branching clusters generated by the previous state. For each cluster $j$, $B_{jt}$ has the interpretation of  total progeny of an independent Bienaym'e--Galton--Watson process initiated by one ancestor and having $\mathcal{P}oi(\lambda)$ offspring. Accordingly, $C_{jt}$ is the total continuous mass associated with the $j$th Galton--Watson family, obtained by assigning an independent gamma mark $W_{ijt}$ to each individual in the family.

Using the Lévy-subordinator representation of the Ji\v{r}ina process it is possible to show that generalising ARG to GARG preserves conditional infinite divisibility of ARG, but replaces the exponential Lévy jump of the ARG by a more general marked Borel–gamma cluster jump. This mechanism is useful in some applications such as realised-volatility modelling since provides a direct interpretation of the parameters. 
The tail parameter values $0 \leq \lambda <1$ correspond to a sub-critical Galton-Watson process and control within-cluster volatility propagation (cluster size). For $\lambda =0$ then there is only one cluster, that is  $B_{jt}=1$, while 
for $\lambda \to 1$ $B_{jt}$ converges to the total progeny of
the critical Galton-Watson process  
and the expected cluster size diverges,  $\mathbb{E}(B_{jt}) \to +\infty$. 
Finally, 
 $\beta$ controls how frequently new clusters are generated from past volatility (number of clusters).

The conditional moments follow immediately from
Corollary~\ref{cor:moments}. In particular, the conditional expectation
is linear
\begin{equation}\label{condmeanX_t}
\mathbb{E}(X_t|X_{t-1})
=
\mu+\varrho X_{t-1},
\end{equation}
while the conditional variance and dispersion index are
\begin{equation}
\label{condvarX_t}
\mathbb{V}(X_t|X_{t-1})
=
\phi(\mu+\varrho X_{t-1}(1+\zeta^2)),
\qquad
\mathbb{D}(X_t|X_{t-1})
=
\phi\left(
1+
\frac{\varrho X_{t-1}}
{\mu+\varrho X_{t-1}}
\zeta^2
\right),
\end{equation}
where, for better interpretability, we introduced the reparametrisation
\begin{equation}\label{re-parametrization}
\mu=\nu/c>0,\qquad
\varrho=\beta/(c(1-\lambda))>0,\qquad
\phi=1/c>0,\qquad
\zeta=1/(1-\lambda)>1.
\end{equation}
In what follows, we use the two parametrisations interchangeably, balancing notational convenience and interpretability of the results.
The autocovariance function preserves the same simple form as in the
classical ARG$(1)$ process, $\mathbb{C}ov(X_t,X_{t+h})
=
\varrho^h\mathbb{V}(X_t)$.

\begin{rem}[Conditional over-- and under--dispersion]
\label{rem:Overdisp}
The condition
$\mathbb{V}(X_t|X_{t-1})
>
\mathbb{E}(X_t|X_{t-1})^2$
is equivalent to $\varrho^2 X_{t-1}^2+
\bigl(2\mu\varrho-\phi\varrho(1+\zeta^2)\bigr)X_{t-1}
+\mu^2-\phi\mu<0$. If $\mu/\phi<1$ for every $\zeta\geq 1$, there is a nonempty interval of positive values of $X_{t-1}$ for which the conditional variance exceeds the squared conditional mean.
\end{rem}

The parametrization
$(\mu,\varrho,\phi,\zeta)$
provides a natural interpretation of the model components.
The parameter $\mu$ determines the intercept of the conditional mean
(and, consequently, the stationary level when $\varrho<1$),
$\varrho$ controls the persistence of the process,
and $\phi$ governs the baseline conditional dispersion. The additional parameter $\zeta$, inherited from the $\mathcal{GNG}a$ transition kernel, regulates the tail behaviour and the extra conditional
variability while leaving the conditional mean unchanged.

\begin{figure}[t]
    \centering
    \setlength{\tabcolsep}{-5pt}
    \begin{tabular}{cc}    
    \includegraphics[trim={0cm 1.5cm 0cm 1cm}, clip,width=0.52\linewidth]{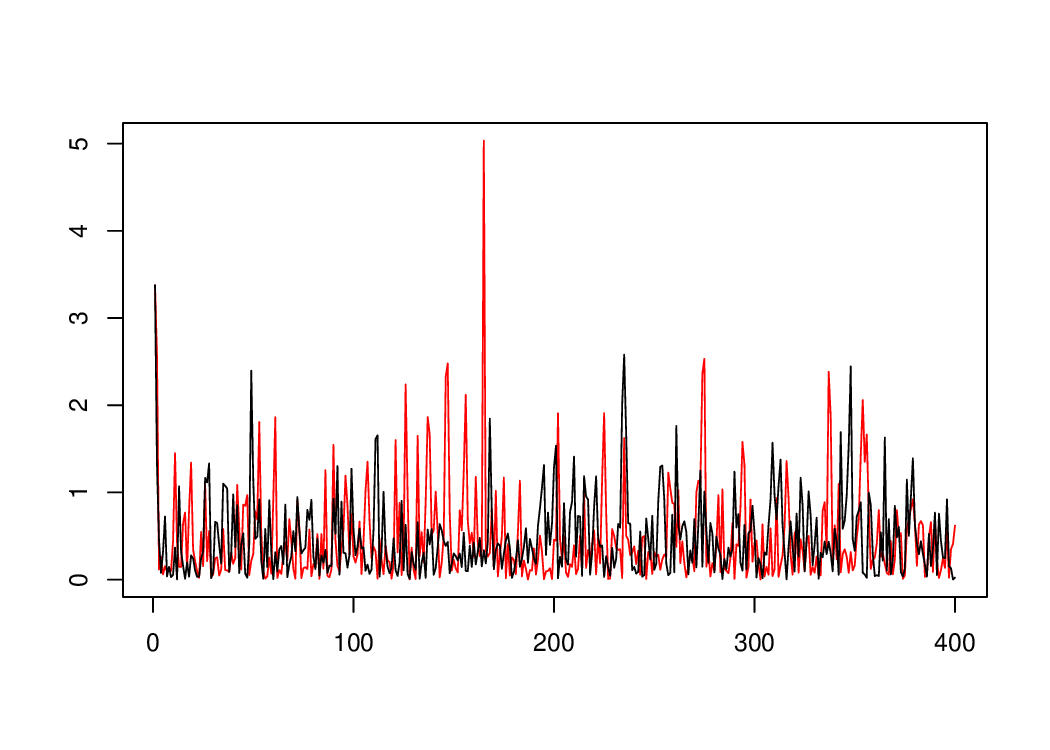}&\includegraphics[trim={0cm 1.5cm 0cm 1cm}, clip,width=0.52\linewidth]{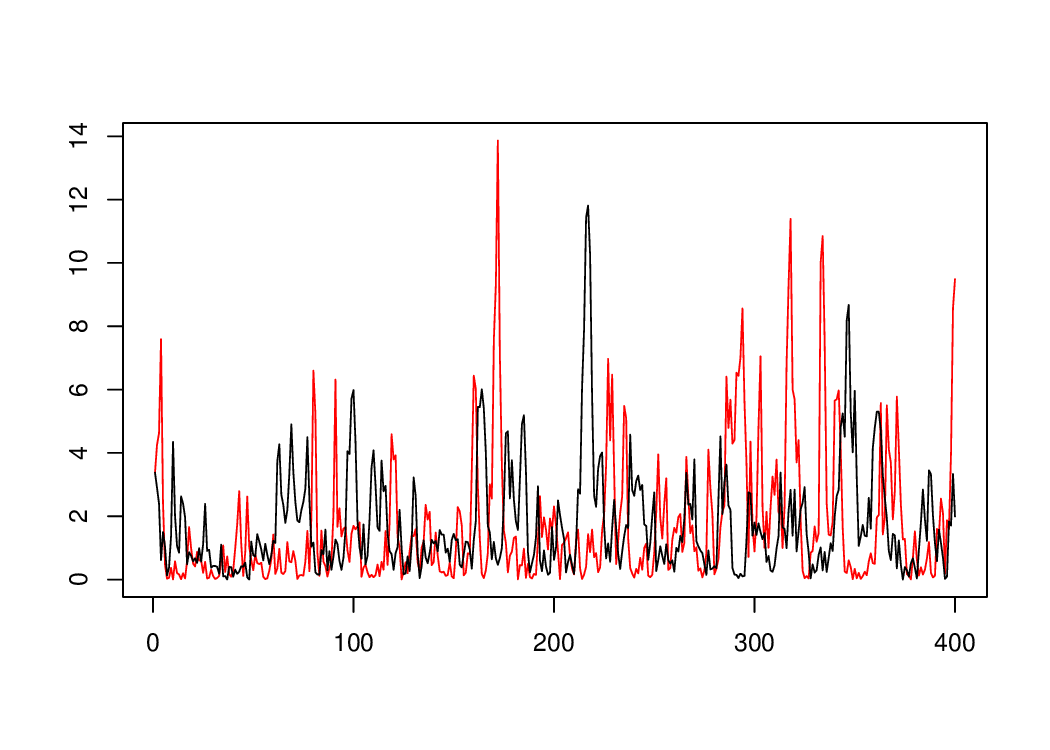}
    \end{tabular}
    \caption{GARG$(1)$ trajectories $X_t$, $t=1,\ldots,400$ with $X_0=10$, $\mu=3$, $\phi=1/3$, for two types of tail behavior $\zeta=1$ ({\color{black}\protect\tikz[baseline]{\protect\draw[line width=0.2mm] (0,.6ex)--++(0.5,0) ;}}) and $\zeta=2$ ({\color{red}\protect\tikz[baseline]{\protect\draw[line width=0.2mm] (0,.6ex)--++(0.5,0) ;}}) and two persistence levels: $\varrho=0.3$ (left) and $\varrho=0.8$ (right).}
    \label{fig:trajectories}
\end{figure}

These effects are illustrated in Figure~\ref{fig:trajectories}.
For fixed values of $\mu$, $\varrho$, and $\phi$, increasing $\zeta$
produces larger deviations from the conditional mean without altering
the persistence of the process. The two panels compare trajectories
generated with $\mu=3$, $\phi=1/3$, two persistence levels
$\varrho=0.3$ and $\varrho=0.8$, and two values of the tail parameter,
$\zeta=1$ (black) and $\zeta=2$ (red).

\subsection{Conditional Laplace transform and stationary distribution}

One of the main analytical advantages of the GARG$(1)$ process is that,
despite the richer transition kernel, it preserves the exponentially
affine structure of the conditional Laplace transform enjoyed by the
classical ARG$(1)$ model. This property plays a central role in
prediction and filtering problems, and makes the process suitable for
applications in affine time-series and financial models
\citep[e.g.][]{Gourieroux2006,gourieroux2006affine,
monfort2017staying,Mon2020,Gou23}. The derivation relies on two
recursively defined sequences and their properties, which also provide a characterisation of
the stationary distribution.

To state the results, define
\[
V(u)=\frac{W(-\lambda e^{-\lambda}\varphi(u;1,c))}{\lambda}+1,\qquad \varphi(u;\nu,c)
=
\left(\frac{c}{c-u}\right)^\nu,
\]
set
$V_1(u)=V(u)$,
$\varphi_1(u)=\varphi(u;\nu,c)$,
and recursively define $V_h(u)=V(-\beta V_{h-1}(u))$, and
$\varphi_h(u)=\varphi_{h-1}(u)
\varphi(-\beta V_{h-1}(u))$.
The function $V_h(u)$ is well-defined for any $u<0$ and any $h \geq 1$. 
To see this, set
$c_\lambda:=c(1-\lambda\exp(1-\lambda))$ and note that 
the function $V(u)=W(z(u))/\lambda+1$, with $z(u):=-\lambda\exp(-\lambda)\varphi(u;1,c)$, is   monotone decreasing  with $z(c_\lambda)=-1/e$  and $z(u) \to 0$ for $u\rightarrow-\infty$. Recalling that $W(u)$ is well-defined for $u\geq -1/e$ with $W(-1/e)=-1$ and using the well-known fact that $W$ is strictly increasing on $(-1/e,+\infty)$, one immediately see that   $V(u)=W(z(u))/\lambda+1$  is monotone decreasing on the domain $(-\infty,c_{\lambda})$. Moreover, $V(u)\rightarrow 1-1/\lambda$, for $u\rightarrow c_{\lambda}^-$, $V(u)\rightarrow 1$ for $u\rightarrow-\infty$, since
$W(0)=0$, and, finally, $V(u)\rightarrow 0$ for $u\rightarrow 0$ since $W(xe^x)=x$. 

Using these considerations, one has that 
the function $V_h(u)$ is well-defined for any $u\leq 0$, indeed for $u \leq 0$ one has 
$V(u)\geq 0$ and hence $V(-\beta V(u)) \geq 0$ since $V(y) \geq 0$ for $y \leq 0$. Iterating one proves the claim. On the contrary, $V_h(u)$ is not necessarily well-defined for any $u>0$. Nevertheless, the following Lemma 
\ref{laplaceTransformdomain} shows that it is always defined in a neighbourhood of $0$.

\begin{lemma}\label{laplaceTransformdomain} The map $T(x):=V(-\beta x)$ is increasing and strictly concave, $T(0)=0$ and $\dot{T}(0)=\varrho$ where $\varrho=\frac{\beta}{c(1-\lambda)}$ and 
$c_\lambda:=c(1-\lambda\exp(1-\lambda))$.
\begin{itemize}
\item[(i)]  If $\varrho \geq 1$, then 
$\beta(1-\lambda)>\lambda c_\lambda$ and $T(x)<x$ for every 
$x$ in $(-c_\lambda/\beta,0)$. In this case,  for every 
$h \geq 1$, there is $u_h^*>0$ for which $V_h(u)$ is well-defined when $u \leq u_h^*$.  
\item[(ii)]  If $\varrho < 1$, set $u^*:=c_\lambda>0$ if $\beta(1-\lambda)< \lambda c_\lambda$ and 
$u^*:=-\beta  x_0$
if $\beta(1-\lambda) \geq \lambda c_\lambda$,
where $x_0$ is the unique solution of  $T(x_0)=x_0$ in $[-c_\lambda/\beta,0)$. 
Then $V_h(u)$ is well-defined for $u \leq u^*$ and $\lim_{h \to +\infty} V_h(u)=0$
for any $u < u^*$. Moreover, for every $u\leq  u_0<u^*$, 
there is $\bar \varrho=\bar \varrho(u_0)$ with  $1>\bar \varrho>\varrho$,  such that
$|V_h(u)| \leq \beta^{-1}\bar \varrho^h|u|$.
\end{itemize}
\end{lemma}

Since the iterative map $V_h$, $h\geq 1$, is well defined, we can state the following results for the GARG(1).

\begin{proposition}[GARG$(1)$ Conditional Laplace transform at $h$ lags]
\label{prop:condLaplace}
Let $\mathcal{F}_t=\sigma(\{X_s\}_{s\leq t})$ be the sigma field generated by the past process values. For every $h\ge1$, there exists $u_h^*>0$ such that
$V_h(u)$ and $\varphi_h(u)$ are well defined for $u<u_h^*$.
Moreover,
\[
\mathbb E
\left(
e^{uX_{t+h}}
\mid
\mathcal F_t
\right)
=
\varphi_h(u)
e^{-\beta X_tV_h(u)}.
\]
\end{proposition}

The sequence $(\varphi_h)_{h\ge1}$ admits the equivalent representation
\[
\varphi_h(u)
=
\exp\left\{
\nu
\sum_{k=0}^{h-1}
\log
\left(
1-
\frac{\beta/c\,V_k(u)}
{1+\beta/c\,V_k(u)}
\right)
\right\},
\]
where $V_0(u):=-u/\beta$. The recursive representation and the results in Proposition \ref{prop:condLaplace} characterise the stationary distribution.

\begin{proposition}[GARG$(1)$ Stationary distribution]
\label{prop:stationarydist}
Assume
$\varrho=\frac{\beta}{c(1-\lambda)}<1$.
Then there exist $u^*>0$ and a non-negative random variable
$X_\infty$ whose Laplace transform is
\[
\mathbb E\left[e^{uX_\infty}\right]
=
\varphi_\infty(u)
:=
\exp\left\{
\nu
\sum_{k\ge0}
\log
\left(
1-
\frac{\beta/c\,V_k(u)}
{1+\beta/c\,V_k(u)}
\right)
\right\},
\qquad u<u^*.
\]
Moreover, for every $u<u^*$,
\[
\lim_{h\to\infty}
\mathbb E
\left(
e^{uX_{t+h}}
\mid
\mathcal F_t
\right)
=
\mathbb E\left[e^{uX_\infty}\right].
\]
The distribution of $X_\infty$ is the unique stationary distribution
of the GARG$(1)$ process. Furthermore, for every initial condition, the
process $X_{t}$ converges in distribution to $X_\infty$ as $t \to +\infty$.
\end{proposition}

The proofs, together with a more detailed analysis of the recursion and
its domain of definition, are deferred to
Appendix~\ref{AppendixProofSec3}.

\begin{rem}[Connection with the classical ARG$(1)$]\label{RemARG1}
The classical ARG$(1)$ model is recovered as the special case
$\lambda=0$. In this case, $V(u)=u/(u-c)$, and the recursion simplifies to
$V_h(u)=
V(u)\varrho^{\,h-1}/(
1+V(u)\sum_{j=1}^{h-1}\varrho^j)$, with $\varrho=\beta/c$. The corresponding sequence $(\varphi_h)$ coincides with that obtained in \cite{Gourieroux2006}, recovering the conditional Laplace transform of
the classical ARG$(1)$ process. Moreover, when $\varrho<1$, the
stationary distribution reduces to the Gamma distribution $\mathcal{G}a\!\left(\nu,c(1-\varrho)\right)$. The derivation of these identities is reported in
 Appendix~\ref{AppendixProofSec3}
\end{rem}

The conditional Laplace transform in Proposition \ref{prop:condLaplace} can be used to prove that the GARG family is closed under convolution when the parameters $(\beta,\lambda,c)$ are common across components. This property is useful in some economic and financial applications because aggregation changes only the shape parameter $\nu$, while preserving persistence and the branching mechanism. Hence, individual, sectoral, and aggregate series can be modelled within the same dynamic family.
\begin{proposition}[GARG$(1)$ Aggregation stability]
\label{prop:aggrstability}
Let $\{X_t^{(j)}\}_{t\geq0}$, $j=1,\ldots,m$, be mutually independent GARG$(1)$ processes with common parameters $(\beta,c,\lambda)$ and possibly different parameters $\nu_j$, $j=1,\ldots,m$. Define the aggregated process
\begin{equation}
Z_t=\sum_{j=1}^m X_t^{(j)}, \qquad \mathcal G_t=\sigma(\{Z_s\}_{s\leq t}).
\end{equation}
Then, for $u<u_h^*$, the conditional Laplace transform is: 
\begin{equation}
\mathbb E\left(
e^{uZ_{t+h}}\mid\mathcal G_t
\right)
=\varphi_{h}(u)
e^{-\beta Z_tV_h(u)},
\end{equation}
where $\varphi_{h}(u)$ satisfies the recursions $\varphi_{h}(u)=\varphi_{h-1}(u)\varphi(-\beta V_{h-1}(u),\tilde{\nu},c)$, $h\geq 2$, with $\varphi_{1}=\varphi(u;\tilde{\nu},c)$ and $\tilde{\nu}=\nu_1+\ldots+\nu_m$.
\end{proposition}

\subsection{Continuous-time diffusion limit}\label{Sec:ContinTime}
The GARG$(1)$ process also admits a natural continuous-time limit under
a suitable high-frequency scaling of the parameters. For every step size
$h>0$, let $(X_t^{(h)})_{t\in\mathbb N}$ be a GARG$(1)$ process with
parameters $(\nu_h,c_h,\beta_h,\lambda_h)$. We use the
parametrisation introduced in \eqref{re-parametrization},
\[
(\mu_h,\varrho_h,\phi_h,\zeta_h)
=
\left(
\frac{\nu_h}{c_h},
\frac{\beta_h}{c_h(1-\lambda_h)},
\frac1{c_h},
\frac1{1-\lambda_h}
\right).
\]

To obtain a continuous-time process, we consider the piecewise constant
interpolation
\[
\tilde X_\tau^{(h)}
=
X_t^{(h)},
\qquad
th\le\tau<(t+1)h.
\]
Let $D([0,\infty),\mathbb R_+)$ denote the space of càdlàg functions
endowed with the usual Skorokhod topology
\citep{billingsley2013convergence}. The following proposition identifies the diffusion limit of
$(\tilde X_\tau^{(h)})_{\tau\ge0}$ as $h\to0^+$. Its proof follows by
verifying the assumptions of Theorem~5 in \cite{wu2024continuous}; see
also \cite{NELSON19907} and \cite{stroock2007multidimensional} for more
general diffusion approximation results.

\begin{proposition}[Continous--time limit]\label{prop:cont_lim}
For all sufficiently small $h>0$, let $(X_t^{(h)})_{t\geq 0}$ be a GARG$(1)$ Markov chain with admissible parameters $\nu_h,c_h,\beta_h>0$ and $0\leq\lambda_h<1$. Assume that $\mu_h/h\rightarrow\mu\in[0,\infty)$,
$(\varrho_h-1)/h\rightarrow\varrho \leq 0$,
$\phi_h/h\rightarrow\phi\in \mathbb{R}$, $\zeta_h\rightarrow\zeta\in[1,\infty)$, and that
$X_0^{(h)}$ converges in distribution to $
\tilde X_0\in[0,\infty)$ as $h\to0^+$.
Then
$(\tilde X_\tau^{(h)})_{\tau\ge0}$ 
converges in distribution in
$D([0,\infty),\mathbb R_+)$ endowed with the Skorokhod $J_1$ topology, to 
$(\tilde X_\tau)_{\tau\ge0}$, 
where $(\tilde X_\tau)_{\tau\ge0}$ is the unique weak solution of the stochastic differential equation
\[
d\tilde X_\tau
=
(\mu+\varrho\tilde X_\tau)\,d\tau
+
\sqrt{\phi(1+\zeta^2)\tilde X_\tau}\,dW_\tau,
\]
with initial condition $\tilde X_0$, and
$(W_\tau)_{\tau\ge0}$ is a standard Brownian motion. If $\phi=0$ the limiting equation is an ordinary differential equation.
\end{proposition}

Proposition~\ref{prop:cont_lim} shows that, under an appropriate high-frequency scaling, the GARG$(1)$ process converges to a square root diffusion process, or Cox--Ingersoll--Ross (CIR) diffusion. Proposition~\ref{prop:cont_lim} shows that the GARG$(1)$ process preserves the classical correspondence between ARG and CIR. This allows one to exploit the modelling flexibility of the discrete-time formulation while maintaining a link with its continuous-time counterpart. 

This result also provides a continuous-time scaling limit for our particular class of Ji\v{r}ina processes without relying on their discrete-time branching representation. A continuous-state branching process with immigration (CBI) is a time-homogeneous Markov process with a conditional Laplace transform that can be written as
\[
\mathbb E(e^{-uX_\tau}|X_0=x)
=\exp\left\{
-xv_\tau(u)
-\int_0^\tau
\Phi\left(v_s(u)\right),ds
\right\},
\qquad u\geq0,
\]
where $\{v_\tau\}_{\tau\geq0}$ satisfies the composition-semigroup property $v_{\tau+s}(u)=v_\tau\left(v_s(u)\right)$, $v_0(u)=u$. Under standard regularity conditions,
\[
\frac{\partial}{\partial\tau}v_\tau(u)
=-\Psi\left(v_\tau(u)\right),
\]
where $\Psi$ is the branching mechanism \citep[e.g., see][]{DUHALDE20144182,gonzalez2026scaling}. See also \cite{Li2020} for the relationship between CIR and CBIs. It can be proved that in the GARG case, the limit is a CBI process with branching and immigration mechanisms $\Psi(u)=-\varrho u+\phi(1+\zeta^2)u^2/2$, and $\Phi(u)=\mu u$, respectively. In the diffusion limit, the finite-activity Borel--gamma cluster reproduction mechanism of the discrete-time GARG is replaced by a quadratic Feller branching mechanism, while the discrete immigration component converges to the continuous immigration drift $\mu$. The case $\varrho<0$ corresponds to the subcritical, mean-reverting case, whereas the generalised cluster structure and the tail parameter $\lambda$ survive in the diffusion coefficient through the factor $1+\zeta^2$. When $\zeta=1$, the ARG branching-limit case is recovered.

\subsection{GARG models}\label{sec:Models}
In many applications, the underlying process exhibits dependence extending well beyond the first lag, reflecting medium- and long-term persistence that cannot be adequately captured by a first-order specification \citep[e.g.,][]{corsi2013realizing}. To accommodate such dynamics, the ARG$(p)$ model of \citet{Gourieroux2006} can be naturally extended to a GARG process of order $p$ as follows.
\begin{definition}[GARG of order $p$]
The process $X_t\in\mathbb{R}_+$, $t\in\mathbb{Z}$ is called GARG of order $p\in\mathbb{N}$, denoted by GARG(p) if its transition satisfies
\[
f_{X_{t+1}|X_{t},\ldots,X_{t+1-p}}(x_{t+1}|x_{t},\ldots,x_{t+1-p})=f_{\mathcal{GNG}a}(x_
{t+1}|\nu,\underline{\beta}'\underline{x}_t,c,\lambda),
\]
where $\underline{x}_{t}=(x_{t},x_{t-1},\ldots,x_{t+1-p})'\in\mathbb{R}^{p}_+$ and  $\underline{\beta}=(\beta_1,\ldots,\beta_p)'\in\mathbb{R}_+^{p}$.
\end{definition}

Stationarity conditions and prediction can be obtained using the conditional Laplace transform of the process.
\begin{proposition}[GARG$(p)$ conditional Laplace transform]\label{prop:condLaplaceARGp}
Let  $\mathcal{F}_t=\sigma(\{X_s\}_{s\leq t})$, $\underline{X}_{t}=(X_{t},X_{t-1},\ldots,X_{t+1-p})'\in\mathbb{R}^{p}_+$, and $u=(u_1,\ldots,u_p)'\in\mathbb{R}^{p}$ with $u_1< c(1-\lambda e^{1-\lambda})$. The conditional Laplace transform is
\begin{eqnarray}
&&\mathbb{E}(e^{\underline{X}_{t+1}'u}|\mathcal{F}_t)= \varphi(u_1;\nu,c)e^{-\underline{a}(u)'\underline{X}_{t}},\end{eqnarray}
where $\underline{a}(u)=(V(u_1)\beta_1-u_2,\ldots,V(u_1)\beta_{p-1}-u_{p},V(u_1)\beta_{p})'$.
\end{proposition}

In some applications, the conditional distribution of the process is not absolutely continuous with respect to the Lebesgue measure, but instead admits an atomic component. More precisely, there exists a value $x^*\in\mathbb{R}_{+}$ such that $\mathbb{P}(X_{t+1}=x^*\mid X_t)>0$, while the conditional distribution remains absolutely continuous on $\mathbb{R}_{+}\setminus\{x^*\}$. To accommodate such mixed distributions, we extend the GARG process by allowing its transition kernel to include an atom at $x^*$. We focus on the practically relevant case $x^*=0$, and the parametrisation considered in \cite{monfort2017staying}.
\begin{definition}[Zero-Inflated GARG process]\label{def:ZGARG1}
The process $X_t\in\mathbb{R}_+$, $t\in\mathbb{Z}$, is called a
zero-inflated Generalised Autoregressive Gamma process of order one,
denoted ZI-GARG$(1)$, if it is a Markov process with transition kernel
\[
f_{X_{t+1}\mid X_t}(x_{t+1}\mid x_t)
=
f_{\mathcal{GNG}a}^{*}
\left(
x_{t+1};\nu,\alpha+\beta x_t,c,\lambda
\right),
\]
with $\nu,\alpha,\beta\geq 0$, $c>0$ and $\lambda\in[0,1)$, where the zero-inflated $\mathcal{GNG}a$ is defined as
\begin{eqnarray*}
&&f_{\mathcal{GNG}a}^{*}
\left(
x;\nu,\theta,c,\lambda
\right)
=\sum_{z=1}^{+\infty}f_{\mathcal{G}a}(x;\nu+z,c)
g_{\mathcal{GP}}(z;\lambda,\theta)\mathbb{I}(x>0)\\
&&\qquad+e^{-\theta}f_{\mathcal{G}a}(x;\nu,c)\mathbb{I}(\nu>0)\mathbb{I}(x>0)+e^{-\theta}\delta_0(x)\mathbb{I}(\nu=0).
\end{eqnarray*}
with $\delta_{0}$ a Dirac mass at zero and $\nu\geq 0$, $\theta,c> 0$ and $\lambda\in[0,1)$.
\end{definition}
The properties of this process can be derived from the conditional Laplace transform. For simplicity, we assume $\nu=0$.
\begin{proposition}[ZI-GARG conditional Laplace transform at $h$ lags]\label{prop:condLaplaceZARG}

Let $\nu=0$, $\alpha, \beta > 0$. For every $h\ge1$, there exists $u_h^* > 0$ such that for $u<u_h^*$

\begin{eqnarray}
&&\mathbb{E}(e^{uX_{t+h}}|\mathcal{F}_t)=e^{-\alpha \sum_{k=1}^{h}  V_k(u)}
e^{-\beta X_t V_h(u)},
\end{eqnarray}
where $V_{h}(u)=V(-\beta V_{h-1}(u))$, $h\geq2$ with initial condition $V_{1}(u)=V(u)$.
\end{proposition}
By introducing a positive intercept $\alpha$ in the state-dependent parameter $\alpha+\beta X_t$, the probability assigned to the atom at zero remains strictly smaller than one, even when $X_t=0$. Consequently, zero is not an absorbing state: once the process reaches zero, it can remain there for a random number of periods, but it always has a strictly positive probability of leaving the atom and returning to the continuous component of the state space. 

Gamma processes have been extensively used as in general state space models \cite[e.g., see][]{smith1986non,GrunwaldGuttorpRaftery1993,GrunwaldHamzaHyndman1997,barndorff1997normal,vidoni1999exponential,fruhwirth2006auxiliary,harvey1989time,Gam2013}. We focus on the state--space literature in which ARGs have been used as latent processes, and consider more specifically the families with the following observation models: Gaussian, Gamma, and Poisson observables \citep{creal2017class,Bormetti01102020}. For each model family, we assume a latent GARG process and extend several useful theoretical results. For notational convenience, and comparison with previous studies, we present the results using the original GARG parametrisation in $\nu,\beta,c,\lambda$.

\begin{definition}[State space models]\label{defin:statespace}
Let $X_t|X_{t-1}\sim\mathcal{GNG}a(\nu,\beta X_{t-1},c,\lambda)$ be a latent GARG(1) process. We define the following observation processes.
\begin{enumerate}[($\mathcal{M}_1$)]    
\item {\bf Stochastic volatility models}: $Y_t|X_t\sim\mathcal{N}(\delta+\gamma X_t, X_t)$, $\delta,\gamma\in\mathbb{R}$. The latent gamma process represents the volatility of the observation process \citep{majewski2015smile}. For convenience, we denote the parameter set by $\tilde\vartheta_1 = (\nu, \beta, c, \lambda, \gamma, \delta)$.
\item {\bf Stochastic duration models}: $Y_t|X_t\sim\mathcal{G}a(\kappa,\gamma X_t)$, with $\kappa, \gamma, \in\mathbb{R}_{+}$. A latent gamma process drives the rate parameter of a positive-valued observable process with a conditional gamma distribution \citep{EngleRussell1998, Bormetti01102020}. For convenience, we denote the parameter set by $\tilde\vartheta_2 = (\nu, \beta, c, \lambda, \kappa, \gamma)$.
\item {\bf Stochastic count and Cox models}: 
$Y_t|X_t\sim\mathcal{P}(\gamma X_t)$  with $\gamma\in\mathbb{R}_{+}$. A latent gamma process drives the intensity of an observable counting process (See \cite{JorgensenLundbyeChristensenSongSun1999, DuffieEcknerHorelSaita2009, creal2017class, AKTEKIN2026853}). For convenience, we denote the collection of all parameters by $\tilde\vartheta_3 = (\nu, \beta, c, \lambda, \gamma)$.
\end{enumerate}
\end{definition}
The parameters in the definitions above are fixed, but  time--varying and 
covariate--driven parameters can be incorporated, following the application-specific modelling goals. Next, we extend the filtering results in \cite{creal2017class} by assuming a latent GARG process. First, we show that the models presented in Definition \ref{defin:statespace} have an equivalent stochastic representation of a Markov switching state space model with conditional likelihood $f(Y_t|N_t)$ and marginal transition $f(N_t|N_{t-1}, Y_{t-1})$. These theoretical results help obtain Bayesian estimates of the latent states. Similar results can be derived for alternative stochastic count models such as $Y_t|X_t\sim\mathcal{B}in(n,X_t/(1+X_t))$ with  $n\in\mathbb{N}$, or Negative Binomial process $Y_t|X_t\sim\mathcal{NB}(n,X_t/(1+X_t))$ with $n\in\mathbb{N}$ and for the joint Gaussian-gamma multivariate model used in \cite{Bormetti01102020}, when a latent GARG is assumed.

\begin{proposition}[Conditional likelihood]\label{prop:CLik}
    The conditional likelihood functions $f(Y_t\mid N_t)$ for the models in Definition \ref{defin:statespace} are as follows.
    \begin{enumerate}[($\mathcal{M}_1$)] 
        \item The observable $Y_t$ follows a mixture of Normal-gamma distributions with BT mixing, that is $Y_t|Z_t\sim\mathcal{NG}(\delta,\sqrt{\gamma^2+2c},\gamma,\nu+Z_t)$ where $Z_{t}|N_t\sim\mathcal{BT}(\lambda,N_t)$. 
        \item  Stochastic duration: the observable follows a mixture of GB2 distributions with BT mixing, that is  $Y_t|Z_t\sim\mathcal{GB}2(1,c/\gamma,1,\kappa,\nu+Z_t)$ where $Z_{t}|N_t\sim\mathcal{BT}(\lambda,N_t)$.
        \item Stochastic counts: the observable follows a mixture of NB distributions with BT mixing, that is $Y_t|Z_t\sim\mathcal{NB}(\nu+Z_t,\gamma/(c+\gamma))$ where $Z_{t}|N_t\sim\mathcal{BT}(\lambda,N_t)$. 
    \end{enumerate}
\end{proposition}

\begin{proposition}[Marginal transition]\label{prop:margtrans}
    The marginal transition probabilities $f(N_t|N_{t-1},Y_{t-1})$ for the models in Definition \ref{defin:statespace} are as follows.
    \begin{enumerate}[($\mathcal{M}_1$)] 
        \item $N_t$ follows a mixture of Sichel's distributions with modified BT mixing, that is $N_t|W_{t},N_{t-1},Y_{t-1}\sim\mathcal{S}(\nu+W_{t}-1/2,\beta(Y_{t-1}-\delta)^2,(2c+\gamma^2)/\beta)$ where
        $W_{t}|N_{t-1},Y_{t-1}\sim\mathcal{BT}^*( \tilde\theta_1, N_{t-1},Y_{t-1})$, which is defined in 
        \eqref{def:modifiedBT}
        Appendix.
        \item $N_t$ follows a mixture of Negative Binomial distributions with modified BT mixing $N_t|W_{t},N_{t-1},Y_{t-1}\sim\mathcal{NB}(\kappa+\nu+W_t,\beta/(\beta+c+\gamma Y_{t-1}))$ where $W_{t}|N_{t-1},Y_{t-1}\sim\mathcal{BT}^*(\tilde\theta_2, N_{t-1},Y_{t-1})$ , which is defined in 
        \eqref{def:modifiedBT}
        Appendix. 
        \item  $N_t$ follows a mixture of Negative Binomial distributions with modified BT mixing $N_t|W_{t},N_{t-1},Y_{t-1}\sim\mathcal{NB}(Y_{t-1}+\nu+W_t,\beta/(\beta+\gamma+c))$ where  $W_{t}|N_{t-1},Y_{t-1}\sim\mathcal{BT}^*(\tilde\theta_3, N_{t-1},Y_{t-1})$, which is defined in 
        \eqref{def:modifiedBT}
        Appendix. 
        \end{enumerate}
\end{proposition}

\section{Inference}\label{sec:inf}
In latent-state models, the unobserved process adds an additional source of uncertainty that point estimates alone cannot adequately capture. As argued in \cite{HarveyTrimburVanDijk2007} and \cite{DuffieEcknerHorelSaita2009}, Bayesian inference can address this issue by characterising the posterior distribution of the latent state conditional on the observed data. This approach fully incorporates latent-state uncertainty into predictive distributions. In addition, a Bayesian framework allows incorporating prior information and parameter regularisation, which are particularly beneficial in panel-data high-dimensional applications.

\subsection{Prior distributions}
\label{sec:GARG_priors}
For inference purposes, it is convenient to adopt the parametrisation $\vartheta:=(\mu, \varrho, \phi, \zeta)$ described in \eqref{re-parametrization} of Section \ref{subsec:def_process}  with location parameter  $\mu >0$, persistence parameter $0 <\varrho < 1$,  scale parameter $\phi = 1/c >0$, and dispersion parameter $\zeta  = 1/(1-\lambda) > 1$. As shown below, improper flat prior distributions on the admissible parameter space cannot be used because they do not yield valid inference (i.e., proper posteriors).

Below, $\Theta=\{(\mu,\varrho,\phi,\zeta):
\mu>0,\ 0<\varrho<1,\ \phi>0,\ \zeta>1\}$
denotes the set of admissible parameter values. 

\begin{proposition}[Improper priors and posterior impropriety]
\label{prop:improper-priors}
 Let 
$\pi(d\vartheta)$  be a (possibly imporper) prior for $\vartheta$, i.e. 
a $\sigma$-finite positive measure 
on $\Theta$.  
Assume that $X_t>0$, for $t=1,\ldots,T$, then 
the following statements hold:

\begin{enumerate}[(a)]
\item
Suppose that $\zeta$ is assigned the improper flat prior
\[
\pi(d\zeta)=d\zeta,
\qquad \zeta>1,
\]
independently of $(\mu,\phi,\varrho)$, that 
is $\pi(d\vartheta)=
\pi(d\zeta) \pi(d\mu d\varrho d\phi)$. Then the posterior is improper,
regardless of the prior assigned to $(\mu,\phi,\varrho)$.
\item
Suppose that $\phi$ is assigned the improper flat prior
\[
\pi(d\phi)=d\phi,
\qquad \phi>0,
\]
independently of $\mu$ and $(\varrho,\zeta)$, 
that is $\pi(d\vartheta)=
\pi(d \varrho d\zeta) \pi(d\mu) d\phi$.
Assume that the prior of $\mu$ is absolutely continuous with respect
to Lebesgue measure, with density $f(\mu)$, and that there exist
$c,M>0$ and $q<2$ such that
\[
f(\mu) \geq c \mu^{-q},
\qquad \mu \geq M.
\]
Then the posterior is improper, regardless of the prior assigned to
$(\varrho,\zeta)$.
In particular, this conclusion holds when $\mu$ is also assigned the
improper flat prior $d\mu$. Moreover, it may hold with a proper prior
on $\mu$, since the above condition is compatible with proper
polynomial-tailed densities when $1<q<2$.
\end{enumerate}
\end{proposition}

Thus, we assume a proper prior $\pi(\vartheta)$ given by the product of the following mutually independent priors
\begin{equation}\label{eq:garg_proper_priors}
\begin{aligned}
\mu\sim\mathcal{G}a(a_\mu,b_\mu),\quad
\varrho\sim \mathcal{U}(0,1),\quad
\phi = \frac{1}{c} \sim\mathcal{G}a(a_\phi,b_\phi),\quad
\zeta-1\sim\mathcal{G}a(a_\zeta,b_\zeta),
\end{aligned}
\end{equation}
with strictly positive hyperparameters. Clearly, being the prior proper,  the joint posterior is well-defined. In the application, we set $a_{\mu}=b_{\mu}=0.1$, $a_{\phi}=b_{\phi}=0.1$, $a_{\zeta}=b_{\zeta}=0.1$, which returns a dispersed prior.

\subsection{State variable estimation}
Propositions \ref{prop:CLik} and \ref{prop:margtrans} allow us to derive filtered and smoothed probabilities, as stated below. 

\begin{proposition}[Marginal filtered and smoothed probabilities]\label{prop:filtsmooth}
Consider the modified Borel-Tanner variables $W_{t}^*|N_{t},Y_{t}\sim\mathcal{BT}^{*}_i(\tilde\vartheta_i,N_t,Y_{t})$ and $W_{t}^{**}|N_{t},Y_{t},N_{t+1}\sim\mathcal{BT}^{**}_i(\tilde\vartheta_i,N_t,Y_{t},N_{t+1})$ with pmfs defined in \eqref{def:modifiedBT}-\eqref{def:modifiedBT**} of the Appendix for each model $\mathcal{M}_i$ with $i = 1,2,3$ in Definition \ref{defin:statespace}. The marginal filtered $f(X_{t}|Y_{t},N_t)$ and smoothed probabilities $f(X_{t}|Y_{t},N_{t},N_{t+1})$ for the model given in Definition \ref{defin:statespace} are the following.
    \begin{enumerate}[($\mathcal{M}_1$)] 
        \item $X_{t}|W_{t}^*,Y_t,N_t\sim \mathcal{G}i\mathcal{G}(\nu+W_{t}^*-1/2,(Y_{t}-\delta)^2,\gamma^2+2c)$, and $X_{t}|W_{t}^{**},Y_{t},N_{t+1}\sim\mathcal{G}i\mathcal{G}(\nu+W_{t}^{**}-1/2+N_{t+1},(Y_t-\delta)^2,\gamma^2+2c+2\beta)$. 
        \item  $X_{t}|W_{t}^*,Y_t,N_t\sim\mathcal{G}a(\nu+\kappa+W_{t}^*,\gamma Y_t+c)$ and $X_{t}|W_{t}^{**},Y_{t},N_{t+1}\sim\mathcal{G}a(\nu+\kappa+W_{t}^{**}+N_{t+1},\gamma Y_t+c+\beta)$.
        \item  $X_{t}|W_{t}^*,Y_t,N_t\sim\mathcal{G}a(\nu+W_{t}^*+Y_t,\gamma+c)$ and $X_{t}|W_{t}^{**},Y_{t},N_{t+1}\sim\mathcal{G}a(\nu+W_{t}^{**}+Y_t+N_{t+1},\gamma+c+\beta)$.
    \end{enumerate}
\end{proposition}
The results are useful for deriving Bayesian parameter and latent-variable estimates using a data-augmentation approach and for designing an efficient sampler for posterior approximation.

\subsection{Posterior approximation}
We describe the posterior approximation for the observable GARG process here, and report details of the  GARG stochastic-volatility model $\mathcal{M}_1$ in Appendix \ref{sec:latent_GARG_sampler}. When $X_{1:T}$ is observed, we approximate the transition density in \eqref{mix:MGAgp} by 
\begin{equation}
\label{eq:observable_GARG_marginal_transition}
q_{K_{t}}(X_t\mid X_{t-1},\vartheta)
=
\sum_{z=0}^{K_{t}}
g_{\mathcal{GP}}
\left(z;\lambda,\beta X_{t-1}\right)
f_{\mathcal{G}a}
\left(X_t;\nu+z,c\right),
\end{equation}
where $\vartheta=(\mu,\varrho,\phi,\zeta)'$ is related to
$(\nu,\beta,c,\lambda)$ through \eqref{re-parametrization}. The corresponding approximated
conditional likelihood is
\begin{equation}
\label{eq:observable_GARG_marginal_likelihood}
L_{T}(\vartheta;X_{1:T})
=
\prod_{t=2}^{T}
q_{K_{t}}(X_t\mid X_{t-1},\vartheta).
\end{equation}
We do not fix the truncation level arbitrarily; instead, we exploit the tail bound established in Proposition~\ref{prop:bound}. For each transition, let $\theta_t=\beta X_{t-1}$.
The truncation level $K_{t}$ is selected as the smallest integer such that
\begin{equation}
\label{eq:GARG_tail_criterion}
B_{\mathrm{GP}}
\left(
K_{t};\theta_t,\lambda
\right)
\leq \bar{\alpha},
\end{equation}
where $B_{\mathrm{GP}}$ denotes the optimized exponential upper bound
established in Proposition~\ref{prop:bound}. Hence, $\Pr\!\left(
Z_t>K_{t}
\mid X_{t-1},\vartheta
\right)
\leq
B_{\mathrm{GP}}
\left(
K_{t};\theta_t,\lambda
\right)
\leq
\bar{\alpha}$. Since every Gamma component in the mixture integrates to one, the omitted
Generalized-Poisson probability mass equals the integrated mass omitted from the truncated Gamma mixture. Thus, $\bar{\alpha}$ provides an
explicit upper bound on the integrated truncation error. As a numerical diagnostic, we compare the transition log--density  at $K_{t}$ with that
obtained from a larger truncation level. Let $K_{t}^{+}=\min\{2K_{t},K_{\max}\}$ with $K_{\max}$ chosen high, e.g. $K_{\max} = 10^4$,
whenever $K_{t}^{+}>K_{t}$ we consider
\begin{equation}
\label{eq:GARG_truncation_criterion}
\Delta_{t}
=
\left|
\log q_{K_{t}^{+}}(X_t\mid X_{t-1},\vartheta)
-
\log q_{K_{t}}(X_t\mid X_{t-1},\vartheta)
\right|  \quad t = 2,\ldots, T.
\end{equation}
In the empirical implementation we use $\epsilon=10^{-6}$ as a reference
numerical tolerance and record whether $\Delta_t\leq\epsilon$.  As a further diagnostic, we compute the normalised contribution of the final retained mixture component,
\begin{equation}
\label{eq:GARG_boundary_diagnostic}
d_t=
\frac{
g_{\mathcal{GP}}(K_{t};\beta X_{t-1},\lambda)
f_{\mathcal{G}a}(X_t;\nu+K_{t},c)
}{
\sum_{z=0}^{K_{z,t}}
g_{\mathcal{GP}}(z;\beta X_{t-1},\lambda)
f_{\mathcal{G}a}(X_t;\nu+z,c)
},\quad t=2,\ldots,T.
\end{equation}
The implementation evaluates the mean and maximum of $d_t$ for each $t$.

We approximate the joint posterior distribution of the parameter $\vartheta$, its mean, and its quantiles via Markov chain Monte Carlo (MCMC), and generate random samples from the posterior distribution using a block Metropolis-Hastings (MH) sampling scheme \citep{RobCas2013}.

Given the admissible parameter space, the parameters must satisfy certain constraints. To improve the mixing of the MCMC chains, we transform the parameters into unconstrained coordinates as follows:
\begin{equation}
\label{eq:GARG_unconstrained_transform}
u_\mu=\log\mu,\qquad
u_\varrho=\log(\varrho/(1-\varrho)),\qquad
u_\phi=\log\phi,\qquad
u_\zeta=\log(\zeta-1).
\end{equation}
An MCMC iteration proposes all free transformed coordinates jointly, evaluates the transition likelihood, and accepts or rejects the parameter vector in a single MH step.

A joint Gaussian random-walk proposal is used for the vector $u = (u_\mu, u_\varrho, u_\phi, u_\zeta)'$,
$u^\star=u+S\varepsilon$, $\varepsilon\sim\mathcal{N}_{4}(0,I_{4})$, where $S$ is a $4 \times 4$ diagonal matrix and contains the coordinate-specific proposal scales.
The proposed values are transformed back to the constrained parameter space
before evaluating the marginal likelihood. Because the proposal is symmetric in $u$ but the prior is flat in
$(\mu,\varrho,\phi,\zeta)$, the transformed posterior contains the Jacobian $\log J(\vartheta) = 
\log\mu+\log\varrho+\log(1-\varrho)
+\log\phi+\log(\zeta-1)$.The MH
acceptance probability is therefore
\begin{equation}
\label{eq:GARG_block_acceptance}
a(\vartheta, \vartheta^\star) = 
\min\{
1,
\exp[
\log L_{T}(\vartheta^\star;X_{1:T})
- \log L_{T}(\vartheta;X_{1:T})
\}
+\log J(\vartheta^\star)-\log J(\vartheta)
]
\}.
\end{equation}

\section{Illustrations}\label{sec:numerical}

\subsection{Simulated Data}
A simulated dataset of $T=500$ observations is generated from a GARG(1) with $\mu=15$, $\varrho=0.7$, $\phi=1/3$ and $\zeta = 10/7$. All estimates are based on 30,000 iterations, 1,000 burn-in samples, and a thinning rate of 0.5. We report the raw MCMC outputs in Appendix \ref{app:numresults}.

\begin{figure}[t]
    \centering
    \setlength{\tabcolsep}{1pt}
    \begin{tabular}{ccc}    
    \multicolumn{3}{c}{\small (a) Correctly specified model ($GARG(1)$ with parameters $\mu$, $\varrho$ and $\zeta$)}\\
    \scriptsize $\mu$&\scriptsize  $\varrho$ &\scriptsize  $\zeta$\\
    \includegraphics[width=0.3\linewidth]{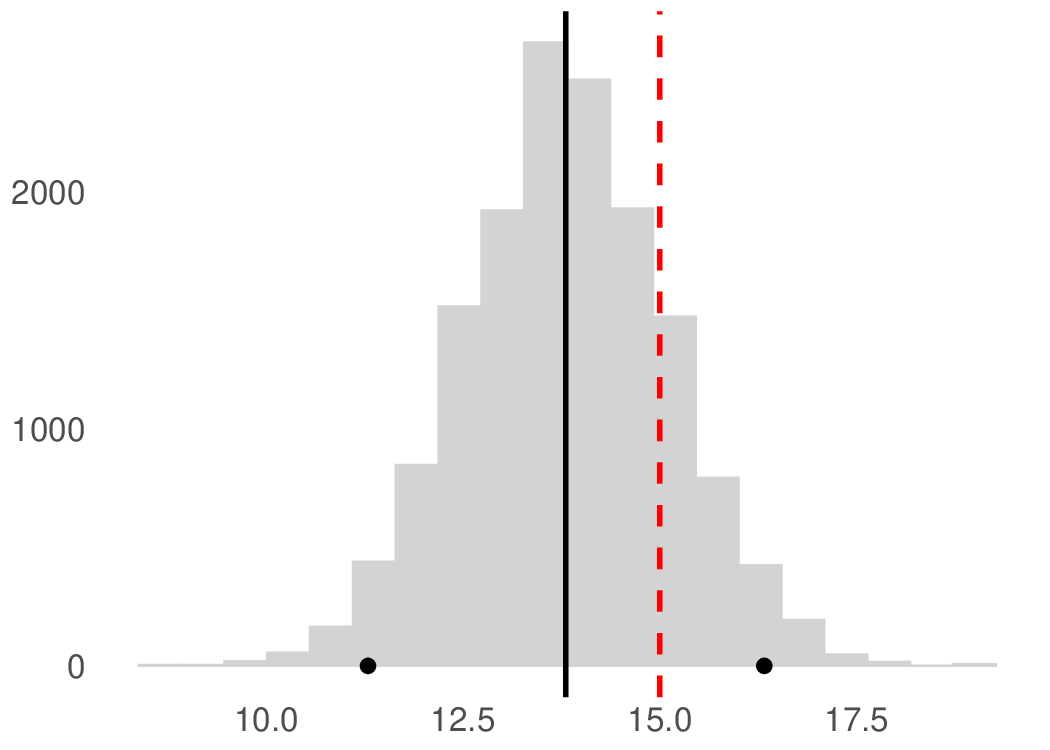}&\includegraphics[trim={0cm 0cm 0cm 0cm}, clip,width=0.3\linewidth]{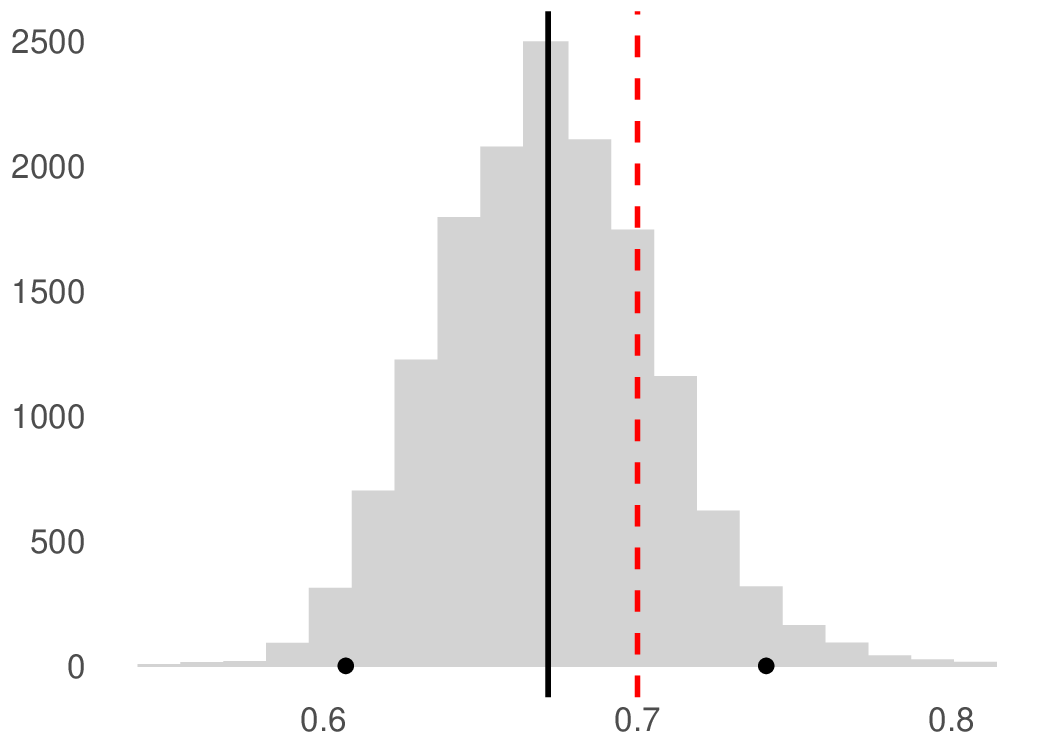}&\includegraphics[trim={0cm 0cm 0cm 0cm}, clip,width=0.3\linewidth]{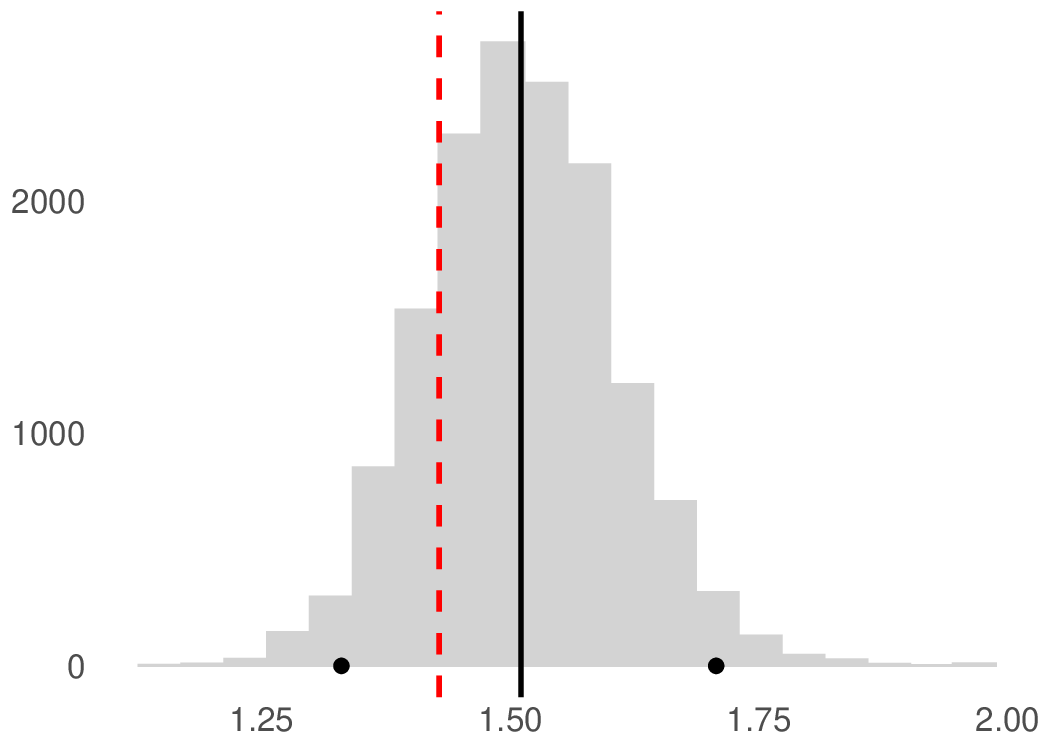}\\
    \multicolumn{3}{c}{\small (b) Misspecified model ($ARG(1)$ with parameters $\mu$ and $\varrho$)}\\
    \scriptsize $\mu$ for $\lambda=0.3$&\scriptsize  $\mu$ for $\lambda=0.6$ &\scriptsize   $\mu$ for $\lambda=0.9$\\
    \includegraphics[width=0.3\linewidth]{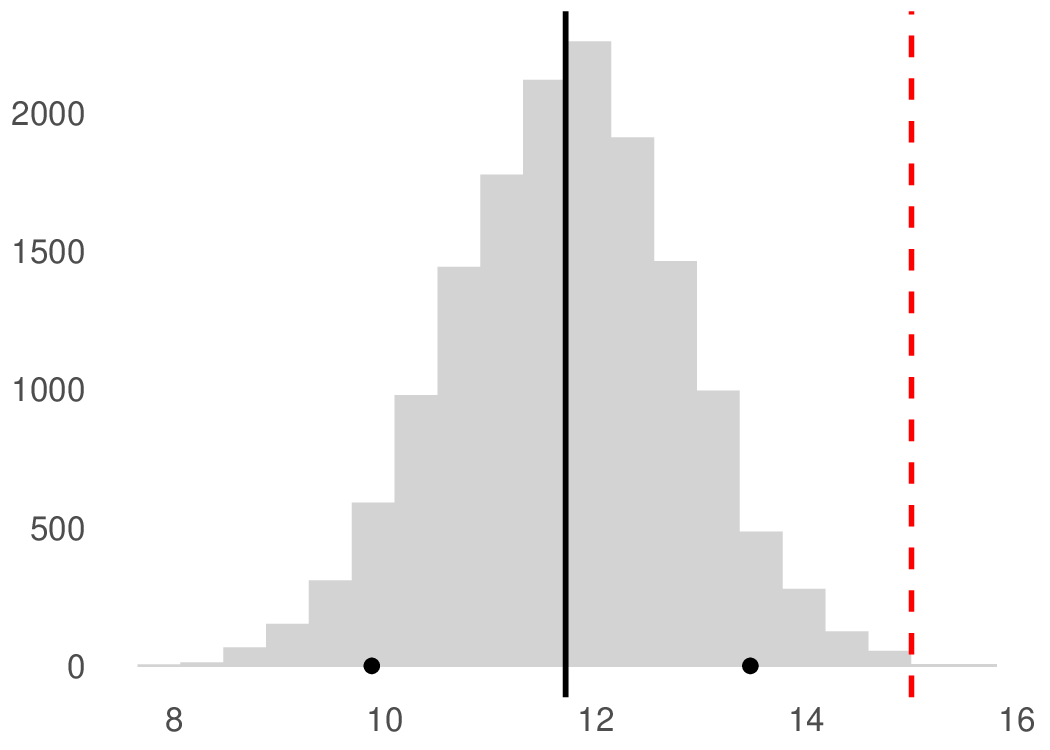}&\includegraphics[trim={0cm 0cm 0cm 0cm}, clip,width=0.3\linewidth]{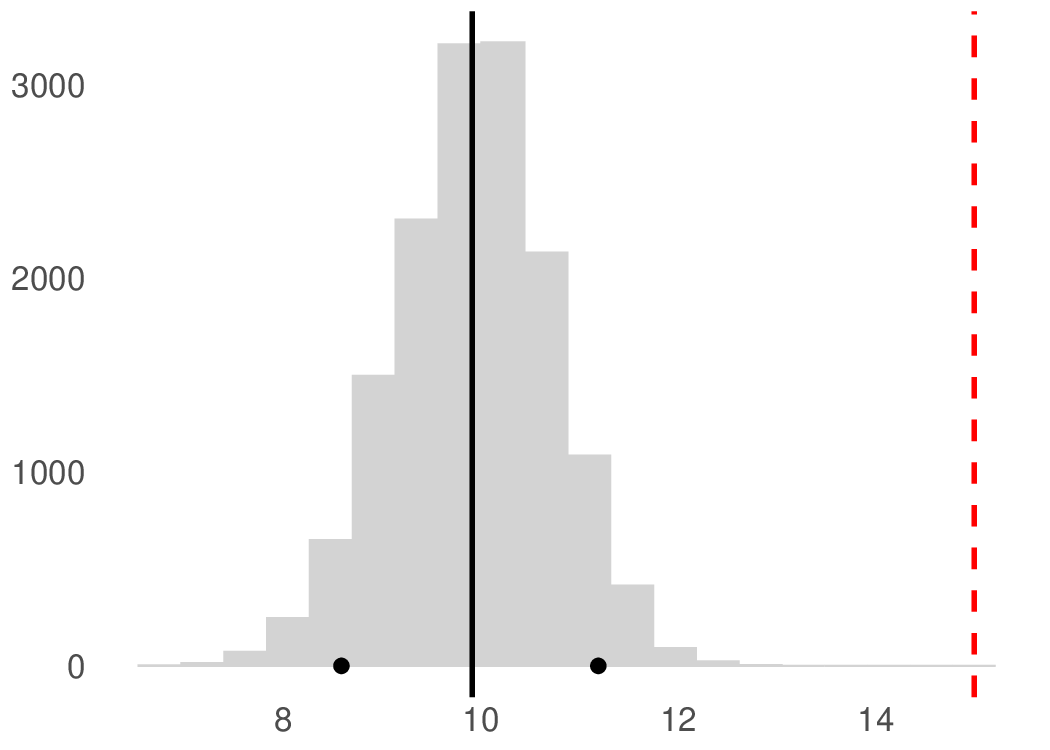}&\includegraphics[trim={0cm 0cm 0cm 0cm}, clip,width=0.3\linewidth]{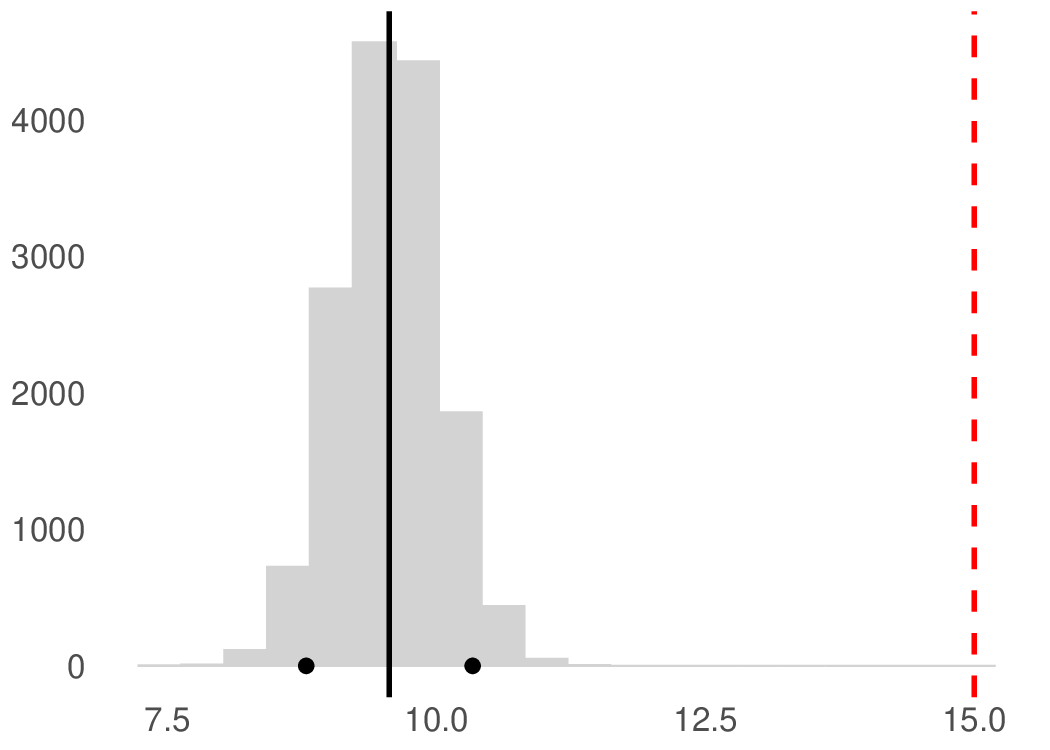}\\
    \scriptsize $\varrho$ for $\lambda=0.3$&\scriptsize  $\varrho$ for $\lambda=0.6$ &\scriptsize   $\varrho$ for $\lambda=0.9$\\
    \includegraphics[width=0.3\linewidth]{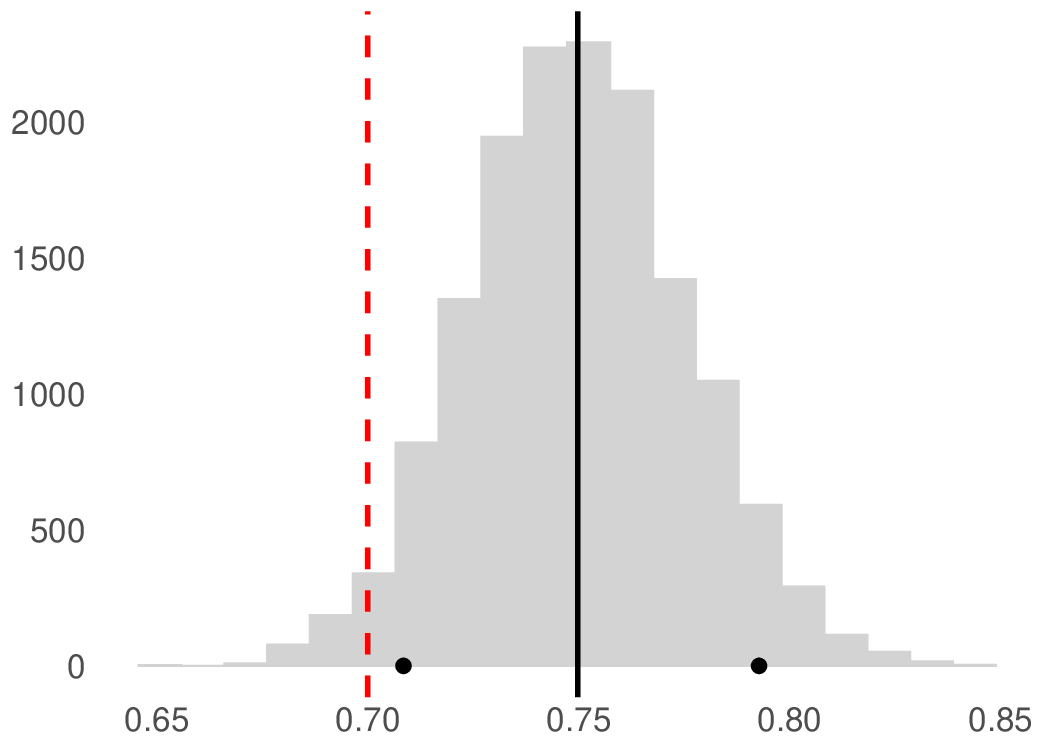}&\includegraphics[trim={0cm 0cm 0cm 0cm}, clip,width=0.3\linewidth]{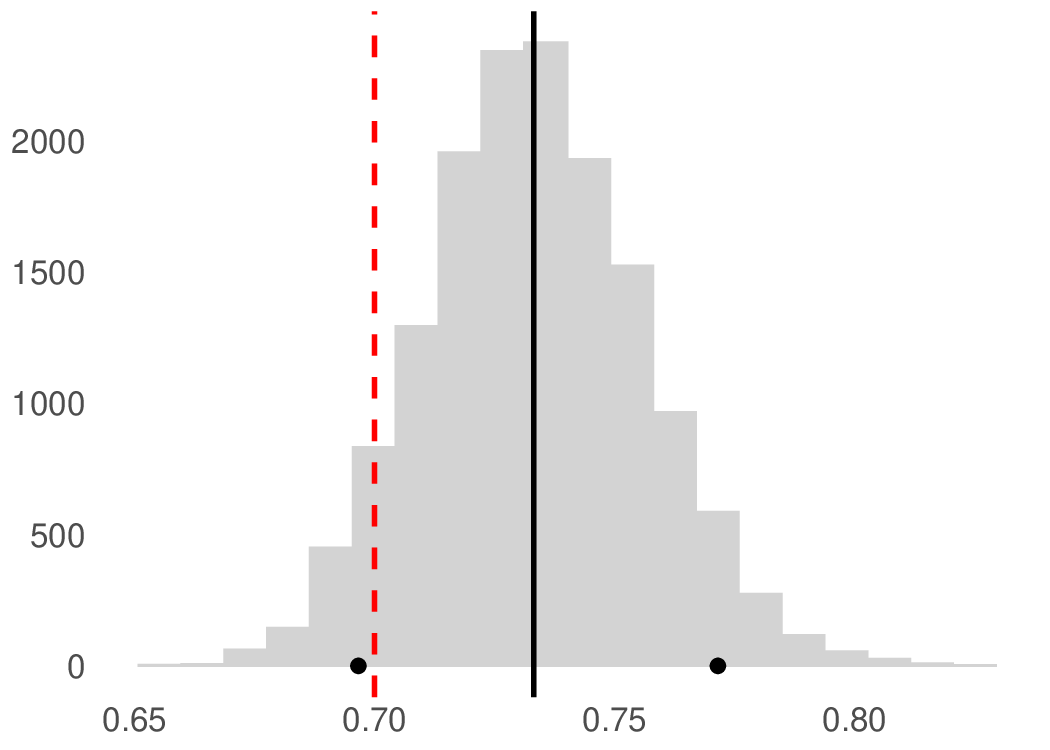}&\includegraphics[trim={0cm 0cm 0cm 0cm}, clip,width=0.3\linewidth]{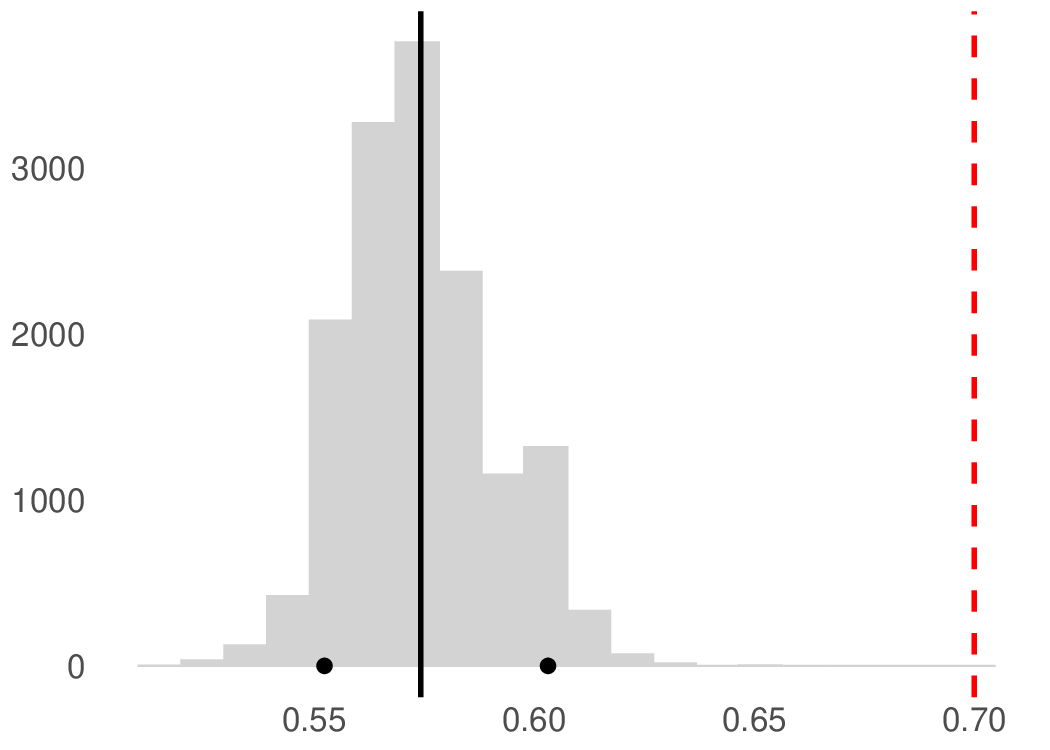}        \end{tabular}
    \caption{Estimated GARG$(1)$ in the correctly specified setting (top panel) and estimated ARG$(1)$ in the misspecified setting where a GARG$(1)$ true process is assumed with $\lambda\in\{0.3,0.6,0.9\}$ (bottom panel). In each plot: the posterior distribution of the GARG$(1)$ parameters (histogram), the parameter estimates (solid lines), their 90\% credible intervals (black dots), and their true values (vertical dashed lines).}
    \label{fig:GARGbias}
\end{figure}

Plots in panel (a) of Fig. \ref{fig:GARGbias} show the parameter estimates (posterior mean, solid lines) together with their posterior distribution approximated by MCMC (histograms) and their 95\% credible intervals (black dots). An identifiability constraint is needed; thus, we assumed $\phi=1/3$.
In this simulation exercise, we set $\phi=1/3$ to simplify estimation and mitigate potential difficulties arising from limited finite-sample information. The vertical dashed lines denote the true parameter values. A graphical inspection of the MCMC trace plots in Figure \ref{fig:GARGbiasMCMC} of the Supplementary Material shows convergence of the posterior approximation procedure. 

An illustration of the misspecification bias is given in Panel (b) of Fig. \ref{fig:GARGbias}. We assumed $T=500$ samples are generated from a GARG(1) with $\mu=15$, $\varrho=0.7$, $\phi=1/3$ and $\zeta\in\{10/7, 10/4, 10\}$, that is $\lambda\in\{0.3,0.6,0.9\}$. The plots show that both location and autoregressive parameter estimates (posterior means) are affected by bias (solid lines), and the true parameter values (dashed lines) do not fall within the posterior 90\% credible intervals (black dots) for the chosen values of $\lambda\in\{0.3,0.6,0.9\}$. In our experiments, the estimation bias becomes severe when $\lambda$ is above 0.3.

\subsection{Realized Volatility Modelling}
Realised volatilities (RVs) are widely used in financial econometrics as measures of market uncertainty \citep[e.g., see][]{andersen2003modeling}. They are an imperfect proxy for the latent volatility process, as market microstructure noise, discretisation error, and anomalous high-frequency observations can affect their measurement \citep{patton2011volatility, Bormetti01102020}. This provides a natural setting for assessing the GARG model's ability to accommodate atypical observations in realised volatility series.
\begin{figure}[t]
\centering
\begin{tabular}{c cc}
& \small AAPL & \small GOOGL \\

\raisebox{0.1\height}{\rotatebox{90}{\small In-sample, log scale}}
&
\includegraphics[width=0.45\linewidth]{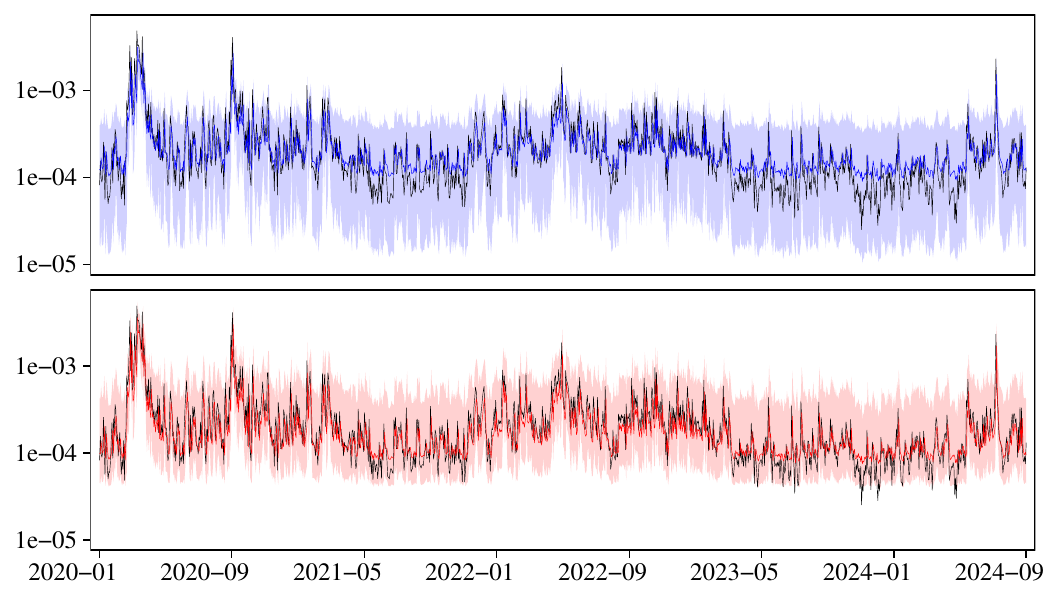}
&
\includegraphics[width=0.45\linewidth]{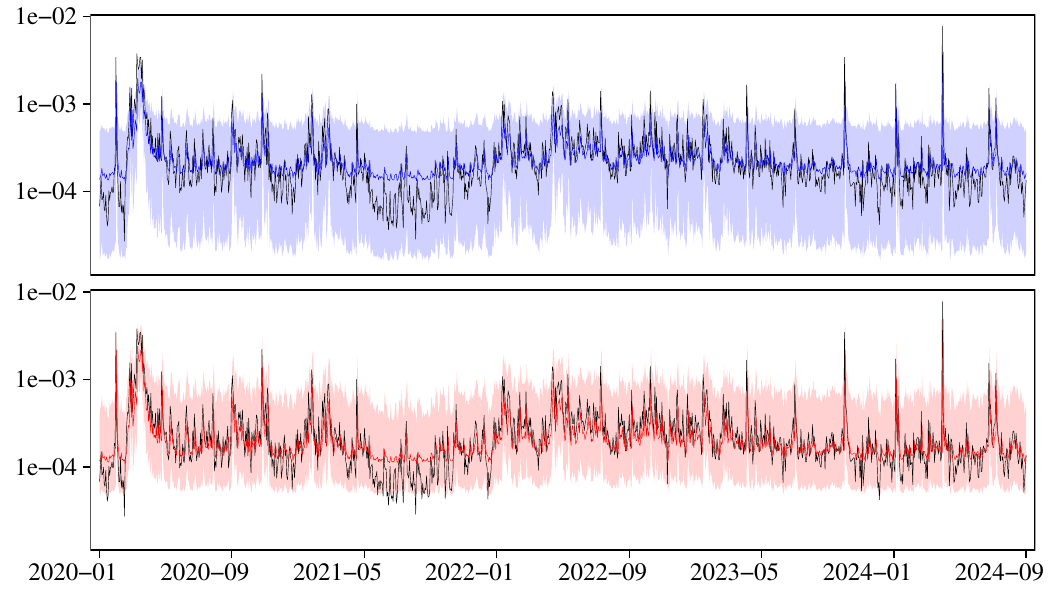}
\\[1ex]

\raisebox{0.4\height}{\rotatebox{90}{\small Out-of-sample}}

&
\includegraphics[width=0.45\linewidth]{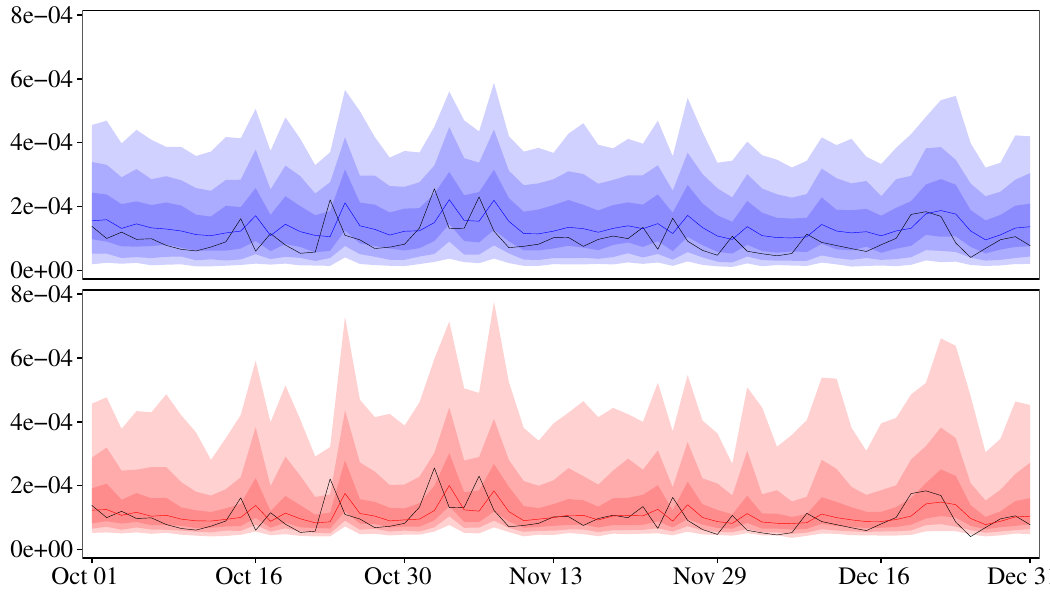}
&
\includegraphics[width=0.45\linewidth]{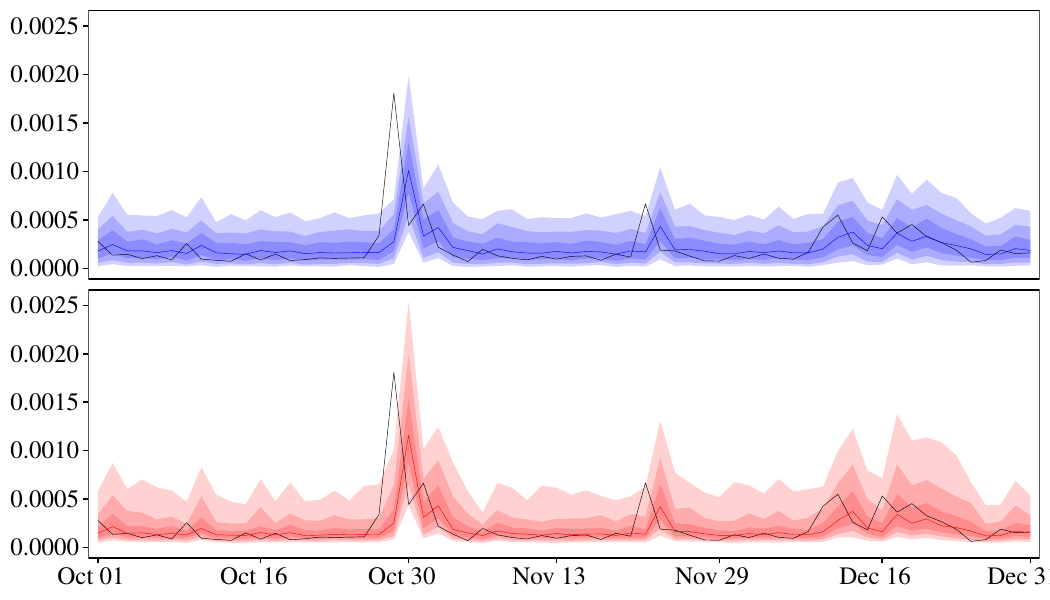}
\end{tabular}

\caption{$GARG(1)$ model (red) and $ARG(1)$ model (blue) point forecasts (lines), with their 95\% intervals (shades), for the realised volatility (black) of AAPL (left) and GOOGL (right) stocks. The first panel shows in-sample forecasts on a logarithmic scale, and the second panel shows the out-of-sample forecasts.}
\label{fig5}
\end{figure}

We consider the RV data from the VOLARE stock database \citep{cipollini2026volatility}, which provides a broad set of RVs measures constructed from high-frequency tick data. We focus on the RV kernel measure \citep{barndorff2008designing}, a widely used compromise between exploiting high-frequency information and limiting the impact of market microstructure noise. Our dataset covers 40 large U.S. stocks from January 2020 to December 2024 and lets us compare $GARG(1)$ and $ARG(1)$ models across a heterogeneous set of equities. The truncation diagnostics, reported in Table~\ref{tab:GARG_truncation_diagnostics} of the Supplement, support the approximation's numerical accuracy. The prescribed tail bound is attained in all specifications, while at least $99.3\%$ of the transitions satisfy $\Delta_t\leq\epsilon$ and the average boundary contributions of $d_t$ are negligible.

Figure \ref{fig5} reports the in-sample one-step-ahead forecast (January 2020 to September 2024) and the out-of-sample 5-step-ahead rolling forecasts (October to December 2024) for AAPL and GOOGL. $GARG(1)$ produces better forecasts during periods of extremely high and extremely low volatility.

\begin{table}[t]
\centering
\resizebox{0.8\textwidth}{!}{
\begin{tabular}{llcccc}
  \multicolumn{6}{c}{\textit{(a) AAPL and GOOGL RVs out--of--sample performance}}\\
\hline
Stock & Model & MAE & QLIKE & CRPS & Coverage (95\%) \\
\hline
\multirow{2}{*}{AAPL} & $GARG(1)$ & \textbf{ 3.414e-05} & \textbf{0.0781} & \textbf{2.657e-05} &  0.984 \\
& $ARG(1)$ &   4.879e-05 & 0.1133  &  3.569e-05  & 1.000 \\
\hline
\multirow{2}{*}{GOOGL} & $GARG(1)$ & \textbf{1.130e-04} &  0.2216 & \textbf{8.683e-05} & 0.969 \\
& $ARG(1)$ & 1.203e-04 & \textbf{0.2101} & 9.202e-05 & 0.969 \\
\hline
  \multicolumn{6}{c}{\textit{(b) All assets RVs}}\\
  \hline
Model & Sample & MAE & QLIKE & CRPS & Coverage (95\%) \\ 
  \hline
$GARG(1)$ & In-sample & \textbf{0.000126} & 0.172 & \textbf{0.000098} & \textbf{0.958} \\ 
  $ARG(1)$ & In-sample  & 0.000128 & \textbf{0.153} & 0.000102  & 0.961 \\ 
  $GARG(1)$ & Out-of-sample & \textbf{0.000074} & 0.167 & \textbf{0.000058} & \textbf{0.949} \\ 
  $ARG(1)$ & Out-of-sample  &0.000085 & 0.167 & 0.0000648 & 0.968\\
   \hline
\multicolumn{6}{c}{\textit{(c) Number of stocks, out of 40, for which GARG(1) outperforms ARG(1)}} \\
\hline
 & Sample & MAE & QLIKE & CRPS & Coverage (95\%) \\
  \hline
 & In-sample & 36/40 & 0/40 & 40/40 & 21/40 \\
 & Out-of-sample  & 40/40 & 20/40 & 40/40 & 18/40 \\
  \hline
\end{tabular}}
\caption{$GARG(1)$ and $ARG(1)$ forecasting performances. Panel (a)  AAPL and GOOGL RV performance; (b) Average performance across stocks; (c) Counts of the series where $GARG(1)$ outperforms $ARG(1)$ following the different metrics.}
\label{tab:rv_oos_performance}
\end{table}

Panel (a) of Table \ref{tab:rv_oos_performance} reports the overall out-of-sample performance. According to MAE and CRPS, $GARG(1)$ outperforms $ARG(1)$ in point and density forecasting for both AAPL and GOOGL, indicating a better predictive fit. QLIKE favours $ARG(1)$ only for GOOGL, whereas the coverage of $GARG(1)$ is either closer to the nominal level or identical. Panel (b) reports the in-sample and out-of-sample performance averaged across the 40 stocks in the VOLARE database. In-sample, $ARG(1)$ performs better according to QLIKE, while $GARG(1)$ achieves lower MAE and CRPS and better-calibrated coverage. Out-of-sample, $GARG(1)$ improves MAE, CRPS, and coverage, while the models perform equally according to QLIKE. Panel (c) reports the number of stocks for which $GARG(1)$ outperforms $ARG(1)$. The results confirm the systematic out-of-sample gains in MAE and CRPS, with $GARG(1)$ outperforming $ARG(1)$ for all 40 stocks. Overall, this evidence supports the GARG specification’s ability to limit overfitting and accommodate overdispersion. The scatter plots in Figures \ref{fig:realized-arg-garg-distributional}-\ref{fig:realized-arg-garg-distributional}  of the Supplementary Materials report the $ARG(1)$ and $GARG(1)$ forecasting performances for each stock (dots) and for each performance measure (different plots).

\subsection{Stochastic Volatility Modelling}
We present a stochastic volatility application to assess whether the $GARG(1)$ specification robustifies existing models against tail risk. We adopt the $GARG(1)$ stochastic volatility (SV) model, $\mathcal{M}_1$, described in Definition \ref{defin:statespace}. We consider the series of daily log-returns obtained from the VOLARE stock database i.e. $Y_t = \log(P_t/P_{t-1})$, where $P_t$ is the closing price on trading day $t$.  Section \ref{sec:latent_GARG_sampler} of the Supplementary Materials describes the prior specification and sampling strategy for this model.
We compare the performance of the $GARG(1)$ against the $ARG(1)$ specification and show that $GARG(1)$ provides additional flexibility in modelling outlier observations, comparable point forecasts, and improved calibrated forecasts both in-sample and out-of-sample compared to $ARG(1)$. 
\begin{figure}[p]
\centering
\begin{tabular}{ccc}
& \small AAPL & \small GOOGL \\

\raisebox{1.2\height}{\rotatebox{90}{\small Log-returns}}
&
\includegraphics[width=0.42\linewidth]
{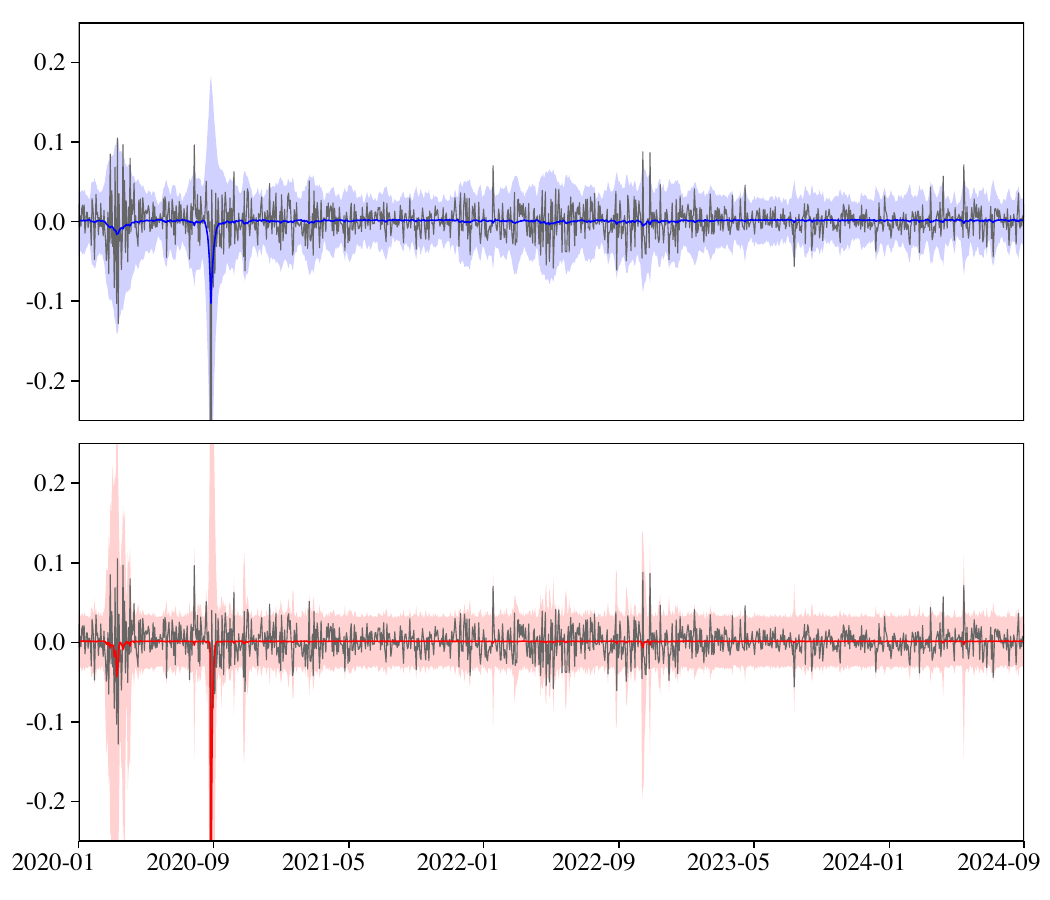}
&
\includegraphics[width=0.42\linewidth]
{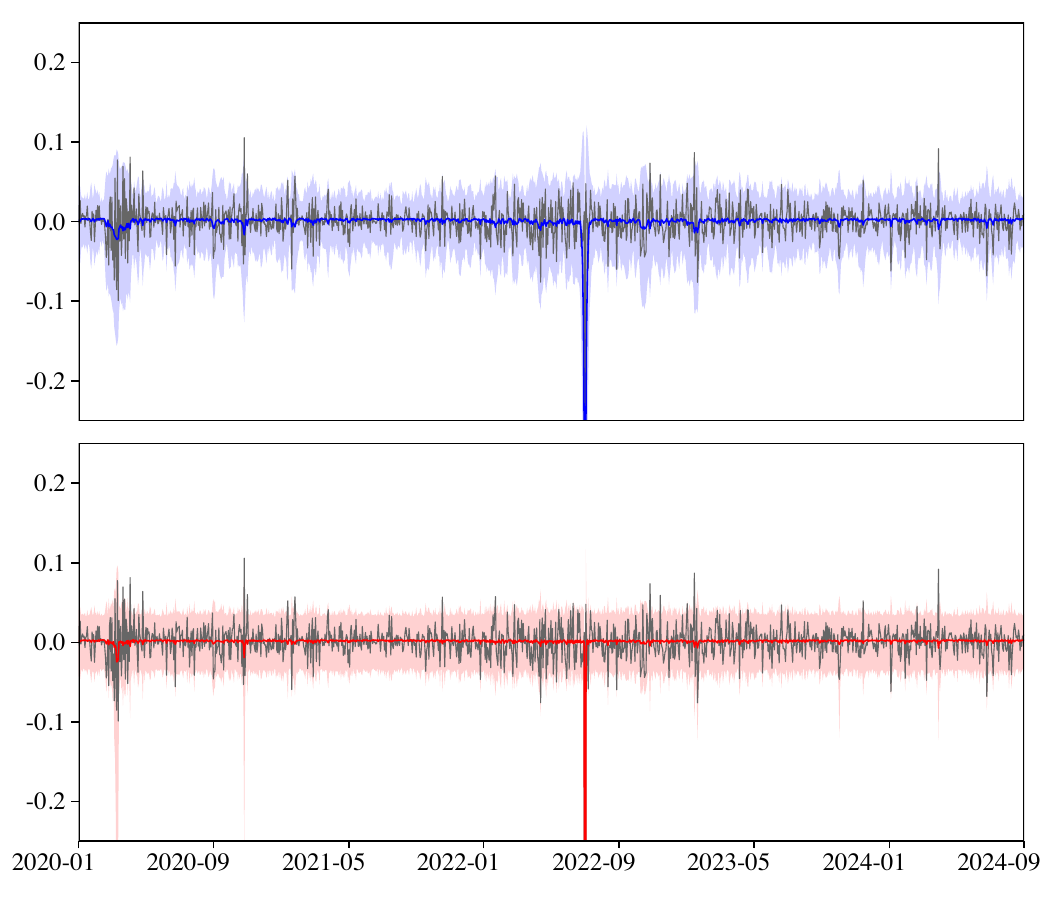}
\\[1ex]
\raisebox{0.6\height}{\rotatebox{90}{\small Stochastic Volatility}}
&
\includegraphics[width=0.42\linewidth]
{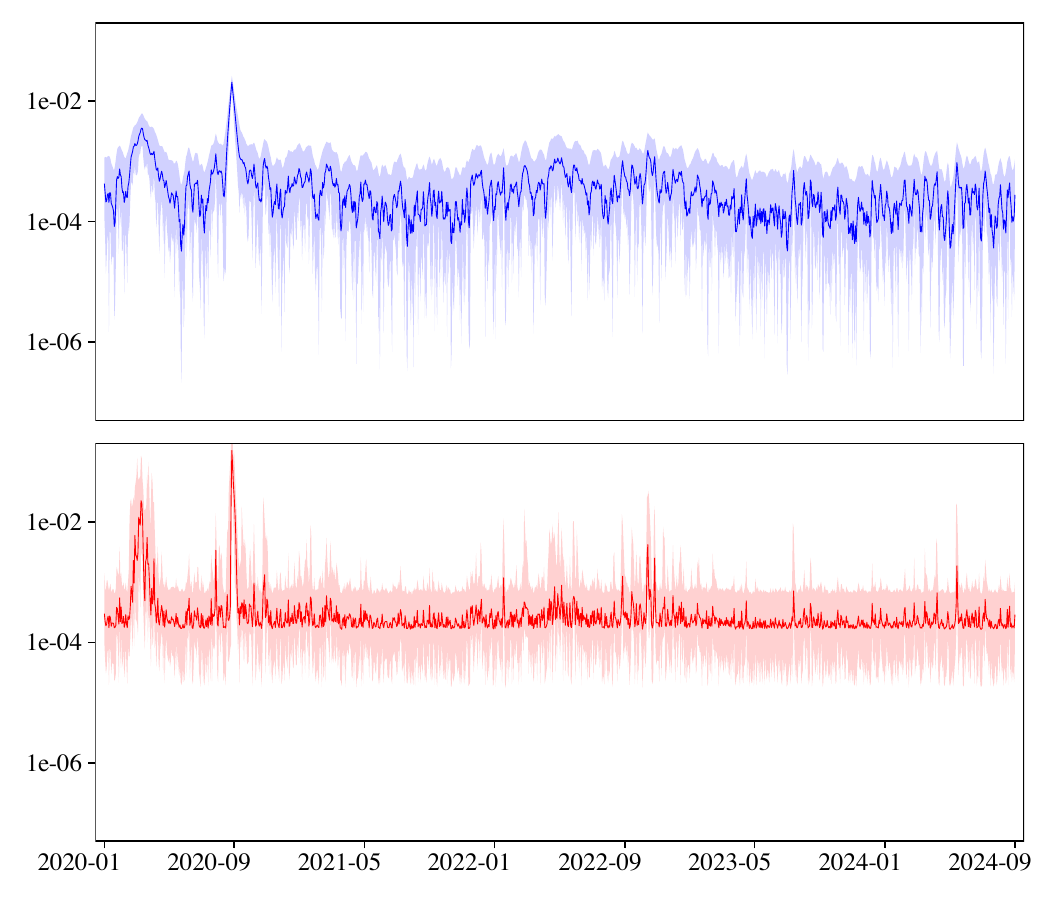}
&
\includegraphics[width=0.42\linewidth]
{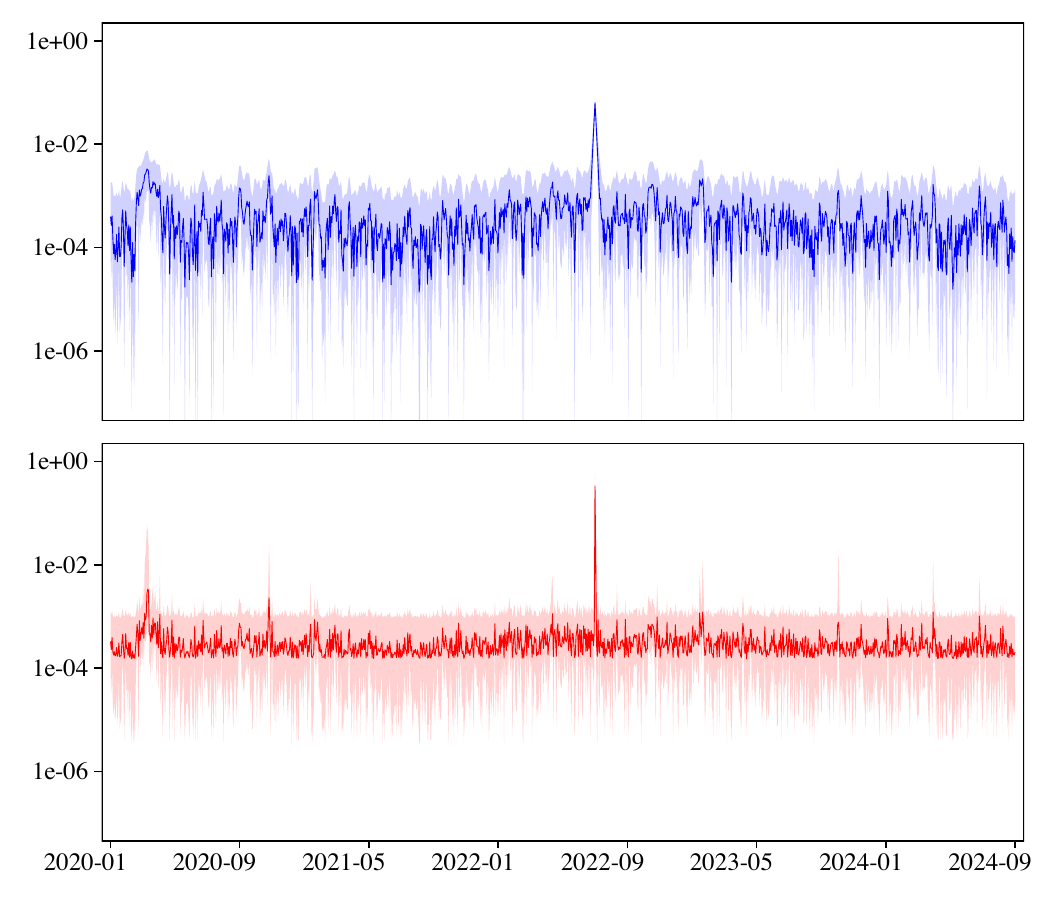}
\\[1ex]
\raisebox{0.35\height}{\rotatebox{90}{\small Quantile decomposition}}
&
\includegraphics[width=0.42\linewidth, trim=0 1.7cm 0 0, clip]
{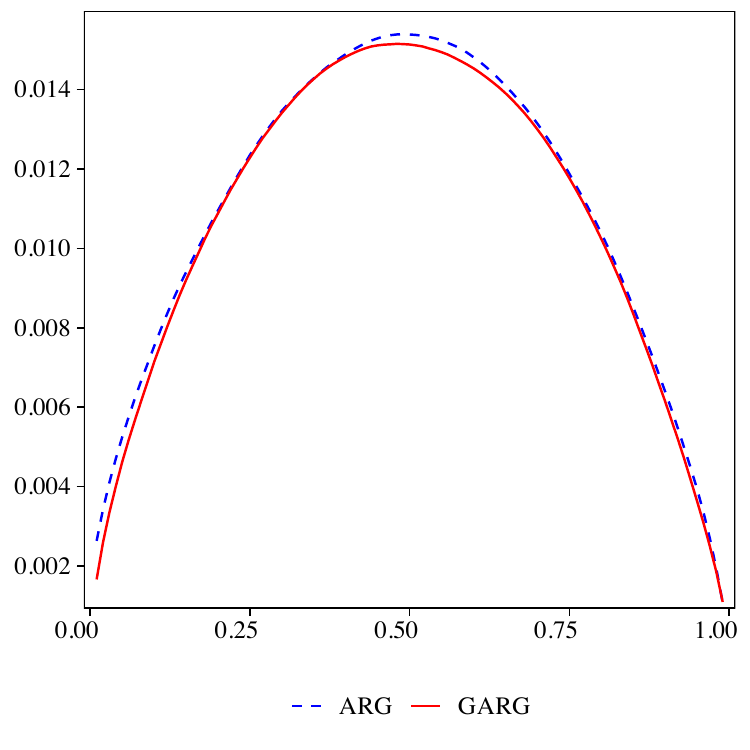}
&
\includegraphics[width=0.42\linewidth, trim=0 1.7cm 0 0, clip]
{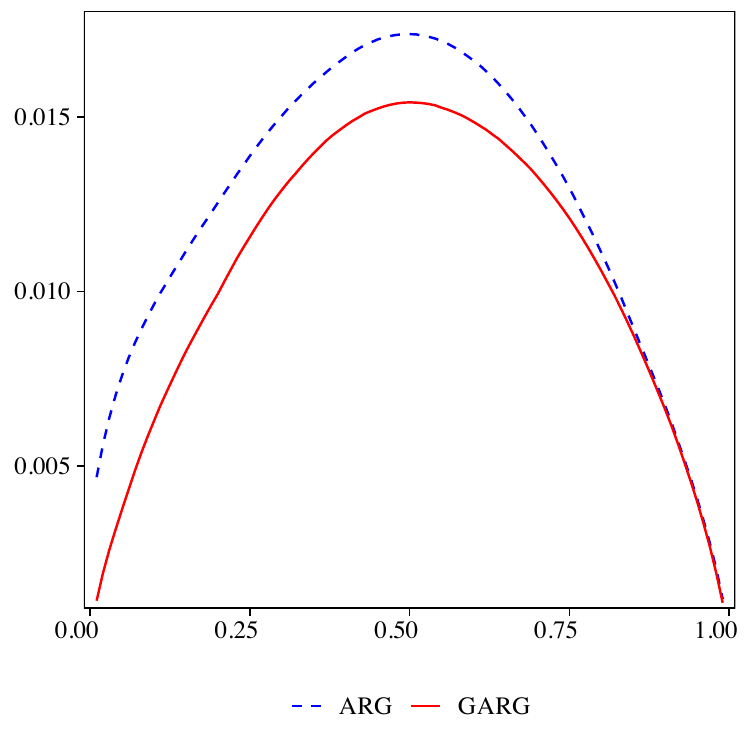}
\end{tabular}

\caption{In-sample results for the $ARG(1)$ and $GARG(1)$  latent-volatility
models for AAPL and GOOGL. In each panel, the upper subplot reports the $ARG(1)$ model in blue, while the lower subplot reports the
$GARG(1)$ model in red. The first row shows the observed returns in black, together with the posterior predictive medians and 95\% posterior predictive intervals. The second row reports the posterior medians and 95\% credible intervals of the stochastic volatility on a logarithmic scale. The third row reports the quantile decomposition, showing the mean quantile score as a function of the quantile level in sample. }
\label{fig:insample_latent_arg_garg}
\end{figure}

The top and middle panels of Figure \ref{fig:insample_latent_arg_garg} compare the in-sample forecasts produced by the $GARG(1)$ (red) and $ARG(1)$ (blue) specifications for the log-return series and stochastic volatility, respectively. Both panels indicate that the $GARG(1)$ specification is more robust to extreme events than the $ARG(1)$ specification. The bottom panel presents the quantile decomposition diagnostic described in \cite{gneiting2011comparing}. For both AAPL and GOOGL, this diagnostic suggests that the $GARG(1)$ model is better calibrated than the $ARG(1)$ model, as the hump-shaped curve for $GARG(1)$ lies below the corresponding curve for $ARG(1)$.

\begin{table}[t]
\centering
\resizebox{0.8\textwidth}{!}{
\begin{tabular}{llcccc}
\multicolumn{6}{c}{\textit{(a) AAPL and GOOGL SVs}}\\
\hline
\multicolumn{6}{c}{\textit{(a.1) AAPL SVs}}\\
 Model & Sample  & MAE & QLIKE & CRPS & Coverage (95\%) \\
\hline
$GARG(1)$ & In--sample & \textbf{0.0151} & 1.1334
& \textbf{0.0104} & 1.000 \\
$ARG(1)$& In--sample & 0.0152 & \textbf{1.1065}
& 0.0107 & \textbf{0.991} \\
$GARG(1)$& Out--of--sample  & 0.0089 & 1.5934
& 0.0066 & 1.000 \\
$ARG(1)$& Out--of--sample   & 0.0089 & \textbf{1.5326}
& 0.0066 & 1.000 \\
\hline
\multicolumn{6}{c}{\textit{(a.2) GOOGL SVs}}\\
$GARG(1)$& In--sample  & \textbf{0.0148} & 1.0922
& \textbf{0.0101} & \textbf{0.989} \\
$ARG(1)$& In--sample  & 0.0169 & \textbf{1.0889}
& 0.0119 & 0.993 \\
$GARG(1)$& Out--of--sample  & 0.0138 & \textbf{1.3609}
& \textbf{0.0099} & \textbf{0.938} \\
$ARG(1)$& Out--of--sample & \textbf{0.0136} & 1.4679
& 0.0101 & 0.984 \\
\hline
\multicolumn{6}{c}{\textit{(b) All assets SVs}}\\
  \hline
Model & Sample  & MAE & QLIKE & CRPS & Coverage (95\%) \\ 
\hline
$GARG(1)$ & In-sample & \textbf{0.014624} & \textbf{1.1152} & \textbf{0.010070} & 0.991 \\
$ARG(1)$ & In-sample & 0.014773 & 1.1501 & 0.010310 & \textbf{0.984} \\
$GARG(1)$ & Out-of-sample & \textbf{0.011806} & 1.9126 & \textbf{0.008781} & \textbf{0.963} \\
$ARG(1)$ & Out-of-sample & 0.011829 & \textbf{1.8950} & 0.008837 & 0.965 \\
\hline
\multicolumn{6}{c}{\textit{(c) Number of stocks, out of 40, for which GARG(1) outperforms ARG(1)}} \\
\hline
 & In-sample  & 21/40 & 27/40 & 35/40 & 6/40 \\
 & Out-of-sample  & 27/40 & 22/40 & 31/40 & 10/40 \\
\hline
\end{tabular}}
\caption{$GARG(1)$-SV and $ARG(1)$-SV forecasting performances. Panel (a)  AAPL and GOOGL SV performance; (b) Average performance across stocks; (c) Counts of the series where $GARG(1)$ outperforms $ARG(1)$ following the different metrics.}
\label{tab:average_forecasting_performance_stoc}
\end{table} 

Panel (a) of Table \ref{tab:average_forecasting_performance_stoc} reports the results for AAPL and GOOGL. In-sample, $GARG(1)$ generally achieves lower MAE and CRPS, while $ARG(1)$ performs better according to QLIKE. Out-of-sample, the models perform similarly for AAPL, whereas $GARG(1)$ provides better density forecasts and more accurate coverage for GOOGL, despite its slightly higher MAE.
Panel (b) of Table \ref{tab:average_forecasting_performance_stoc} reports the in-sample and out-of-sample predictive performance of the $GARG(1)$ and $ARG(1)$ stochastic volatility specifications, averaged across the 40 stocks in the VOLARE database. In-sample, $GARG(1)$ achieves lower MAE, QLIKE, and CRPS, whereas $ARG(1)$ provides coverage closer to the nominal level. Out-of-sample, $GARG(1)$ performs better according to MAE and CRPS and provides better-calibrated coverage, while $ARG(1)$ achieves a slightly lower QLIKE. The counts in Panel (c) reinforce these findings: $GARG(1)$ outperforms $ARG(1)$ for most stocks according to MAE, QLIKE, and especially CRPS, both in and out of sample, although $ARG(1)$ more frequently provides coverage closer to the nominal level. Overall, the evidence favours $GARG(1)$ for point and density forecast accuracy.

The scatter plots in Figures \ref{fig:latent-arg-garg-point}-\ref{fig:latent-arg-garg-distributional} of the Supplementary Materials report the $ARG(1)$ and $GARG(1)$ forecasting performances for each stock (dots) and for each performance measure (different plots). In conclusion, when evaluating distribution tails is relevant for the application $GARG(1)$ should be preferred.

\section{Conclusion}\label{sec:conclusion}
This paper introduced a new flexible and tractable class of Generalised autoregressive gamma processes (GARG) that includes the standard autoregressive gamma model as a special case. We established optimal truncation results based on exponential concentration bounds and derived key properties, including stationarity, a thinning representation, a continuous-time limit, and an exponentially affine conditional Laplace transform. We also extended exact filtering and smoothing results to GARG state-space models. Simulation experiments provide the misspecification bias level when tails are not properly modelled. Real data illustrations on realised and stochastic volatility show the good forecasting ability of the GARG processes. Across a broad cross-section of assets, GARG generally improves point and density forecasts, with particularly consistent gains in MAE and CRPS. The overall results indicate that the additional flexibility of GARG translates into robust predictive gains, especially out of sample.

\bibliographystyle{apalike}
\bibliography{sample}

\vfill
\newpage

\appendix

\clearpage
\newpage
\begin{center}
{\Large \bf Supplement to\\\vspace{12pt}
Generalised Autoregressive Gamma Processes\\
\vspace{5pt}\large
Federico Bassetti, Roberto Casarin, Antonio Peruzzi}
\vspace{12pt}
\end{center}

\renewcommand{\thesection}{A}
\renewcommand{\theequation}{A.\arabic{equation}}
\renewcommand{\thedefinition}{A.\arabic{definition}}
\renewcommand{\thefigure}{A.\arabic{figure}}
\renewcommand{\thetable}{A.\arabic{table}}
\setcounter{table}{0}
\setcounter{figure}{0}
\setcounter{equation}{0}
\setcounter{definition}{0}

\section{Definitions}
This section presents the parametrization of the distributions used in this paper.

\begin{definition}[Generalised Inverse Gaussian]\label{distr:gig}
A Generalised Inverse Gaussian (GIG) random variable $X \sim \mathcal{G}i\mathcal{G} (\lambda, \chi, \psi)$ has the following pdf:
\begin{equation*}
\label{eq:gig_pdf}
f_{\mathcal{G}i\mathcal{G}}(x;\lambda, \chi, \psi ) = \left(\sqrt{\frac{\psi}{\chi}}\right)^{\lambda}\frac{1}{2K_{\lambda}(\sqrt{\chi \psi})}x^{\lambda-1}\exp\left(-\frac{1}{2}\left(\chi\frac{1}{x} + \psi x\right)\right),\quad x\geq 0
\end{equation*}
with $\lambda\in\mathbb{R}$, $\chi>0$ and $\psi>0$, where $K_{\lambda}(z)$ is the modified Bessel function of the second kind of order $\lambda$.
\end{definition}
The Gamma distribution $\mathcal{G}a\left(k,\vartheta\right)$ with shape $k>0$ and rate $\vartheta>0$ is a special case of GIG distribution for $\lambda=k$, $\psi=2\vartheta$ and $\chi=0$. 

\begin{definition}[Non-central Gamma]\label{distr:ncga}
A Non--central Gamma ($\mathcal{NG}a$) random variable $X\sim\mathcal{NG}a(\nu,\beta,c)$ has pdf
\begin{equation*}
    f_{\mathcal{NG}a}(x; \nu,\beta,c)=\sum_{n=0}^{\infty}\frac{1}{\Gamma(\nu+n)}c^{\nu+n}x^{\nu+n-1}e^{-cx}\frac{1}{n!}\beta^{n}e^{-\beta},\quad x>0
\end{equation*}
with $\nu,\beta,c>0$.
\end{definition}
The Gamma distribution $\mathcal{G}a\left(k,\vartheta\right)$ with shape $k>0$ and rate $\vartheta>0$ is a special case of $\mathcal{NG}a$ for $\nu=k$, $c=\vartheta$ and $\beta=0$.

\begin{definition}[Generalised Beta Prime of the Second Kind]\label{distr:beta}
A second--kind Generalised Beta Prime random variable $X\sim\mathcal{GB}2(\alpha,\beta,\kappa,p,q)$ has pdf
\begin{equation*}
    f_{\mathcal{GB}2}(x ; \alpha,\beta,\kappa,p,q)=\frac{|\alpha|x^{\alpha p-1}(1-(1-\kappa)(x/\beta)^{\alpha})^{q-1}}{\beta^{\alpha p}B(p,q)(1+\kappa(x/\beta)^{\alpha})^{p+q}},\quad 0<x^{\alpha}<\frac{\beta^{\alpha}}{1-\kappa}
\end{equation*}
with $\alpha\neq0$, $0\leq\kappa\leq1$, $\beta,p,q>0$.
\end{definition}

\begin{definition}[Normal--gamma]\label{distr:ng}
A Normal--gamma random variable $X \sim \mathcal{NG}(\mu, \alpha,\gamma,\nu)$ has the following pdf
\begin{align}
f_{\mathcal{NG}}(x;\mu, \alpha,\gamma,\nu)= \left(\frac{\alpha^2-\gamma^2}{2}\right)^{\nu}\frac{\sqrt{2}|x-\mu|^{\nu-\frac{1}{2}}}{\sqrt{\pi}\Gamma(\nu)\alpha^{\nu-\frac{1}{2}}}K_{\nu-\frac{1}{2}}(\alpha|x-\mu|)e^{\gamma(x-\mu)},\quad x\in\mathbb{R}
\end{align}
with $\mu,\gamma\in\mathbb{R}$, $\alpha>|\gamma|$, and $\nu>0$.
\end{definition}

\begin{definition}[Sichel]\label{distr:s}
A Sichel random variable $Z \overset{d} \sim  \mathcal{S}(\lambda, \chi, \psi)$ has pmf:
\begin{equation*}
\label{eq:sichel_pdf}
f_{\mathcal{S}}(z; \lambda, \chi, \psi) = \left(\sqrt{\frac{\psi}{\psi+2}}\right)^{\lambda}\left(\frac{\chi}{\psi+2}\right)^{z/2}\frac{1}{z!}\frac{K_{\lambda+z}\left(\sqrt{\chi(\psi+2)}\right)}{K_{\lambda}(\sqrt{\chi\psi})},\text{   }z\ge 0.
\end{equation*}
\end{definition}
A Sichel random variable is obtained by taking a Poisson ($\mathcal{P}$) random variable $Z \overset{d} \sim \mathcal{P}(X)$ and allowing its mean $X$ to be a random draw from a GIG ($\mathcal{G}i\mathcal{G}$) distribution,  $X \overset{d} \sim \mathcal{G}i\mathcal{G}(\lambda, \chi, \psi)$. A Negative Binomial random variable $K \overset{d} \sim \mathcal{NB}(\omega,p)$ is a special case of a $\mathcal{S}\left(\lambda, \chi, \psi \right)$ random variable as $\chi$ tends to zero. A $\mathcal{NB}$ has mass function given by:
\begin{equation*}
\label{eq:binomial_pdf}
g_{\mathcal{NB}}(k \vert \omega, p) = \frac{\Gamma(\omega + k )}{\Gamma(\omega)\Gamma(k+1)}p^{k}(1-p)^{\omega}.
\end{equation*}

\renewcommand{\thesection}{B}
\renewcommand{\theequation}{B.\arabic{equation}}
\renewcommand{\thedefinition}{B.\arabic{definition}}
\renewcommand{\thefigure}{B.\arabic{figure}}
\renewcommand{\thetable}{B.\arabic{table}}
\setcounter{table}{0}
\setcounter{figure}{0}
\setcounter{equation}{0}
\setcounter{definition}{0}

\section{Proofs}

In this Appendix, we collect all the proofs.

\subsection{{Proof of Section \ref{sec:Gnon-central-gamma}}}\label{AppendixProofSecGNGa}

\begin{proof}[Proof of Proposition \ref{prop:mixture}]
From Th 3.1 in \cite{finner2015some} if $Z$ is $\mathcal{GP}(\lambda,\theta)$ its pmf
can be written as 
\begin{equation*}
    g_{\mathcal{GP}}(z;\lambda,\theta)=\sum_{n=1}^{z} g_{\mathcal{BT}}(z;\lambda,n)g_{\mathcal{P}}(n;\theta),\quad z=1,2,\ldots
\end{equation*}
 and $g_{\mathcal{GP}}(0;\lambda,\theta)=1 \cdot e^{-\theta}=g_{\mathcal{BT}}(0;\lambda,0)g_{\mathcal{P}}(0;\theta)
$. Thus, the pmf of a $\mathcal{GP}$ is a mixture of Borel
--Tanner's distributions with the standard Poisson mixing distribution. Equivalently, we can say if $Z|N\sim{BT}(\lambda,N)$ and $N\sim\mathcal{GP}(0,\theta)$ then $Z\sim\mathcal{GP}(\lambda,\theta)$. It follows from the definition of $\mathcal{GNG}a(\nu,\theta,c,\lambda)$ that
\begin{align*}
&f_{\mathcal{GNG}a}(x;\nu,\theta,c,\lambda)=\sum_ {z=0}^{\infty} f_{\mathcal{G}a}(x;\nu+z,c)g_{\mathcal{GP}}(z;\lambda,\theta)\\
&=f_{\mathcal{G}a}(x;\nu,c)g_{\mathcal{P}}(0;\theta)+
\sum_ {z=1}^{\infty} f_{\mathcal{G}a}(x;\nu+z,c)
\sum_{n=1}^{z} g_{\mathcal{BT}}(z;\lambda,n)g_{\mathcal{P}}(n;\theta)\\
&=f_{\mathcal{G}a}(x;\nu,c)e^{-\theta}+\sum_ {n=1}^{\infty}\left( 
\sum_{z=n}^{\infty} f_{\mathcal{G}a}(x;\nu+z,c)g_{\mathcal{BT}}(z;\lambda,n)\right)g_{\mathcal{P}}(n;\theta)\\
&=\sum_ {n=0}^{\infty}\left( 
\sum_{z=n}^{\infty} f_{\mathcal{G}a}(x;\nu+z,c)g_{\mathcal{BT}}(z;\lambda,n)\right)g_{\mathcal{P}}(n;\theta).
\end{align*}
\end{proof}

\begin{proof}[Proof of Proposition \ref{prop:moments1}]
The mgf
of $X\sim\mathcal{GNG}a(\nu,\theta,c,\lambda)$ is given by 
\begin{align*}
   M_{X}(u)&=\mathbb{E}(\mathbb{E}(e^{X u}|Z))=\left(\frac{c}{c-u}\right)^{\nu}\mathbb{E}\left(\left(\frac{c}{c-u}\right)^{Z}\right)\\
   &=\varphi(u;\nu,c)\exp(-\theta/\lambda(W(-\lambda\varphi(u;1,c)\exp(-\lambda))+\lambda)),
\end{align*}
where $\varphi(u;a,b)=(b/(b-u))^{a}$ is the mgf of $\mathcal{G}a(a,b)$ and $W(u)$ is the Lambert $W$ function defined as $W(u)\exp(W(u))=u$. The second line follows from the pgf formula of a GP variable given in \cite{Ambagaspitiya_Balakrishnan_1994}. See also \cite[][ ch.9]{ConFam2006}. Using the Lambert $W$ function properties $$W(-\lambda z\exp(-\lambda))/\lambda=(-z\exp(-\lambda))\exp(-(W(-\lambda\exp(-\lambda)z)))\rightarrow -z\exp(-W(0))$$ as $\lambda\rightarrow 0$, and $W(0)=0$. It follows that for $\lambda\rightarrow 0$, $M_{X}(u)\rightarrow \varphi(u;\nu,c)\exp(-\theta(-\varphi(u;1,c)+1))$ which is the mgf of a Non--central gamma distribution.
\end{proof}

\begin{proof}[Proof of Proposition \ref{prop:moments2}]
Assume $\nu,\theta,c>0$ and $0\leq\lambda<1$.

\par\noindent \textit{i)} The $k$th derivative of the mgf
$\varphi(u)=\varphi(u;a,b)$ of the gamma distribution
$\mathcal{G}a(a,b)$ satisfies
\begin{equation*}
    \varphi^{(k)}(u)
    =\frac{1}{(b-u)^k}\varphi(u;a,b)
    \prod_{j=1}^{k}(a+j-1).
\end{equation*}
Conditioning on $Z$ and setting $a=\nu+Z$, $b=c$ and $u=0$,
one obtains the $k$th non--central moment of the Generalised
non--central gamma distribution $\mathcal{GNG}a(\nu,\theta,c,\lambda)$:
\begin{align*}
    \mu_X^{(k)}
    &=\mathbb{E}\!\left[\mathbb{E}(X^k\mid Z)\right]
    =\frac{1}{c^k}\mathbb{E}\!\left[
      \prod_{j=1}^{k}(\nu+Z+j-1)\right]\\
    &=\frac{1}{c^k}\sum_{j=0}^{k}
      S_1(k,j)\mathbb{E}\!\left[(\nu+Z)^j\right]\\
    &=\frac{1}{c^k}\sum_{j=0}^{k}
      S_1(k,j)\xi(j;\theta,\lambda),
    \qquad
    \xi(j;\theta,\lambda)
    =\sum_{\ell=0}^{j}{j\choose\ell}
      \mu^{(\ell)}\nu^{j-\ell},
\end{align*}
where $S_1(k,j)$ is the unsigned Stirling number of the first kind,
$\mu^{(0)}=1$, and $\mu^{(\ell)}=\mathbb{E}(Z^\ell)$,
$\ell>0$, is the $\ell$th non--central moment of a GP distribution.
We suppress the dependence of $\xi$ on $\nu$ in the notation.

\par\noindent \textit{ii)} Since the GP moments satisfy the recursion
$(1-\lambda)\mu^{(\ell+1)}
=\theta\mu^{(\ell)}
+\theta\partial\mu^{(\ell)}/\partial\theta
+\lambda\partial\mu^{(\ell)}/\partial\lambda$
\citep{Con1989}, we can write, for $j\geq1$,
\begin{align*}
    \xi(j;\theta,\lambda)
    &=\sum_{\ell=0}^{j}
      \left({j-1\choose\ell-1}+{j-1\choose\ell}\right)
      \mu^{(\ell)}\nu^{j-\ell}\\
    &=\sum_{\ell=1}^{j}{j-1\choose\ell-1}
      \mu^{(\ell)}\nu^{j-\ell}
      +\nu\sum_{\ell=0}^{j-1}{j-1\choose\ell}
      \mu^{(\ell)}\nu^{j-1-\ell}\\
    &=\frac{1}{1-\lambda}\sum_{\ell=0}^{j-1}
      {j-1\choose\ell}
      \left(\theta\mu^{(\ell)}
      +\theta\frac{\partial\mu^{(\ell)}}{\partial\theta}
      +\lambda\frac{\partial\mu^{(\ell)}}{\partial\lambda}\right)
      \nu^{j-1-\ell}\\
    &\quad+\nu\sum_{\ell=0}^{j-1}{j-1\choose\ell}
      \mu^{(\ell)}\nu^{j-1-\ell}\\
    &=\left(\nu+\frac{\theta}{1-\lambda}\right)
      \xi(j-1;\theta,\lambda)
      +\frac{\theta}{1-\lambda}
      \frac{\partial\xi(j-1;\theta,\lambda)}{\partial\theta}
      +\frac{\lambda}{1-\lambda}
      \frac{\partial\xi(j-1;\theta,\lambda)}{\partial\lambda},
\end{align*}
with $\xi(0;\theta,\lambda)=1$, where binomial coefficients
outside their usual range are taken to be zero.

Moreover, by the recurrence for the unsigned Stirling numbers
of the first kind,
$S_1(k,j)=S_1(k-1,j-1)+(k-1)S_1(k-1,j)$,
the non--central moment $\mu_X^{(k)}$ satisfies, for $k\geq1$,
\begin{align*}
    \mu_X^{(k)}
    &=\frac{1}{c^k}\sum_{j=0}^{k}
      S_1(k,j)\xi(j;\theta,\lambda)\\
    &=\frac{1}{c^k}\sum_{j=0}^{k}
      \left(S_1(k-1,j-1)+(k-1)S_1(k-1,j)\right)
      \xi(j;\theta,\lambda)\\
    &=\frac{1}{c^k}\sum_{j=0}^{k}
      S_1(k-1,j-1)\xi(j;\theta,\lambda)
      +\frac{k-1}{c^k}\sum_{j=0}^{k}
      S_1(k-1,j)\xi(j;\theta,\lambda)\\
    &=\frac{1}{c^k}\sum_{j=0}^{k-1}
      S_1(k-1,j)\xi(j+1;\theta,\lambda)
      +\frac{k-1}{c^k}\sum_{j=0}^{k-1}
      S_1(k-1,j)\xi(j;\theta,\lambda)\\
    &=\frac{1}{c^k}\sum_{j=0}^{k-1}
      S_1(k-1,j)\xi(j+1;\theta,\lambda)
      +\frac{k-1}{c}\mu_X^{(k-1)},
\end{align*}
with $\mu_X^{(0)}=1$, $S_1(0,0)=1$, and $S_1(m,j)=0$
for $j<0$ or $j>m$.
\end{proof}

\begin{proof}[Proof of Corollary \ref{cor:moments}]
\par\noindent Let us derive $\xi(j;\theta,\lambda)$ $j=1,2$:
\begin{align}
    &\xi(1;\theta,\lambda)=\nu+\frac{\theta}{1-\lambda}\\
    &\xi(2;\theta,\lambda)=\left(\left(\nu+\frac{\theta}{1-\lambda}\right)\xi(1;\theta,\lambda)+\frac{\theta}{1-\lambda}\frac{\partial \xi(1;\theta,\lambda)}{\partial \theta}+\frac{\lambda}{1-\lambda}\frac{\partial \xi(1;\theta,\lambda)}{\partial \lambda}\right)\\
    &=\left(\nu+\frac{\theta}{1-\lambda}\right)^2+\frac{\theta}{(1-\lambda)^2}+\frac{\lambda\theta}{(1- \lambda)^3}.
\end{align}
From Proposition \ref{prop:moments2} we get that the first and second non--central moments are
\begin{align*}
    &\mathbb{E}(X)=\mu_{X}^{(1)}=\frac{1}{c}\xi(1;\theta,\lambda)=\frac{\nu}{c}+\frac{\theta}{c(1-\lambda)}\\
    &\mathbb{E}(X^2)=\mu_{X}^{(2)}=\frac{1}{c^2}\xi(2;\theta,\lambda)+\frac{1}{c}\mu_{X}^{(1)}\\
    &=\frac{1}{c^2}\left(\left(\nu+\frac{\theta}{1-\lambda}\right)^2+\frac{\theta}{(1-\lambda)^2}+\frac{\lambda\theta}{(1- \lambda)^3}\right)+\frac{\nu}{c^2}+\frac{\theta}{c^2(1-\lambda)},
\end{align*}
and the variance of $X$ is 
\begin{align*}
&\mathbb{V}(X)=\mathbb{E}(X^2)-\mathbb{E}(X)^2\\
&=\frac{1}{c^2}\left(\left(\nu+\frac{\theta}{1-\lambda}\right)^2+\frac{\theta}{(1-\lambda)^2}+\frac{\lambda\theta}{(1- \lambda)^3}\right)+\frac{\nu}{c^2}+\frac{\theta}{c^2(1-\lambda)}-\frac{1}{c^2}\left(\nu+\frac{\theta}{1-\lambda}\right)^2\\
&=\frac{1}{c^2}\left(\nu+\frac{\theta}{(1-\lambda)}+\frac{\theta}{(1- \lambda)^3}\right)
\end{align*}
which can also be derived by the law total variation.
\end{proof}

\begin{proof}[Proof of Proposition \ref{prop:bound}]
 \textit{i)} Recall that a random variable $\tilde{Z}$ has a Borel's distribution of parameter $\lambda$ if its pgf is $G_{\tilde{Z}}(u)=-\lambda^{-1}W(-\gamma u)$, where $\gamma=\lambda\exp(-\lambda)$, $W(u)$ is the Lambert $W$ function \citep{mezo2022lambert}. Since $Z\sim\mathcal{BT}(\lambda,n)$ then $Z=\sum_{j=1}^{n}\tilde{Z}_j$, $\tilde{Z}_j\sim\mathcal{B}or(\lambda)$ iid, then its pgf satisfies $\mathbb{E}(u^{Z})=\mathbb{E}(\prod_{j=1}^{n}u^{\tilde{Z}_j})=G_{\tilde{Z}}(u)^{n}$. An optimal exponential bound can be derived as follows:
\begin{align*}
        &\mathbb{P}\left(e^{tZ}>e^{tR}\right)\leq \frac{\mathbb{E}(e^{tZ})}{e^{tR}}=G_{\tilde{Z}}(e^t)^{n}e^{-Rt}=(-\lambda^{-1}W(-\gamma e^{t}))^{n}e^{-Rt},
    \end{align*}
where the constraint $0 \leq t\leq -1-\log(\lambda)+\lambda$ is needed to have $-\gamma \exp(t)>-1/e$ and a well defined pgf. Let $v(t)=-n\log(\lambda)+n\log (-W(u(t)))-Rt$ and $u(t)=-\gamma e^{t}$. To minimise the right-hand side of the last expression, let us compute the first-order condition:
\begin{align*}
    \frac{\partial v(t)}{\partial t}=n u'(t)\frac{W'(u(t))}{W(-\gamma e^{t})}-R=n u(t)\frac{1}{u(t)(1+W(u(t)))}-R=0,
\end{align*}
where we used $W'(u)=W(u)/(u(1+W(u)))$, \cite[e.g., see][Eq. 1.32]{mezo2022lambert}. The first order condition is satisfied for $t^*$ such that $W(u(t^*))=n/R-1$ which is for $t^*$ such that $W(u(t^*))=n/R-1$. From the definition of Lambert $W$ function $u(t^{*})=W(u(t^*))\exp(W(t^*))$, thus $-\gamma \exp(t^*)=w^*\exp(w^{*})$  with $w^*=n/R-1$ which implies $t^*=\log(-w^*/\gamma)+w^*=-\log \gamma+\log(1-n/R)+(n/R-1)$. The solution $t^*$ satisfies the constraint since $-\log \gamma+\log(1-n/R)+(n/R-1)\leq -\log \gamma -1=\bar{t}$ for $(1-n/R)<1$. 
\par\noindent \textit{ii)} Recall that a random variable $X$ has a Generalised Poisson distribution of parameters $\lambda$ and $\theta$ if its pgf is $G_{X}(u)=\exp(-\theta\lambda^{-1}(W(-\gamma u)+\lambda))$ where $\gamma=\lambda\exp(-\lambda)$, where $W(u)$ is the Lambert $W$ function which satisfies $W(u)\exp(W(u))=u$ and is well-defined for $u>-1/e$ \citep[e.g., see][ Eq. 5.1-5.2]{pakes2011lambert}. An optimal exponential bound can be derived as follows:
\begin{align*}
        &\mathbb{P}\left(e^{tX}>e^{tR}\right)\leq \frac{\mathbb{E}(e^{tX})}{e^{tR}}=G_{X}(e^t)e^{-Rt}=e^{(-\theta\lambda^{-1}(W(-\gamma e^{t})+\lambda))}e^{-Rt},
    \end{align*}
where the constraint $0 \leq t\leq -1-\log(\lambda)+\lambda\Leftrightarrow -\gamma \exp(t)>-1/e$ is needed to have a well defined pgf. Let $v(t)=-\theta/\lambda (W(u(t))+\lambda)-Rt$ and $u(t)=-\gamma e^{t}$. The first-order condition is
\begin{align}
    \frac{\partial v(t)}{\partial t}=-\frac{\theta}{\lambda}u'(t)W'(u(t))-R=-\frac{\theta}{\lambda}u(t)\frac{W(u(t))}{u(t)(1+W(u(t)))}-R=0,
\end{align}
where we used $W'(u)=W(u)/(u(1+W(u)))$ again. The first order condition is satisfied for $t^*$ such that $W(u(t))=-R/(R+\theta/\lambda)$. Using the definition of Lambert $W$ function, $u(t^{*})=W(u(t^*))\exp(W(t^*))$, we obtain the equivalent condition $-\gamma \exp(t^*)=w^*\exp(w^{*})$  with $w^*=-R/(R+\theta/\lambda)$ which implies $t^*=-\log \gamma+\log(R/(R+\theta/\lambda))-(R/(R+\theta/\lambda))$. Since $(R/(R+\theta/\lambda))<1$, the solution $t^*$ satisfies the constraint: $-\log \gamma+\log(R/(R+\theta/\lambda))-(R/(R+\theta/\lambda))\leq -\log \gamma + (R/(R+\theta/\lambda))-1-(R/(R+\theta/\lambda))=\bar{t}$. 
\end{proof}

\begin{proof}[Proof of Remark \ref{rem:boundR}]
 \textit{i)} From the results in i) of Proposition \ref{prop:bound} the logarithm of the optimal exponential bound is
\begin{align*}
&v(t^*) = 
(R-n)\log\left(\frac{\lambda}{1-n/R}\right)
+R(1-\lambda)-n,
\end{align*}
which can be used to find $R$ as a function of the probability level $\alpha$. Using $\log(1-x)\simeq -x$ as $x\to0$, the expression $\log(\alpha) = (R-n)\log\left(\frac{\lambda}{1-n/R}\right) +R(1-\lambda)-n$ in $R$ can be approximated as
\begin{align*}
 & R^2(1+\log\lambda-\lambda)- R(n\log\lambda + \log(\alpha)) - n^2 =0 \Leftrightarrow  R^2A - RB - n^2=0,
\end{align*}
where $A= 1+ \log\lambda - \lambda$ and $B = n\log\lambda  + \log(\alpha)$
which has solutions $R=B \pm \sqrt{B^2 + 4An^2})/2A$.

\textit{ii)}  From ii) of Proposition \ref{prop:bound} the logarithm of the optimal exponential bound becomes
\begin{align}
    v(t^*)= R-\theta+R\log\left(\frac{\gamma}{c_R}\right),
\end{align}
where $c_R = \lambda R/(\lambda R+\theta)$ and $\gamma = \lambda\exp\{-\lambda\}$.
For a given probability level $\alpha$ the truncation threshold $R\in\{0,1,2,\ldots\}$ can be obtained approximating $\log(1+ x)\simeq x$ as $x\to0$ in the log-bound and solving the following
\begin{align*}
    & R - \theta + R\left[\log\lambda - \lambda + \log\left(1+ \theta/(\lambda R)\right)\right]=\log\alpha\\
    &\Longrightarrow R - \theta + R\left[\log\lambda - \lambda +  \theta/(\lambda R)\right] \simeq \log \alpha\\
    &\Leftrightarrow R(1+\log\lambda - \lambda) \simeq \log\alpha + \theta - \theta/\lambda\\
    &\Leftrightarrow R \simeq (\log\alpha + \theta - \theta/\lambda)/(1+\log\lambda - \lambda).
    \end{align*}
\end{proof}

Before proving Proposition \ref{prop:tail} the following lemma is needed.
\begin{lemma}\label{lemma:asymS(alpha)}
Let $\alpha \geq -\frac{1}{2}$ and define
$S_\alpha(y):=
\sum_{n\ge1}
\frac{n^{-3/2}y^n}{\Gamma(n+\alpha)}$. Then, as $y \to +\infty$ $S_\alpha(y)\sim e^y y^{-\alpha-1/2}$.
\end{lemma}

\begin{proof}[Proof of Lemma \ref{lemma:asymS(alpha)}]
Let \(P_y\sim\operatorname{Poisson}(y)\) and $\alpha \geq -\frac{1}{2}$, we may write
\[
S_\alpha(y)
=\sum_{n\ge1}
\frac{n^{-3/2}\Gamma(n+1)}{\Gamma(n+\alpha)}
\frac{y^n}{\Gamma(n+1)} e^y e^{-y}=e^y 
\sum_{n\ge1}
h(n)
\mathbb{P}(P_y=n)=e^y 
\mathbb E\left[
h(P_y)\mathbb{I}_{\{P_y\ge1\}}
\right],
\]
where
\[
h(n)
:=
\frac{\Gamma(n+1)}{\Gamma(n+\alpha)}n^{-3/2}.
\]
By the standard asymptotic formula for ratios of Gamma functions $\Gamma(n+1)/\Gamma(n+\alpha)=
n^{1-\alpha}(1+o(1))$, and hence
$h(n)=n^{-r}(1+o(1))$, with $r:=\alpha+1/2$. To show that $\mathbb E\left[
h(P_y)\mathbb{I}_{\{P_y\ge1\}}
\right]
\sim y^{-r}$, let us fix \(\varepsilon\in(0,1)\), and define
$\mathcal C_y
:=
\left\{P_y:
|P_y-y|\le\varepsilon y
\right\}$. We can decompose
\[
\mathbb E\left[
h(P_y)\mathbb{I}_{\{P_y\ge1\}}
\right]
=
\mathbb E\left[
h(P_y)\mathbb{I}_{\{P_y\in\mathcal C_y\}}
\right]
+
\mathbb E\left[
h(P_y)\mathbb{I}_{\{P_y\in\mathcal C_y^c\}}
\mathbb{I}_{\{P_y\ge1\}}
\right].
\]
For \(y\) sufficiently large $\mathcal C_y\subseteq\{P_y\ge1\}$, and therefore $\mathbb{I}_{\{P_y\in\mathcal C_y\}}\mathbb{I}_{\{P_y\ge1\}}
=\mathbb{I}_{\{P_y\in\mathcal C_y\}}$. Define
\[
\delta_y
:=
\sup_{n\ge(1-\varepsilon)y}
\left|
\frac{h(n)}{n^{-r}}-1
\right|.
\]
Since $h(n)=n^{-r}(1+o(1))$, we have
$\delta_y\to0$ as $ y\to\infty$. On $\mathcal C_y$, $(1-\varepsilon)y
\le P_y \le (1+\varepsilon)y$, and therefore
$h(P_y)= P_y^{-r}(1+\theta_y)$, where
$|\theta_y|\le\delta_y$. Hence
\[
\mathbb E\!\left[
h(P_y)\mathbb{I}_{\mathcal C_y}
\right]
=
(1+\mathcal{O}(\delta_y))
\mathbb E\!\left[
P_y^{-r}\mathbb{I}_{\{P_y\in\mathcal C_y\}}
\right].
\]
Moreover, since 
$((1+\varepsilon)y)^{-r}\le P_y^{-r}
\le ((1-\varepsilon)y)^{-r}$ on \(\mathcal C_y\), then
$(1+\mathcal{O}(\delta_y))
(1+\varepsilon)^{-r}
y^{-r}\mathbb P(P_y\in\mathcal C_y)
\le\mathbb E\!\left[
h(P_y)\mathbb{I}_{\{P_y\in\mathcal C_y\}}\right]
$
and
$\mathbb E\!\left[
h(P_y)\mathbb{I}_{\mathcal C_y}
\right]
\le
(1+O(\delta_y))
(1-\varepsilon)^{-r}
y^{-r}
\mathbb P(P_y\in\mathcal C_y)$. Since $\delta_y\to0$, as $\mathbb P(\mathcal C_y)\to 1$, it follows that $(1+\varepsilon)^{-r}
\le
\liminf_{y\to\infty}
y^r
\mathbb E\!\left[
h(P_y)\mathbb{I}_{\{P_y\in\mathcal C_y\}}
\right]$ and
\[
\limsup_{y\to\infty}
y^r
\mathbb E\!\left[
h(P_y)\mathbb{I}_{\{P_y\in\mathcal C_y\}}
\right]
\le
(1-\varepsilon)^{-r}.
\]

It remains to control the contribution from \(\mathcal C_y^c\). Since \(h(n)\sim n^{-r}\), the sequence \(h(n)\), \(n\ge1\), is
bounded. Hence, for some constant \(K>0\),
$0\le h(n)\le K$, $n\ge1$. Consequently,
\[
\mathbb E\left[
h(P_y)\mathbb{I}_{\{P_y\in\mathcal C_y^c\}}
\mathbb{I}_{\{P_y\ge1\}}
\right]
\le
K\mathbb P(P_y\in\mathcal C_y^c).
\]
By a standard Chernoff bound for Poisson random variables, there exists \(c_\varepsilon>0\) such that $\mathbb P(\mathcal C_y^c)
\le
2e^{-c_\varepsilon y}$. Since $e^{-c_\varepsilon y}=o(y^{-r})$, we obtain
\[
\mathbb E\left[
h(P_y)\mathbb{I}_{\{P_y\in\mathcal C_y^c\}}
\mathbb{I}_{\{P_y\ge1\}}
\right]
=
o(y^{-r}).
\]
Combining the central and complementary contributions gives
\[
(1+\varepsilon)^{-r}
\le
\liminf_{y\to\infty}
y^r
\mathbb E\left[
h(P_y)\mathbb{I}_{\{P_y\ge1\}}
\right]
\]
and
\[
\limsup_{y\to\infty}
y^r
\mathbb E\left[
h(P_y)\mathbb{I}_{\{P_y\ge1\}}
\right]
\le
(1-\varepsilon)^{-r}.
\]
Finally, letting \(\varepsilon\downarrow0\), we conclude that
\[
\mathbb E\left[
h(P_y)\mathbb{I}_{\{P_y\ge1\}}
\right]
\sim y^{-r}.
\]
\end{proof}

\begin{proof}[Proof of Proposition \ref{prop:tail}]
\par\noindent \textit{i)} The survival function can be written as
$\overline F(x)=\Gamma(\alpha,\beta x)/\Gamma(\alpha)$, where $\Gamma(\alpha,z)=\int_z^\infty t^{\alpha-1}e^{-t}\,dt$ is the upper incomplete gamma function. Using the asymptotic expansion, as \(z\to\infty\) \citep[e.g., see][Eq. 8.11.2]{Olver2010NIST} we obtain
$\Gamma(\alpha,z) \sim z^{\alpha-1}e^{-z}$ for $z=\beta x$ and 
$\overline F(x) \sim K x^{\alpha-1} e^{-\beta x}$ with $K=\beta^{\alpha-1}/\Gamma(\alpha)$. 
\medskip

\par\noindent\textit{ii)}
The Noncentral gamma density can be written as
\begin{eqnarray}
f_X(x)&=&
\sum_{n=0}^{\infty}
e^{-\theta}
\frac{\theta^n}{n!}
\frac{\beta^{\alpha+n}}
{\Gamma(\alpha+n)}
x^{\alpha+n-1}
e^{-\beta x}\\
&=&e^{-\theta-\beta x}
\beta^\alpha
x^{\alpha-1}
\sum_{n=0}^{\infty}
\frac{(\theta\beta x)^n}
{n!\Gamma(\alpha+n)}\\
&=&e^{-\theta-\beta x}
\beta^\alpha
x^{\alpha-1}
\sum_{n=0}^{\infty}
\frac{z^n}
{n!\Gamma(\alpha+n)},
\end{eqnarray}
where we defined $z=\theta\beta x$. Given the definition of the modified Bessel function of the first kind
\[
I_\nu(w)
=\sum_{n=0}^{\infty}
\frac{(w/2)^{2n+\nu}}
{n!\Gamma(n+\nu+1)}=(w/2)^{\nu}\sum_{n=0}^{\infty}
\frac{(w/2)^{2n}}
{n!\Gamma(n+\nu+1)}.
\]
and setting $w=2\sqrt z$, $\nu=\alpha-1$ we obtain
\begin{eqnarray}
f_X(x)&=&
e^{-\theta-\beta x}
\beta^\alpha
x^{\alpha-1}
(\theta\beta x)^{-(\alpha-1)/2}
I_{\alpha-1}(2\sqrt{\theta\beta x})\\
&=&C
x^{(\alpha-1)/2}
e^{-\beta x}
I_{\alpha-1}(2\sqrt{\theta\beta x}),
\end{eqnarray}
where $C=e^{-\theta}\beta^\alpha(\theta\beta)^{-(\alpha-1)/2}$. Using the asymptotic expansion of the modified Bessel function of the first kind for fixed $\nu$ \citep[e.g., see][Eq. 10.30.4]{Olver2010NIST} 
\[
I_\nu(w)
=\frac{e^w}{\sqrt{2\pi w}} \left(1-\frac{4\nu^2-1}{8w}+O\left(\frac1{w^2}\right)\right)
=\frac{e^w}{\sqrt{2\pi w}}\left(
1+\mathcal{O}\left(\frac1w\right)
\right),
\]
and taking $\nu=\alpha-1$, and $w=2\sqrt{\theta\beta x}$, we obtain
\[
I_{\alpha-1}(2\sqrt{\theta\beta x})
=
\frac{
e^{2\sqrt{\theta\beta x}}
}{
\sqrt{4\pi\sqrt{\theta\beta x}}
}
\left(
1+O(x^{-1/2})
\right).
\]
Consequently,
\[
f_X(x)
=
C' x^\varrho
e^{-\beta x+c\sqrt{x}}
\left(
1+\mathcal{O}(x^{-1/2})
\right),
\qquad x\to\infty,
\]
where
$
\varrho=\frac{\alpha}{2}-\frac34$, $c=2\sqrt{\theta\beta}$ and $C'=e^{-\theta}(4\pi)^{-1/2}\beta^\alpha(\theta\beta)^{-\alpha/2+1/4}$.
In particular $f_X(x)
\sim
C' x^\varrho e^{-\beta x+c\sqrt{x}}$. Since both functions are nonnegative, this equivalence can be
integrated over the tail. Indeed, for every \(\varepsilon>0\), there
exists \(x_\varepsilon>0\) such that, for every \(u\ge x_\varepsilon\),
\[
(1-\varepsilon)
C' u^\varrho e^{-\beta u+c\sqrt{u}}
\le
f_X(u)
\le
(1+\varepsilon)
C' u^\varrho e^{-\beta u+c\sqrt{u}}.
\]
Therefore, for \(x\ge x_\varepsilon\),
\[
(1-\varepsilon)
C'\int_x^\infty
u^\varrho e^{-\beta u+c\sqrt{u}}\,du
\le
\overline F_X(x)
\le
(1+\varepsilon)
C'\int_x^\infty
u^\varrho e^{-\beta u+c\sqrt{u}}\,du.
\]
Letting \(\varepsilon\downarrow0\), we obtain
\[
\overline F_X(x)
\sim
C'\int_x^\infty
u^\varrho e^{-\beta u+c\sqrt{u}}\,du.
\]

Set
\[
J(x)
=
\int_x^\infty
u^\varrho e^{-\beta u+c\sqrt{u}}\,du,
\qquad
h(x)
=
x^\varrho e^{-\beta x+c\sqrt{x}}.
\]
Since \(J(x)\to0\) and \(h(x)\to0\)
as $x \to +\infty$, l'Hospital's rule yields
\[
\begin{aligned}
\lim_{x\to\infty}
\frac{J(x)}{\beta^{-1}h(x)}
&=
\lim_{x\to\infty}
\frac{-h(x)}
{\beta^{-1}h(x)
\left(
\frac{\varrho}{x}
-\beta
+\frac{c}{2\sqrt{x}}
\right)}
=
\lim_{x\to\infty}
\frac{\beta}
{\beta-\dfrac{c}{2\sqrt{x}}-\dfrac{\varrho}{x}}
=1.
\end{aligned}
\]
Therefore,
$J(x)
\sim
\beta^{-1}
x^\varrho e^{-\beta x+c\sqrt{x}}$,
and consequently
\[
\overline F_X(x)
\sim
K x^{\alpha/2-3/4}
e^{-\beta x+2\sqrt{\theta\beta x}},
\]
where $K=e^{-\theta}\beta^{\alpha-1}(\theta\beta)^{-\alpha/2+1/4}(4\pi)^{-1/2}$.
\medskip

\par\noindent\textit{iii)} 
Stirling expansion gives the following asymptotic behaviour of the tail of a GP distribution 
\[
\mathbb P(N=n)=:p_n 
\sim
C_N q^n n^{-3/2},
\qquad n\to\infty,
\]
with 
\[
q=\lambda{e^{1-\lambda} }\in(0,1)
\quad \text{and} \quad 
C_N :=\frac{\theta}{\lambda\sqrt{2\pi}}
\exp\left\{\theta\left(\frac1\lambda-1\right)\right\},
\], where $0<\lambda<1$, see Lemma 2.1 in \cite{Ambagaspitiya_Balakrishnan_1994}. Now, for $x>0$, 
\[
\begin{aligned}
f_X(x)
&=
\sum_{n\ge0}p_n
\frac{\beta^{\alpha+n}}{\Gamma(\alpha+n)}
x^{\alpha+n-1}e^{-\beta x}
=
\beta^\alpha x^{\alpha-1}e^{-\beta x}
\sum_{n\ge0}
p_n\frac{(\beta x)^n}{\Gamma(n+\alpha)}.
\end{aligned}
\]
For  \(n\ge1\),  
set 
$a_n:=p_nq^{-n}n^{3/2}$ and  $y=\beta qx$. 
Then 
\[
f_X(x)
=
\beta^\alpha x^{\alpha-1}e^{-\beta x}
\left[
\frac{p_0}{\Gamma(\alpha)}
+
\sum_{n\ge1}
a_n\frac{n^{-3/2}y^n}{\Gamma(n+\alpha)}
\right].
\]

Since $a_n\to C_N$, for every $\varepsilon>0$ there exists
$n_\varepsilon$ such that $|a_n-C_N|\leq\varepsilon$
for all $n\geq n_\varepsilon$. Consequently,
\[
\left|
\sum_{n\geq1}
a_n\frac{n^{-3/2}y^n}{\Gamma(n+\alpha)}
-C_NS_\alpha(y)
\right|
\leq
\sum_{1\leq n<n_\varepsilon}
|a_n-C_N|\frac{n^{-3/2}y^n}{\Gamma(n+\alpha)}
+\varepsilon S_\alpha(y).
\]
The finite sum on the right-hand side is a polynomial in $y$.
By Lemma \ref{lemma:asymS(alpha)},
$S_\alpha(y)\sim e^y y^{-\alpha-1/2}$, so this polynomial
is $o(S_\alpha(y))$. Dividing by $S_\alpha(y)$, taking
$y\to\infty$, and then letting $\varepsilon\downarrow0$ yields
\[
\sum_{n\geq1}
a_n\frac{n^{-3/2}y^n}{\Gamma(n+\alpha)}
\sim C_NS_\alpha(y)
\sim C_Ne^y y^{-\alpha-1/2}.
\].

Therefore,
\[
\begin{aligned}
f_X(x)
&\sim
C_N\beta^\alpha x^{\alpha-1}
e^{-\beta x}
e^{\beta qx}
(\beta qx)^{-\alpha-1/2}
\\
&=
C_N\beta^{-1/2}q^{-\alpha-1/2}
x^{-3/2}e^{-\beta(1-q)x}.
\end{aligned}
\]
Setting $s_*=\beta(1-q)$,
we obtain
$f_X(x)
\sim
K_Xx^{-3/2}e^{-s_*x}$, as $x\to\infty$, where
$
K_X
=
C_N\beta^{-1/2}q^{-\alpha-1/2}.
$
Positivity implies
\[
\overline F_X(x)=\int_x^\infty f_X(u)\,du
\sim
K_X\int_x^\infty u^{-3/2}e^{-s_*u}\,du
\sim
\frac{K_X}{s_*}x^{-3/2}e^{-s_*x},
\]
where the last asymptotic approximation  follows from l'Hospital's rule:
\[
\lim_{x\to\infty}
\frac{\displaystyle\int_x^\infty
u^{-3/2}e^{-s_*u}\,du}
{\displaystyle s_*^{-1}x^{-3/2}e^{-s_*x}}
=
\lim_{x\to\infty}
\frac{-x^{-3/2}e^{-s_*x}}
{-x^{-3/2}e^{-s_*x}
-\frac{3}{2s_*}x^{-5/2}e^{-s_*x}}
=1.
\]
\end{proof}

\subsection{{Proof of Section \ref{Sec:GARG}}}\label{AppendixProofSec3}
\begin{proof}[Proof of Proposition \ref{prop:state}] The results 
\textit{i)} and \textit{ii)} follow from Proposition \ref{prop:mixture}. 
As for the latent-count transition, one has 
    \begin{align*}
        &f_{N_{t}|N_{t-1}}(k|\ell)=\int_0^{+\infty} f_{N_{t}|X_{t-1}}(k|x)f_{X_{t-1}|N_{t-1}}(x|\ell)dx\\
        &=\int_0^{+\infty} \frac{1}{k!}e^{-\beta x}(\beta x)^{k}\sum_{n=\ell}^{\infty}\frac{1}{\Gamma(\nu+n)}c^{\nu+n}x^{\nu+n-1}e^{-cx}g_{\mathcal{BT}}(n;\lambda,\ell)dx\\
        &=\sum_{n=\ell}^{\infty}\frac{1}{k!}\frac{1}{\Gamma(\nu+n)}c^{\nu+n}\beta^{k}g_{\mathcal{BT}}(n;\lambda,\ell)\int_0^{+\infty} e^{-(\beta+c) x}x^{\nu+k+n-1}dx\\ 
        &=\sum_{n=\ell}^{\infty}\frac{1}{k!}\frac{1}{\Gamma(\nu+n)}c^{\nu+n}\beta^{k}g_{\mathcal{BT}}(n;\lambda,\ell)\frac{\Gamma(\nu+k+n)(\beta+c)^{(\nu+k+n)}}{\Gamma(\nu+k+n)(\beta+c)^{(\nu+k+n)}}\int_0^{+\infty} e^{-(\beta+c) x}x^{\nu+k+n-1}dx\\
        &=\sum_{n=\ell}^{\infty}\frac{\Gamma(\nu+k+n)}{\Gamma(k+1)\Gamma(\nu+n)}\left(\frac{c}{\beta+c}\right)^{\nu+n}\left(\frac{\beta}{\beta+c}\right)^{k}g_{\mathcal{BT}}(n;\lambda,\ell)\\
        &=\sum_{n=\ell}^{\infty}g_{\mathcal{NB}}(k;\nu+n,\beta/(\beta+c))g_{\mathcal{BT}}(n;\lambda,\ell)  
        \end{align*}
        where $g_{\mathcal{NB}}(k;\omega,p)=\Gamma(\omega+k)/(\Gamma(\omega)\Gamma(k+1))p^k(1-p)^\omega$ is the pmf of a negative binomial distribution $\mathcal{BN}(\omega,p)$. 
\end{proof}

\begin{proof}[Proof of Remark \ref{rem:Overdisp}] One has 
    \begin{align*}
        &\mathbb{V}(X_{t}|X_{t-1})-(\mathbb{E}(X_{t}|X_{t-1}))^2=\phi(\mu+\varrho X_{t-1}(1+\zeta^{2}))-(\mu+\varrho X_{t-1})^2\\
        &=-\varrho^2X_{t-1}^2+(\phi\varrho(1+\zeta^2)-2\mu\varrho)X_{t-1}-\mu^2+\phi\mu
    \end{align*}
which is positive for some values of $X_{t-1}$ if the discriminant is positive that is if $(\phi\varrho(1+\zeta^2)-2\mu\varrho)^2-4\varrho^2(\mu^2-\phi\mu)>0$ or equivalently if $\phi^2\varrho^2(1+(2-4\mu/\phi)\zeta^2+\zeta^4)>0$. This condition is satisfied for all values of $\zeta>0$ if $(2-4\mu/\phi)^2-4=16\mu/\phi(\mu/\phi-1)<0$ or equivalently if $\mu/\phi<1$. Note that for $\zeta=1$ one obtains the discriminant condition $4\phi^2\varrho^2(1-\mu/\phi)>0$ given in \cite{Gourieroux2006}.
\end{proof} 

\begin{proof}[Proof of Lemma \ref{laplaceTransformdomain}] First of all note that $T$ is defined on $[-c_\lambda/\beta,+\infty)$ and it 
 is monotone increasing in its domain with $T(0)=0$. Moreover, $T(x) \geq 0$ for every $x>0$ and 
$T(-c_\lambda/\beta)=V(c_\lambda)=1-1/\lambda<0$.
Finally observe that 
\[
V_h(u)=T^{\circ h}(-u/\beta)=T^{\circ h-1}(V(u))
\]
where $T^{\circ h}(x)=T(T^{\circ h-1}(x))$ (with $T^{\circ 1}=T$).  
Writing $z(u)=-\lambda\exp(-\lambda)c/(c-u)$, one has 
$\dot V(u)=\frac{1}{\lambda} \dot W(z(u)) \dot z(u)$
and, recalling that $\ddot W(x)<0$, one can  check that  $\lambda \ddot V(u) =\ddot W(z(u))(\dot z(u))^2+\dot W(z(u))\ddot z(u)<0$, which means that $V$ and $T$ are (strictly) concave functions. 
Moreover, 
\[
\dot W(z)=\frac{W(z)}{z(1+W(z))} 
\]
and $\dot z(u) = z(u)/({c-u})$. 
Hence
\[
\dot V(u)=\frac{1}{\lambda(c-u)} \frac{W(z(u))}{(1+W(z(u)))}.  
\]
Using $z(0)=-\lambda e^{-\lambda}$ and $W(xe^x)=x$
one gets $\dot V(0)= -1/[c(1-\lambda)]$, that is 
$\dot T(0)=\varrho$. 

Proof of (i). 
Assuming  $1\leq \varrho =\dot T(0)$, since $T$ is concave, 
monotone increasing, $T(0)=0$ it follows that $T(x)<x$ for every $x\not=0$ in its domain, $-c_{\lambda}/\beta\leq x<0$.  
Now $T(-c_\lambda/\beta)=1-1/\lambda$, 
and hence $1-1/\lambda=T(-c_\lambda/\beta)<-c_\lambda/\beta$. 
Let $x^*_h$ be the smallest $x<0$ such that $T^{\circ h}(x) \geq -c_\lambda/\beta$. 
Then $V_h(x)$ is well-defined 
for $x \leq u_h:=-\beta x^{*}_h$. 

Proof of (ii).  If $\varrho<1$, 
using concavity, monotonicity and the fact that 
$T(0)=0$, it follows that $T(x) < \varrho x<x$ for $x>0$ and 
$T(x) >x$ at least for negative $x$ small enough. 
In particular, there is at most $x_0=x_0(\lambda,\beta,c) \in [-c_\lambda/\beta,0)$ such that $T(x_0)=x_0$. 
This $x_0$ exists as soon as 
$T(- c_\lambda/\beta )= 1-1/\lambda \leq -c_\lambda/\beta$, 
that is  $\beta(1-\lambda)\geq \lambda c_\lambda$, in this case
set $u^*=-\beta x_0$. On the contrary, 
if $\beta(1-\lambda) < \lambda c_\lambda$ set 
$x_0=-c_\lambda/\beta$ and 
$u^*=-\beta x_0=c_\lambda$. 
Combining all these facts, one obtains $T(x) < x$ for 
 $x>0$ and $x < T(x)$ for $x \in (x_0,0)$, with $T(x_0)>x_0$ if $\beta(1-\lambda)<\lambda c_\lambda$ and 
 $T(x_0)=x_0$ otherwise. 
 Hence
  $T^{\circ h}(x)$ are well defined on 
$[x_0,+\infty)$. If $x>0$, since $T(x) \leq \varrho x $, $0 \leq T^{\circ h}(x) \leq \varrho^h x=\varrho^h |x|$. If $x_0<\bar x_0\leq x<0$, $T(x) \geq T(\bar x_0)/ \bar x_0 x=:\bar \varrho x$.
Note that $T(\bar x_0)>\bar x_0$ by construction since $\bar x_0>x_0$, hence 
$1>\bar \varrho>\varrho$. This shows that $0 \geq T^{\circ h}(x) \geq \bar \varrho^h x$ for $x \in [\bar x_0,0)$. 
Combining all together, $|T^{\circ h}(x)| \leq [\max(\bar \varrho, \varrho)]^h |x|
=\bar \varrho^h |x|$ for $x\geq \bar x_0>x_0$. In particular 
$T^{\circ h}(x)\to 0$ for any $x > x_0$. 
The thesis follows easily since
$V_h(x)=T^{\circ h}(-x/\beta)$.
\end{proof}

\begin{proof}[Proof of Proposition \ref{prop:condLaplace}]
Let $\mathcal{F}_t=\sigma(\{X_s\}_{s\leq t})$ be the sigma field generated by the past values of the process. From result in  of Proposition \ref{prop:moments1} and Definition \ref{def:GARG1} of GARG(1) it follows that
\begin{align}
\mathbb{E}(e^{X_{t+1}u}|\mathcal{F}_{t})=\varphi(u;\nu,c)e^{-\beta X_{t}V(u)},    
\end{align}
where we defined $V(u)=W(-\lambda \exp(-\lambda)\varphi(u;1,c))/\lambda+1$. Let us define the iterative map compositions $V_h(u)=V\circ(-\beta V_{h-1}(u))$ and $\varphi_{h}(u)=\varphi_{h-1}(u)\varphi(-\beta V_{h-1}(u);\nu,c)$, $h=2,3,\ldots$ with $V_1(u)=V(u)$ and $\varphi_{1}(u)=\varphi(u;\nu,c)$. Then, by the law of iterated expectations
\begin{align*}
&\mathbb{E}(e^{X_{t+h}u}|\mathcal{F}_{t})=\mathbb{E}(\mathbb{E}(e^{X_{t+h}u}|\mathcal{F}_{t+h-1})|\mathcal{F}_{t})=\varphi(u;\nu,c)\mathbb{E}(e^{-\beta X_{t+h-1}V(u)}|\mathcal{F}_{t})\\
&=\varphi_1(u)\mathbb{E}(\mathbb{E}(e^{-\beta X_{t+h-1}V_1(u)}|\mathcal{F}_{t+h-2})|\mathcal{F}_{t})\\
&=\varphi_1(u)\varphi(-\beta V_1(u);\nu,c)\mathbb{E}(e^{-\beta X_{t+h-2}V(-\beta V_1(u))}|\mathcal{F}_{t})\\
&=\varphi_2(u)\mathbb{E}(e^{-\beta X_{t+h-2}V_2(u)}|\mathcal{F}_{t})\\
&=\ldots\\
&=\varphi_{h-1}(u)\mathbb{E}(e^{-\beta X_{t+1}V_{h-1}(u)}|\mathcal{F}_{t})\\
&=\varphi_{h-1}(u)\varphi(-\beta V_{h-1}(u);\nu,c)\mathbb{E}(e^{-\beta X_{t}V(-\beta V_{h-1}(u))}|\mathcal{F}_{t})\\
&=\varphi_{h}(u)e^{-\beta X_{t}V_h(u)}.
\end{align*}
The functions $V$   is well defined when the argument of the first branch $W_0$ of the Lambert $W$ function satisfies $-\lambda\exp(-\lambda)c/(c-u)>-1/e$ that is for $u<c(1-\lambda\exp(1-\lambda))$. 
For $h\ge2$, $V_h(u)$ is well-defined for $u<u^*_h$ by Lemma 
\ref{laplaceTransformdomain}.
\end{proof}

\begin{proof}[Proof of Proposition \ref{prop:stationarydist}]
It is enough to show that 
\[
\sum_{h \ge0}
\log
\left(
1-
\frac{\beta/c\,V_h(u)}
{1+\beta/c\,V_h(u)}
\right)
\] 
is well-defined in a suitable neighbourhood of 
$0$. We shall show that it is well-defined for 
$u <u^*$ given in (ii) of Lemma \ref{laplaceTransformdomain}. 
Indeed,  for every $u\leq  u_0<u^*$, 
there is $\bar \varrho=\bar \varrho(u_0)$ with  $1>\bar \varrho>\varrho$,  such that
$|V_h(u)| \leq \beta^{-1}\bar \varrho^h|u|$.
Hence, fixing such an $u$, for $h$ big enough  
\[
|r_h(u)| :=\Big | \frac{\beta/c\,V_h(u)}
{1+\beta/c\,V_h(u)} \Big |\leq
\frac{2\beta}{c} |V_h(u)| 
\leq 
\frac{2}{c}|u| \bar \varrho^h \leq 0.5
\]
Since for $x \in [-0.5,0.5]$ one has  $\log(1+x)=x+R(x)$ with $|R(x)|\leq 4 |x|^2$ the convergence of the series follows easily.
Similarly $V_h(u) \to 0$ and this conclude the 
pointwise convergence of $\varphi_h(u) \to \varphi_\infty(u)$ for every $u$ in a neighbour of $0$.

The geometric bound gives locally uniform convergence of the logarithmic series near zero. Hence \(\varphi_\infty(u)\) is continuous at zero, with \(\varphi_\infty(0)=1\). Because the finite-horizon transforms converge to \(\varphi_\infty\), the transform continuity theorem yields a limiting probability law. Standard arguments conclude the proof. 
\end{proof}

\begin{proof}[Proof of Remark \ref{RemARG1}]
When $\lambda=0$ one has
\[
V(u)=\frac{u}{u-c},
\qquad
V_h(u)=
\frac{V(u)\varrho^{h-1}}
{1+V(u)\sum_{j=1}^{h-1}\varrho^j},
\]
where $\varrho=\beta/c$.
Moreover,
\[
1+\varrho V_j(u)
=
\frac{
1+V(u)\sum_{\ell=1}^{j}\varrho^\ell
}
{
1+V(u)\sum_{\ell=1}^{j-1}\varrho^\ell
},
\]
and therefore
\begin{align*}
&\varphi_h(u)=\varphi(u) \prod_{j=1}^{h-1}\varphi(-\beta V_{j}(u)) 
=\varphi(u) \prod_{j=1}^{h-1} \frac{1}{(1+\varrho V_j(u))^\nu}
=\varphi(u) \prod_{j=1}^{h-1} \left(\frac{1+ V(u) \sum_{\ell=1}^{j} \varrho^\ell }{1+ V(u)\sum_{\ell=1}^{j-1} \varrho^\ell }\right)^{-\nu}\\
&= \left(\frac{c}{c-u}\frac{1}{1+ V(u)\sum_{\ell=1}^{h-1} \varrho^\ell }\right)^{\nu}=\left(\frac{c}{c-u}\frac{u-c}{u-c+ u\sum_{\ell=1}^{h-1} \varrho^\ell }\right)^{\nu}=\left(\frac{c_h}{c_h-u}\right)^{\nu}
\end{align*}
where $c_h=c/\sum_{\ell=0}^{h-1} \varrho^\ell$. The two functions $V_h(u)$ and $\varphi_h(u)$ return the conditional Laplace transform for the ARG(1) given in \cite{Gourieroux2006}.  For $h\rightarrow+\infty$ and $\varrho<1$ one has $V_{h}(u)\rightarrow 0$ and $c_h\rightarrow c(1-\varrho)$. Thus, the limit of the  conditional Laplace transform becomes $\lim_{h \to +\infty} \mathbb{E}(e^{u X_{t+h}}|\mathcal{F}_{t})=(c(1-\varrho)/(c(1-\varrho)-u))^{\nu}$ which is the mgf of a $\mathcal{G}a(\nu,c(1-\varrho))$.
\end{proof}

\begin{proof}[Proof of Proposition \ref{prop:aggrstability}]
Let $\mathcal F_t^{(j)}=\sigma({X_s^{(j)}},{s\leq t})$. By independence of the component processes and using Proposition~\ref{prop:condLaplace},
\begin{eqnarray*}
&&\mathbb E\left(e^{uZ_{t+h}} \middle| \, \, \mathcal G_t\right)=
\mathbb E\left( 
\prod_{j=1}^m
\mathbb  E\left(e^{uX_{t+h}^{(j)}} \middle| \, \, \mathcal F_t^{(j)}\right) \middle|\,\,\mathcal G_t\right)\\
&&=\mathbb E\left ( \prod_{j=1}^m
\varphi_{h,j}(u)
e^{-\beta X_t^{(j)}V_h(u)} \middle| \, \, \mathcal G_t
\right)\\
&&=\left(\prod_{j=1}^m\varphi_{h,j}(u)\right)
\mathbb E\left (
\exp\left\{
-\beta V_h(u)\sum_{j=1}^mX_t^{(j)}
\right\} \middle| \, \, \mathcal G_t  \right )\\
&&=\left(\prod_{k=0}^{h-1}\left(1+\frac{\beta}{c}V_k(u)\right)^{-\sum_{j=1}^{m}\nu_j}\right)
\mathbb E\left (
\exp\left\{
-\beta V_h(u)\sum_{j=1}^mX_t^{(j)}
\right\} \middle| \, \,  \mathcal G_t  \right ) \\
&&=\varphi_h(u;\widetilde{\nu},c)
e^{-\beta Z_tV_h(u)}.
\end{eqnarray*}
\end{proof}

\begin{proof}[Proof of Proposition \ref{prop:cont_lim}]
Let us define
\[
a_h(x,\tau)=\frac{1}{h}\mathbb{E}[\tilde X_{\tau+h}^{(h)}-\tilde X_\tau^{(h)}|\tilde X_\tau^{(h)}=x]
\]
and
\[
b_h(x,\tau)=\frac{1}{h}\mathbb{E}[|\tilde X_{\tau+h}^{(h)}-\tilde X_\tau^{(h)}|^2 |\tilde X_\tau^{(h)}=x].
\]

Next, we show that Conditions 1-4 in \cite{wu2024continuous} Th. 5 are satisfied.
\begin{enumerate}
\item Condition 1 (A.1-A.2). If $t h \leq \tau <(t+1)h$, 
then $\tilde X_{\tau+h}^{(h)}-\tilde X_\tau^{(h)}=
 X_{t+1}^{(h)}- X_t^{(h)}$, hence 
using \eqref{condmeanX_t}-\eqref{condvarX_t}, one can write for every $x >0$, $h>0$, $\tau>0$
\[
a_h(x,\tau)=\frac{\mu_h}{h} + \frac{\varrho_h-1}{h} x
\]
and 
\[
b_h(x,\tau)=\frac{\phi_h}{h} (\mu_h +\varrho_h(1+\zeta_h^2)x)
+a_h(x,\tau)^2 h.
\]
Note that $a_h$ and $b_h$ do not depend on $\tau$.
Hence, for every $R<\infty$ under the assumptions of  Proposition  \ref{prop:cont_lim} one has 
\[
\lim_{h \to 0^+}\sup_{\tau\geq0} \sup_{0\leq x\leq R} |a_h(x,\tau)-
(\mu+\varrho x)|=0
\]
and 
\[
\lim_{h \to 0^+}\sup_{\tau\geq0} \sup_{0\leq x\leq R} |b_h(x,\tau)-
\phi(1+\zeta^2)x|=0.
\]
\item Condition 1 (A.3). To prove  \[
    \lim_{h \to 0^+}\sup_{\tau\geq0} \sup_{0\leq x\leq R}  \frac{1}{h}\mathbb{E}[|\tilde X_{\tau+h}^{(h)}-\tilde X_\tau^{(h)}|^4 |\tilde X_\tau^{(h)}=x]=0,
\]
we use  the upper bound
\[
\begin{split}
\mathbb{E}\Big[|\tilde X_{\tau+h}^{(h)}-\tilde X_\tau^{(h)}|^4 \Big|\tilde X_\tau^{(h)}=x\Big]&=
\mathbb{E}\Big[| X_{t+1}^{(h)}- X_t^{(h)}|^4\Big | X_t^{(h)}=x\Big] \\
&\leq2^{3}\Big( \mathbb{E}\Big[ \big| X_{t+1}^{(h)}- \mathbb{E} [ X_{t+1}^{(h)}\big|Z_{t+1}] \ |^4 \Big | X_t^{(h)}=x \Big]
\\
& 
+ \mathbb{E}\Big[\big | \mathbb{E} [ X_{t+1}^{(h)}\big|Z_{t+1}] - X_t^{(h)} \big|^4 \Big | X_t^{(h)}=x \Big ] \Big)
=: 2^{3}( A_h+B_h)  \\
\end{split}
\]
To deal with $A_h$, recall that 
$X_{t+1}^{(h)} $ given $Z_{t+1}$ is $\mathcal{G}a(\nu_h+Z_{t+1},c_h)$ 
and if $Y \sim \mathcal{G}a(\nu,c)$
then $\mathbb{E}|Y- \mathbb{E}[Y]|^4=\frac{3}{c^4}\nu(\nu+2)$. Hence,
\[
A_h=\frac{3}{c_h^4} \mathbb{E}[(\nu_h+Z_{t+1})(\nu_h+Z_{t+1}+2)| X_t^{(h)}=x].
\]
Now $Z_{t+1}|X_t^{(h)} \sim \mathcal{GP}(\lambda_h,\beta_h X_t^{(h)})$. Using $ \mathbb{E}[Z_{t+1}|X_t^{(h)}=x]=
\beta_h x/(1-\lambda_h)$ and $ \mathbb{V}(Z_{t+1}|X_t^{(h)}=x)=\beta_h x/(1-\lambda_h)^3$, 
see \eqref{mom1&2GP},
after some algebra, one obtains 
\[
A_h=3 [\phi_h^2 \mu_h^2+2 \mu_h \phi_h^3+ 
2(\mu_h \phi_h^2 +\phi^3_h)\varrho_h x
+\varrho_h \phi_h^3 \zeta_h^2 x
+\varrho_h^2 \phi_h^2 x^2]. 
\]
As for $B_h$, note that $\mathbb{E} [ X_{t+1}^{(h)}\big|Z_{t+1}]=(\nu_h+Z_{t+1})c^{-1}_h$ and hence
one can write 
\[
B_h  \leq 3^3 \Big (\frac{\nu_h^4}{c_h^4} +
 \mathbb{E}\Big [\big|c_h^{-1}Z_{t+1}- \mathbb{E}[c_h^{-1}Z_{t+1}|X_t^{(h)}] \big |^4\Big | X_t^{(h)} =x\Big] 
 +\Big |  \mathbb{E}[c_h^{-1}Z_{t+1}|X_t^{(h)}=x]-x\Big|^4 \Big ).
\]
The first term is $\mu_h^4$, for the  third  note that  $c_h^{-1}\mathbb{E}[Z_{t+1}|X_t^{(h)}=x]-x=\beta_h x((1-\lambda_h)c_h)^{-1}-x=(\varrho_h-1)x$. 
Finally, 
\[
 \mathbb{E}\Big [\big|Z_{t+1}- \mathbb{E}[Z_{t+1}|X_t^{(h)}] \big |^4\Big | X_t^{(h)} =x\Big] =3\beta_h^2 x^2/(1-\lambda_h)^{6}+\beta_h x/(1-\lambda_h)^{7}(1+8\lambda_h+6\lambda_h^2),
\] 
\citep[see][ch. 9]{ConFam2006}. 
In conclusion 
\[
\frac{B_h}{h} \leq \frac{27}{h} \Big ( \mu_h^4
+ (\varrho_h-1)^4x^4 +
3 \varrho_h^2 \zeta_h^4 \phi_h^2 x^2+
\varrho_h \phi_h^3 \zeta_h^6  x(1+8\lambda_h+6\lambda_h^2)
\Big ).
\]
Since $\mu_h=\mathcal{O}(h)$, $\varrho_h-1=\mathcal{O}(h)$, $\phi_h=\mathcal{O}(h)$,
$\zeta_h=\mathcal{O}(1)$ and $0\leq\lambda_h<1$, both $A_h/h \to 0$ and $B_h/h \to 0$ for $h\to 0^+$ and uniformly for $0\leq x\leq R$. Consequently,
\[
\sup_{\tau\geq0}\sup_{0\leq x\leq R}\frac1h
\mathbb E[|\tilde X_{\tau+h}^{(h)}-\tilde X_\tau^{(h)}|^4
\mid\tilde X_\tau^{(h)}=x]\longrightarrow0.
\]
\item Condition 2. It holds with
$\sigma(x)=\sqrt{\phi(1+\zeta^2)x}$ on $[0,\infty)$.
To apply Th. 5 in its stated form on $\mathbb R$, extend the chain
from a negative state $x$ by the deterministic transition
$x\mapsto x+h(\mu+\varrho x)$.
This extension does not change any chain started in $[0,\infty)$.
On $\mathbb R$, the limiting coefficients are
$a(x)=\mu+\varrho x$, $b(x)=\phi(1+\zeta^2)x^+$, $\sigma(x)=\sqrt{\phi(1+\zeta^2)x^+}$, with $x^+=\max(x,0)$. They are continuous, and $b=\sigma^2$.
At $x<0$, the extended chain has first moment per unit time $a(x)$, second moment per unit time $h\,a(x)^2$, and fourth absolute moment
per unit time $h^3a(x)^4$. Thus Condition 1 (A.1-A.3) holds uniformly on every compact subset of $\mathbb R$ as well.
\item Conditions 3--4.
Condition 3 follows from the assumed convergence of the initial laws.
By \cite[Proposition~2.2]{BolyogPap2016}, the CIR equation
\[
dX_t=(\mu+\varrho X_t)\,dt
+\sqrt{\phi(1+\zeta^2)X_t}\,dW_t
\]
admits a global nonnegative strong solution with initial law $\nu_0$ supported on $[0,+\infty)$,
for $\mu\geq0$, $\varrho\in\mathbb R$ and $\phi\geq0$.
This solution also solves the extended SDE on $\mathbb R$.
Moreover, the extended drift is Lipschitz and
\[
|\sigma(x)-\sigma(y)|^2
\leq \phi(1+\zeta^2)|x-y|,
\qquad x,y\in\mathbb R.
\]
Thus, when $\phi>0$, pathwise uniqueness for the extended SDE
follows from \cite[Theorem~1]{YamadaWatanabe1971};
when $\phi=0$, it follows from uniqueness for the corresponding
linear ODE. Pathwise uniqueness implies uniqueness in law,
so Condition 4 holds.
Hence all four conditions of Theorem~5 are satisfied,
and the asserted convergence follows.
The limiting process has continuous nonnegative paths.
\end{enumerate}
\end{proof}

\begin{proof}[Proof of Proposition \ref{prop:condLaplaceARGp}]
Using the conditional Laplace transform in Proposition \ref{prop:condLaplace} for $h=1$ we obtain
\begin{eqnarray*}
&&\mathbb{E}(e^{\underline{X}_{t+1}'u}|\mathcal{F}_t)= e^{X_{t}u_2+\ldots+X_{t+2-p}u_p}\mathbb{E}(e^{X_{t+1}u_1}|\mathcal{F}_t)\\
&&=e^{X_{t}u_2+\ldots+X_{t+2-p}u_p}\varphi(u_1;\nu,c)e^{-\underline{\beta}'\underline{X}_{t}V(u_1)}\\
&&=\varphi(u_1;\nu,c)e^{X_{t}u_2+\ldots+X_{t+2-p}u_p}e^{-V(u_1)\beta_1 X_t-\ldots-V(u_1)\beta_{p-1} X_{t+2-p}-V(u_1)\beta_p X_{t+1-p}}\\
&&=\varphi(u_1;\nu,c)e^{-\underline{a}(u)'\underline{X}_{t}},
\end{eqnarray*}
where $u_1< c(1-\lambda e^{1-\lambda})$, $\underline{a}(u)=(V(u_1)\beta_1-u_2,\ldots,V(u_1)\beta_{p-1}-u_{p},V(u_1)\beta_{p})'$.
\end{proof}

\begin{proof}[Proof of Proposition \ref{prop:condLaplaceZARG}] Let $X \sim f_{\mathcal{GNG}a}^{*}
\left(
\cdot;0,\theta,c,\lambda
\right)$, then
\begin{align*}
   M_{X}(u)&=\mathbb{E}(\mathbb{E}(e^{X u}|Z))=
   \mathbb{E}\Big(\mathbb{I}(Z>0) \mathbb{E}(e^{X u}|Z)\Big)+
e^0P(Z=0)\\
&=\mathbb{E}\left(\left(\frac{c}{c-u}\right)^{Z}\mathbb{I}(Z>0) + \mathbb{I}(Z=0)\right)
=\mathbb{E}\left(\left(\frac{c}{c-u}\right)^{Z} \right)
\\
   &=\exp(-\theta/\lambda(W(-\lambda\varphi(u;1,c)\exp(-\lambda))+\lambda))=\exp(-\theta V(u)),
\end{align*}
with 
$V(u)=W(-\lambda \exp(-\lambda)\varphi(u;1,c))/\lambda+1$.
Hence
\begin{eqnarray*}
&&\mathbb{E}(e^{uX_{t+h}}|\mathcal{F}_t)=\mathbb{E}(\mathbb{E}(e^{uX_{t+h}}|\mathcal{F}_{t+h-1})|\mathcal{F}_t)\\
&&=\mathbb{E}(e^{-(\alpha+\beta X_{t+h-1})V(u)}|\mathcal{F}_t)\\
&&=e^{-\alpha V(u)}\mathbb{E}(e^{X_{t+h-1}(-\beta V(u))}|\mathcal{F}_t)\\
&&=e^{-\alpha V(u)-\alpha V(-\beta V(u))}\mathbb{E}(e^{-\beta X_{t+h-2}V(-\beta V(u))}|\mathcal{F}_t)\\
&&=e^{-\alpha V(u)-\alpha V_2(u)}\mathbb{E}(e^{-\beta X_{t+h-2}V_2(u)}|\mathcal{F}_t)\\
&&\vdots\\
&&=e^{-\alpha \sum_{k=1}^{h}  V_k(u)}
e^{-\beta X_t V_h(u)},
\end{eqnarray*}
where $u< c(1-\lambda e^{1-\lambda})$,  $V_{h}(u)=V(-\beta V_{h-1}(u))$ $h\geq2$ with initial condition $V_{1}(u)=V(u)$.
\end{proof}

For notational convenience, from now on,  we drop the subscripts from all observable and transition densities.

\begin{proof}[Proof of Proposition \ref{prop:CLik}]
\par\noindent

\par\noindent ($\mathcal{M}_1$) For the stochastic volatility model, the conditional likelihood is
\begin{align*}
    &f(Y_t|N_t)=\int_{0}^{\infty}\frac{1}{\sqrt{2\pi X_t}}e^{-\frac{1}{2X_t}(Y_t-\delta-\gamma X_t)^2}\sum_{z=N_t}^{\infty}\frac{1}{\Gamma(\nu+z)}c^{\nu+z}X_{t}^{\nu+z-1}e^{-cX_t}g_{\mathcal{BT}}(z;\lambda,N_t)dX_t\\
    &=\sum_{z=N_t}^{\infty}g_{\mathcal{BT}}(z;\lambda,N_t)\frac{1}{\sqrt{2\pi }}\frac{e^{\gamma (Y_t-\delta)}c^{\nu+z}}{\Gamma(\nu+z)}\int_{0}^{\infty}X_t^{\nu+z-\frac{1}{2}-1}e^{-\frac{1}{2}((Y_t-\delta)^2\frac{1}{X_t}+(\gamma^2+2c)X_t)}dX_t\\
    &=\sum_{z=N_t}^{\infty}g_{\mathcal{BT}}(z;\lambda,N_t)\left(\frac{|Y_t-\delta|}{\sqrt{\gamma^2+2c}}\right)^{\nu+z-\frac{1}{2}}\frac{c^{\nu+z}e^{\gamma (Y_t-\delta)}}{\sqrt{2\pi }\Gamma(\nu+z)}2K_{\nu+z-\frac{1}{2}}(|Y_t-\delta|\sqrt{\gamma^2+2c})\\
    &=\sum_{z=N_t}^{\infty}g_{\mathcal{BT}}(z;\lambda,N_t)\frac{((\sqrt{\gamma^2+2c})^2-\gamma^2)^{\nu+z}}{2^{\nu+z}(\sqrt{\gamma^2+2c})^{\nu+z-\frac{1}{2}}}\frac{\sqrt{2}|Y_t-\delta|^{\nu+z-\frac{1}{2}}}{\sqrt{\pi }\Gamma(\nu+z)}K_{\nu+z-\frac{1}{2}}(|Y_t-\delta|\sqrt{\gamma^2+2c})e^{\gamma (Y_t-\delta)}\\
    &=\sum_{z=N_t}^{\infty}g_{\mathcal{BT}}(z;\lambda,N_t)f_{\mathcal{NG}}(Y_t;\delta,\sqrt{\gamma^2+2c},\gamma,\nu+z),
\end{align*} 
where the integral is evaluated using the normalizing constant of the GIG distribution $\mathcal{G}i\mathcal{G}(\nu+z-1/2,(Y_t-\delta)^2,\gamma^2+2c)$ (see Definition \ref{distr:gig}). Thus, the conditional likelihood is a mixture of normal--gamma distributions $f_{\mathcal{NG}}(Y_t;\delta,\sqrt{\gamma^2+2c},\gamma,\nu+Z_t)$ (see Definition \ref{distr:ng}) with a BT mixing distribution.

\medskip

\par\noindent ($\mathcal{M}_2$)  For the stochastic duration model, the conditional likelihood is
\begin{align*}
    &f(Y_t|N_t)=\int_{0}^{\infty}\frac{1}{\Gamma(\kappa)}(\gamma X_t)^{\kappa}Y_t^{\kappa-1}e^{-\gamma X_t Y_t}\sum_{z=N_t}^{\infty}\frac{1}{\Gamma(\nu+z)}c^{\nu+z}X_{t}^{\nu+z-1}e^{-cX_t}g_{\mathcal{BT}}(z;\lambda,N_t)dX_t\\
    &=\sum_{z=N_t}^{\infty}g_{\mathcal{BT}}(z;\lambda,N_t)\frac{1}{\Gamma(\nu+z)}\frac{1}{\Gamma(\kappa)}\gamma^{\kappa}Y_t^{\kappa-1}c^{\nu+z}\int_{0}^{\infty} X_{t}^{\kappa+\nu+z-1}e^{-(c+\gamma Y_t)X_t}dX_t\\
    &=\sum_{z=N_t}^{\infty}g_{\mathcal{BT}}(z;\lambda,N_t)\frac{\Gamma(\kappa+\nu+z)}{\Gamma(\nu+z)\Gamma(\kappa)}\left(\frac{\gamma}{c}\right)^{\kappa}Y_t^{\kappa-1}(1+\frac{\gamma}{c} Y_t)^{-(\kappa+\nu+z)}\\
    &=\sum_{z=N_t}^{\infty}g_{\mathcal{BT}}(z;\lambda,N_t)f_{\mathcal{GB}2}(Y_t;1,c/\gamma,1,\kappa,\nu+z),
\end{align*}
where the before-last line follows from the definition of gamma distribution $\mathcal{G}a(\kappa+\nu+z,c+\gamma Y_t)$. The conditional likelihood is a mixture of Generalised Beta Prime distributions of the second kind $f_{\mathcal{GB}2}(Y_t;1,c/\gamma,1,\kappa,\nu+Z_t)$ (see Definition \ref{distr:beta}) with BT mixing distribution.

\medskip

\par\noindent  ($\mathcal{M}_3$) For the Poisson count model, the conditional likelihood is
\begin{align*}
    &f(Y_t|N_t)=\int_{0}^{\infty}\frac{1}{\Gamma(Y_t+1)}e^{-\gamma X_t}(\gamma X_t)^{Y_t}\sum_{z=N_t}^{\infty}\frac{1}{\Gamma(\nu+z)}c^{\nu+z}X_{t}^{\nu+z-1}e^{-cX_t}g_{\mathcal{BT}}(z;\lambda,N_t)dX_t\\
    &=\sum_{z=N_t}^{\infty}g_{\mathcal{BT}}(z;\lambda,N_t)\frac{1}{\Gamma(Y_t+1)}\frac{1}{\Gamma(\nu+z)}c^{\nu+z}\int_{0}^{\infty}e^{-\gamma X_t}(\gamma X_t)^{Y_t}X_{t}^{\nu+z-1}e^{-cX_t}dX_t\\
    &=\sum_{z=N_t}^{\infty}g_{\mathcal{BT}}(z;\lambda,N_t)\frac{1}{\Gamma(Y_t+1)}\frac{1}{\Gamma(\nu+z)}c^{\nu+z}\gamma^{Y_t}\int_{0}^{\infty}e^{-(c+\gamma )X_t}X_{t}^{\nu+z+Y_t-1}dX_t\\
    &=\sum_{z=N_t}^{\infty}g_{\mathcal{BT}}(z;\lambda,N_t)\frac{1}{\Gamma(Y_t+1)}\frac{1}{\Gamma(\nu+z)}c^{\nu+z}\gamma^{Y_t}(c+\gamma)^{-(\nu+z+Y_t)}\Gamma(\nu+z+Y_t+1-1)\\
    &=\sum_{z=N_t}^{\infty}g_{\mathcal{BT}}(z;\lambda,N_t)g_{\mathcal{NB}}(Y_t;\nu+z,\gamma/(c+\gamma))
\end{align*} 
which is a Negative Binomial mixture $\mathcal{MNB}(\gamma/(c+\gamma),\nu,\lambda,N_t)$, where $g_{\mathcal{NB}}(Y_t;\nu+Z_t,\gamma/(c+\gamma))$ is the pmf of a Negative Binomial $\mathcal{NB}(\nu+Z_t,\gamma/(c+\gamma))$.
\end{proof}

\begin{proof}[Proof of Proposition \ref{prop:margtrans}]
In the following, we use a discrete variable, customarily called modified Borel-Tanner and denoted by $\mathcal{BT}^*_i(\tilde\vartheta_i,n,y)$ ($i=1,2,3$), which is defined by the following re-weighting of the pmf
\begin{equation}\label{def:modifiedBT}
    g_{\mathcal{BT}^{*}_i}(z;\tilde \vartheta_i,n,y)=\frac{h_i(z,y, \tilde \vartheta_i)g_{\mathcal{BT}}(z;\lambda,n)}{\sum_{\ell=n}^{\infty}h(\ell,y)g_{\mathcal{BT}}(\ell;\lambda,n)}.
\end{equation}

Here, for the relevant observation model,
\[
    h_i(z,y, \tilde\vartheta_i)=\int_0^\infty f_i(y|x)f_{\mathcal{G}a}(x;\nu+z,c)\,dx,
\]
where $f_i(y\mid x)$ $i = 1,2,3$ is the likelihood of the model $\mathcal{M}_i$ in Definition \ref{defin:statespace}. Note that the denominator is $f(y|N_{t-1}=n)$ and thus finite. For simplicity, we omit the dependence on $\tilde\vartheta_i$ in $h_i$, thus $    h_i(z,y, \tilde\vartheta_i)= h_i(z,y)$. The expression of $h_i(z,y)$ for each $i$ is provided below.

\par\noindent ($\mathcal{M}_1$) For the stochastic volatility model, the conditional likelihood is
\begin{align*}
    &f(N_t|N_{t-1},Y_{t-1})=\int_{0}^{\infty} f(N_t|X_{t-1})f(X_{t-1}|Y_{t-1},N_{t-1})d X_{t-1}\\ &\propto\int_{0}^{+\infty}f(N_t|X_{t-1})\frac{1}{\sqrt{2\pi X_{t-1}}}e^{-\frac{1}{2X_{t-1}}(Y_{t-1}-\delta-\gamma X_{t-1})^2}\nonumber\\ &\quad\cdot\sum_{z=N_{t-1}}^{\infty}\frac{1}{\Gamma(\nu+z)}c^{\nu+z}X_{t-1}^{\nu+z-1}e^{-cX_{t-1}}g_{\mathcal{BT}}(z;\lambda,N_{t-1})dX_{t-1}\\
    &=\frac{\beta^{N_t}}{N_t!}\sum_{z=N_{t-1}}^{\infty}\phi(z,Y_{t-1},N_{t-1})\int_{0}^{+\infty}X_{t-1}^{\psi(z)+N_t-1}e^{-\frac{1}{2X_{t-1}}\zeta(Y_{t-1})-\frac{1}{2}(\gamma^2+2c+2\beta)X_{t-1}}dX_{t-1}
\end{align*}
\begin{align*}
    &=\frac{\beta^{N_t}}{N_t!}\sum_{z=N_{t-1}}^{\infty}\phi(z,Y_{t-1},N_{t-1})2K_{\psi(z)+N_t}(\sqrt{\zeta(Y_{t-1})(\gamma^2+2c+2\beta)})\left(\frac{\zeta(Y_{t-1})}{\gamma^2+2c+2\beta}\right)^{\frac{\psi(z)+N_t}{2}}\\
    &=\sum_{z=N_{t-1}}^{\infty}\phi(z,Y_{t-1},N_{t-1})\frac{1}{N_t!}2\left(\frac{\beta^2\zeta(Y_{t-1})}{\gamma^2+2c+2\beta}\right)^{\frac{N_t}{2}}\\
    &\quad\cdot K_{\psi(z)+N_t}(\sqrt{\zeta(Y_{t-1})(\gamma^2+2c+2\beta)})\left(\frac{\zeta(Y_{t-1})}{\gamma^2+2c+2\beta}\right)^{\frac{\psi(z)}{2}},
    \end{align*} 
where we defined $\phi(z,Y_{t-1},N_{t-1})=\Gamma(\nu+z)^{-1}c^{\nu+z}(2\pi)^{-1/2}\exp\{\gamma(Y_{t-1}-\delta)\}g_{\mathcal{BT}}(z;\lambda,N_{t-1})$, $\psi(z)=\nu+z-1/2$ and $\zeta(Y_{t-1})=(Y_{t-1}-\delta)^2$. Following the definition of the Sichel distribution in \ref{distr:s} we conclude
\begin{align*}
    &f(N_t|N_{t-1},Y_{t-1})\propto\sum_{z=N_{t-1}}^{\infty}f_{\mathcal{S}}(N_t;\psi(z),\zeta(Y_{t-1})\beta,(2c+\gamma^2)/\beta)h_1(z,Y_{t-1})g_{\mathcal{BT}}(z;\lambda,N_{t-1})\\
    &f(N_t|N_{t-1},Y_{t-1})=\sum_{z=N_{t-1}}^{\infty}f_{\mathcal{S}}(N_t;\psi(z),\zeta(Y_{t-1})\beta,(2c+\gamma^2)/\beta)g_{\mathcal{BT}^*_1}(z;\tilde \vartheta_1,N_{t-1},Y_{t-1}),
\end{align*}
where
\begin{align*}
h_1(z,Y_{t-1})&=\frac{2c^{\nu+z}\exp\{\gamma(Y_{t-1}-\delta)\}}{\Gamma(\nu+z)\sqrt{2\pi}} K_{\psi(z)}\left(\sqrt{\zeta(Y_{t-1})(\gamma^2+2c)}\right)
\left(\frac{\zeta(Y_{t-1})}{\gamma^2+2c}\right)^{\psi(z)/2}.
\end{align*}

\medskip

\par\noindent ($\mathcal{M}_2$) For the stochastic duration model, the conditional likelihood is
\begin{align}
        &f(N_t|N_{t-1},Y_{t-1})=\int_{0}^{\infty} f(N_t|X_{t-1})f(X_{t-1}|Y_{t-1},N_{t-1})d X_{t-1}\\ &\propto\int_{0}^{+\infty}f(N_t|X_{t-1})(X_{t-1}\gamma)^\kappa\frac{1}{\Gamma(\kappa)}Y_{t-1}^{\kappa-1}e^{-\gamma X_{t-1}Y_{t-1}}\nonumber\\ &\quad\cdot\sum_{z=N_{t-1}}^{\infty}\frac{1}{\Gamma(\nu+z)}c^{\nu+z}X_{t-1}^{\nu+z-1}e^{-cX_{t-1}}g_{\mathcal{BT}}(z;\lambda,N_{t-1})dX_{t-1}\\
        &=\frac{\beta^{N_t}}{N_t!}\sum_{z=N_{t-1}}^{\infty}\frac{\gamma^{\kappa}Y_{t-1}^{\kappa-1}c^{\nu+z}}{\Gamma(\nu+z)\Gamma(\kappa)}g_{\mathcal{BT}}(z;\lambda,N_{t-1})\int_{0}^{+\infty}X_{t-1}^{\psi(z)+N_t-1}e^{-\zeta(Y_{t-1})X_{t-1}}dX_{t-1}\\
        &=\sum_{z=N_{t-1}}^{\infty}
    \frac{\gamma^{\kappa}Y_{t-1}^{\kappa-1}c^{\nu+z}}{\Gamma(\nu+z)\Gamma(\kappa)}g_{\mathcal{BT}}(z;\lambda,N_{t-1})\frac{\beta^{N_t}}{\Gamma(N_t+1)}\frac{\Gamma(\psi(z)+N_t)}{\zeta(Y_{t-1})^{\psi(z)+N_t}}\\  
    &=\sum_{z=N_{t-1}}^{\infty}\phi(z,Y_{t-1},N_{t-1})\frac{\Gamma(\psi(z)+N_t)}{\Gamma(N_t+1)}\left(\frac{\beta}{\zeta(Y_{t-1})}\right)^{N_t}\\
    &=\sum_{z=N_{t-1}}^{\infty}\phi(z,Y_{t-1},N_{t-1})f_{\mathcal{NB}}(N_t;\psi(z),\beta/\zeta(Y_{t-1}))(1-\beta/\zeta(Y_{t-1}))^{-\psi(z)}\Gamma(\psi(z)),
    \end{align}
where we defined 
$\phi(z,Y_{t-1},N_{t-1})=\Gamma(\nu+z)^{-1}\Gamma(\kappa)^{-1}\gamma^{\kappa}Y_{t-1}^{\kappa-1}c^{\nu+z}\zeta(Y_{t-1})^{-\psi(z)} g_{\mathcal{BT}}(z;\lambda,N_{t-1})$, $\psi(z)=\kappa+\nu+z$ and $\zeta(Y_{t-1})=\beta+c+\gamma Y_{t-1}$. Following the definition of NB as a special case of the Sichel distribution in \ref{distr:s} we conclude
\begin{align*}
    &f(N_t|N_{t-1},Y_{t-1})\propto\sum_{z=N_{t-1}}^{\infty}f_{\mathcal{NB}}(N_t;\kappa+\nu+z,\beta/(\beta+c+\gamma Y_{t-1}))h_2(z,Y_{t-1})g_{\mathcal{BT}}(z;\lambda,N_{t-1})\\
    &f(N_t|N_{t-1},Y_{t-1})=\sum_{z=N_{t-1}}^{\infty}f_{\mathcal{NB}}(N_t;\kappa+\nu+z,\beta/(\beta+c+\gamma Y_{t-1}))g_{\mathcal{BT}^*_2}(z;\tilde\vartheta_2,N_{t-1},Y_{t-1}),
\end{align*}
where $h_2(z,Y_{t-1})=\Gamma(\nu+z)^{-1}\Gamma(\kappa)^{-1}\gamma^{\kappa}Y_{t-1}^{\kappa-1}c^{\nu+z}\Gamma(\psi(z))(c+\gamma Y_{t-1})^{-\psi(z)}$.

\medskip

\par\noindent ($\mathcal{M}_3$) For the stochastic Poisson count model, the conditional likelihood is
\begin{align*}
        &f(N_t|N_{t-1},Y_{t-1})=\int_{0}^{\infty} f(N_t|X_{t-1})f(X_{t-1}|Y_{t-1},N_{t-1})d X_{t-1}\\ &\propto\int_{0}^{+\infty}f(N_t|X_{t-1})
        \frac{1}{Y_{t-1}!}e^{-\gamma X_{t-1}}(\gamma X_{t-1})^{Y_{t-1}}
        \nonumber\\ &\quad\cdot\sum_{z=N_{t-1}}^{\infty}\frac{1}{\Gamma(\nu+z)}c^{\nu+z}X_{t-1}^{\nu+z-1}e^{-cX_{t-1}}g_{\mathcal{BT}}(z;\lambda,N_{t-1})dX_{t-1}
\end{align*}
\begin{align*}        
        &=\frac{\beta^{N_t}}{N_t!}\sum_{z=N_{t-1}}^{\infty}\frac{c^{\nu+z}\gamma^{Y_{t-1}}}{Y_{t-1}!\Gamma(\nu+z)}g_{\mathcal{BT}}(z;\lambda,N_{t-1})\int_{0}^{+\infty}X_{t-1}^{\psi(z,Y_{t-1})+N_t-1}e^{-\zeta X_{t-1}}dX_{t-1}\\
        &=\sum_{z=N_{t-1}}^{\infty}
    \frac{c^{\nu+z}\gamma^{Y_{t-1}}}{Y_{t-1}!\Gamma(\nu+z)}g_{\mathcal{BT}}(z;\lambda,N_{t-1})\frac{\beta^{N_t}}{\Gamma(N_t+1)}\frac{\Gamma(\psi(z,Y_{t-1})+N_t)}{\zeta^{\psi(z,Y_{t-1})+N_t}}\\  
    &=\sum_{z=N_{t-1}}^{\infty}\phi(z,Y_{t-1},N_{t-1})\frac{\Gamma(\psi(z,Y_{t-1})+N_t)}{\Gamma(N_t+1)}\left(\frac{\beta}{\zeta}\right)^{N_t}\\
    &=\sum_{z=N_{t-1}}^{\infty}\phi(z,Y_{t-1},N_{t-1})f_{\mathcal{NB}}(N_t;\psi(z,Y_{t-1}),\beta/\zeta)(1-\beta/\zeta)^{-\psi(z,Y_{t-1})}\Gamma(\psi(z,Y_{t-1})),
    \end{align*}
where  $\phi(z,Y_{t-1},N_{t-1})=\Gamma(\nu+z)^{-1}\gamma^{Y_{t-1}}c^{\nu+z}\Gamma(Y_{t-1}+1)^{-1}\zeta^{-\psi(z,Y_{t-1})} g_{\mathcal{BT}}(z;\lambda,N_{t-1})$, $\psi(z,Y_{t-1})=Y_{t-1}+\nu+z$ and $\zeta=\beta+\gamma+c$. Following the definition of NB, as a special case of the Sichel distribution in \ref{distr:s}, we conclude
\begin{align*}
    &f(N_t|N_{t-1},Y_{t-1})\propto\sum_{z=N_{t-1}}^{\infty}f_{\mathcal{NB}}(N_t;Y_{t-1}+\nu+z,\beta/(\beta+\gamma+c))h_3(z,Y_{t-1})g_{\mathcal{BT}}(z;\lambda,N_{t-1})\\
    &f(N_t|N_{t-1},Y_{t-1})=\sum_{z=N_{t-1}}^{\infty}f_{\mathcal{NB}}(N_t;Y_{t-1}+\nu+z,\beta/(\beta+\gamma+c))g_{\mathcal{BT}^*_3}(z;\tilde\vartheta_3,N_{t-1},Y_{t-1}),
\end{align*}
where  $h_3(z,Y_{t-1})=(\Gamma(\nu+z)\Gamma(Y_{t-1}+1))^{-1}\gamma^{Y_{t-1}}c^{\nu+z}(\gamma+c)^{-\psi(z,Y_{t-1})}\Gamma(\psi(z,Y_{t-1}))$.
\end{proof}

\begin{proof}[Proof of \ref{prop:improper-priors}]
For observations $X_1,\ldots,X_T$, the conditional likelihood is
\begin{equation}\label{eq:garg_likelihood}
L(\vartheta|X_{1:T})
=\prod_{t=1}^{T}\left[
\sum_{z=0}^{\infty}
f_{\mathcal{G}a}\left(X_{t};\frac\mu\phi+z,\frac1\phi\right)
g_{\mathcal{GP}}\left(z;1-\frac1\zeta,
\frac{\varrho X_{t-1}}{\phi\zeta}\right)\right].
\end{equation}
Define $S_+=\sum_{t=1}^{T}X_t$ and $S_-=\sum_{t=0}^{T-1}X_t$, since all terms in the mixture representation are nonnegative, and $g_{\mathcal{GP}}(0;1-1/\zeta,\varrho X_{t-1}/(\phi\zeta))=e^{-\varrho X_{t-1}/(\phi\zeta)}$, retaining only the $z=0$ term gives
\begin{equation}\label{eq:zero_count_lower_bound}
L(\vartheta|X_{1:T})\geq
A_T(\mu,\phi)\exp\left\{-\frac{\varrho S_-}{\phi\zeta}\right\}>0,
\end{equation}
where the function
\[
A_T(\mu,\phi)=\prod_{t=1}^{T}
f_{\mathcal{G}a}\left(X_t;\frac\mu\phi,\frac1\phi\right)
=\frac{\prod_{t=1}^{T}X_t^{\mu/\phi-1}}
{\Gamma(\mu/\phi)^T}\phi^{-T\mu/\phi}e^{-S_+/\phi}
\]
is finite, continuous, and strictly positive on $(0,\infty)^2$.

For part~(a), for every fixed $(\mu,\phi,\varrho)$,
\[
\exp\left\{-\frac{\varrho S_-}{\phi\zeta}\right\}
\geq
\exp\left\{-\frac{\varrho S_-}{\phi}\right\},
\qquad \zeta>1.
\]
Hence
\[
\begin{aligned}
\int_1^\infty
L(\mu,\varrho,\phi,\zeta\mid X_{1:T})\,d\zeta
&\geq
A_T(\mu,\phi)
\exp\left\{-\frac{\varrho S_-}{\phi}\right\}
\int_1^\infty d\zeta=+\infty.
\end{aligned}
\]
Since the integrand is nonnegative, Tonelli's theorem yields the
impropriety of the joint posterior for any nonzero prior measure on
$(\mu,\phi,\varrho)$.

For part~(b), make the change of variables $a=\mu/\phi$, $\mu=a\phi$, $d\mu\,d\phi=\phi\,da\,d\phi$. Define $B_T(a):=
\prod_{t=1}^T X_t^{a-1}\Gamma(a)^{-T}$,
$a>0$. Since $X_t>0$ for every $t$, we have $B_T(a)>0$ for every $a>0$.
The lower bound above gives
\[
L(a\phi,\varrho,\phi,\zeta\mid X_{1:T})
\geq
B_T(a)\phi^{-Ta}
\exp\left\{
-\frac{S_++\varrho S_-/\zeta}{\phi}
\right\}.
\]
Consequently,
\[
\begin{aligned}
&\int_0^\infty\int_0^\infty
L(\mu,\varrho,\phi,\zeta\mid X_{1:T})
f(\mu)\,d\mu\,d\phi
\\
&\quad\geq
\int_0^\infty\int_1^\infty
B_T(a)f(a\phi)\phi^{1-Ta}
\exp\left\{
-\frac{S_++\varrho S_-/\zeta}{\phi}
\right\}
\,d\phi\,da.
\end{aligned}
\]
Since $\varrho\in[0,1]$, $\zeta>1$, and $\phi\geq1$, $
\exp\left\{
-(S_++\varrho S_-/\zeta)/\phi
\right\}
\geq
\exp\{-S_+-S_-\}$.
Therefore
\[
\begin{aligned}
&\int_0^\infty\int_0^\infty
L(\mu,\varrho,\phi,\zeta\mid X_{1:T})
f(\mu)\,d\mu\,d\phi
\\
&\quad\geq
e^{-S_+-S_-}
\int_0^\infty\int_1^\infty
B_T(a)f(a\phi)\phi^{1-Ta}
\,d\phi\,da.
\end{aligned}
\]

Since $q<2$, choose $0<a_0<a_1<(2-q)/T$ and set $\phi_0:=\max\left\{1,M/a_0\right\}$. For $a\in[a_0,a_1]$ and $\phi\geq\phi_0$, we have
$a\phi\geq M$, and hence $f(a\phi)
\geq c(a\phi)^{-q}
=c\,a^{-q}\phi^{-q}$. Thus
\[
\begin{aligned}
&\int_0^\infty\int_0^\infty
L(\mu,\varrho,\phi,\zeta\mid X_{1:T})
f(\mu)\,d\mu\,d\phi
\\
&\quad\geq
c e^{-S_+-S_-}
\int_{a_0}^{a_1}
B_T(a)a^{-q}
\left(
\int_{\phi_0}^\infty
\phi^{1-Ta-q}\,d\phi
\right)da.
\end{aligned}
\]
For every $a\in[a_0,a_1]$,
$1-Ta-q>-1$, and therefore
\[
\int_{\phi_0}^\infty
\phi^{1-Ta-q}\,d\phi
=+\infty.
\]
Since $B_T(a)a^{-q}>0$, Tonelli's theorem implies that the last
double integral is infinite. Thus, for every fixed
$(\varrho,\zeta)\in[0,1]\times(1,\infty)$,
\[
\int_0^\infty\int_0^\infty
L(\mu,\varrho,\phi,\zeta\mid X_{1:T})
f(\mu)\,d\mu\,d\phi
=+\infty.
\]
A further application of Tonelli's theorem gives posterior
impropriety for any nonzero prior measure on $(\varrho,\zeta)$.
\end{proof}

\begin{proof}[Proof of Proposition \ref{prop:filtsmooth}]
In the following we use a discrete variable denoted by $\mathcal{BT}^{**}_i(\tilde\vartheta_i,n,y,m)$ ($i=1,2,3$), with pmf defined as 
\begin{equation}\label{def:modifiedBT**}
    g_{\mathcal{BT}^{**}_i}(z;\tilde \vartheta_i,n,y,m)=\frac{h_i(z,y,m)g_{\mathcal{BT}}(z;\lambda,n)}{\sum_{\ell=n}^{\infty}h_i(\ell,y,m)g_{\mathcal{BT}}(\ell;\lambda,n)}.
\end{equation}
with 
\[
    h_i(z,y,m)=\int_0^\infty f_i(y|x)g_{\mathcal P}(m;\beta x)
    f_{\mathcal{G}a}(x;\nu+z,c)\,dx,\qquad m=0,1,\ldots,
\]
where $f_i(y\mid x)$ $i = 1,2,3$ is the likelihood of the model $\mathcal{M}_i$ in Definition \ref{defin:statespace}. Note that the denominator is $f(y,N_{t+1}=m|N_t=n)$ and thus finite.  An expression of $h_i(z,y,m)$ for each $i$ is provided below.
\par\noindent ($\mathcal{M}_1$) For the stochastic volatility model, the marginal filtered probability is
\begin{align*} &f(X_t|Y_t,N_t)\propto f(Y_t|X_t)f(X_t|N_t)
\end{align*}
\begin{align*}
&=\frac{1}{\sqrt{2\pi X_{t}}}e^{-\frac{1}{2X_{t}}(Y_{t}-\delta-\gamma X_{t})^2}\sum_{z=N_t}^{\infty}\frac{1}{\Gamma(\nu+z)}c^{\nu+z}X_{t}^{\nu+z-1}e^{-cX_{t}}g_{\mathcal{BT}}(z;\lambda,N_{t})\\
&=\sum_{z=N_t}^{\infty}\phi(z,Y_t)X_{t}^{\nu+z-1/2-1}e^{-\frac{1}{2X_t}(Y_t-\delta)^2-\frac{1}{2}(\gamma^2+2c)X_t}g_{\mathcal{BT}}(z;\lambda,N_{t})\\
&=\sum_{z=N_t}^{\infty}h_1(z,Y_t)f_{\mathcal{G}i\mathcal{G}}(X_t;\nu+z-1/2,(Y_t-\delta)^2,\gamma^2+2c)
g_{\mathcal{BT}}(z;\lambda,N_{t})\\
&\propto\sum_{z=N_t}^{\infty}f_{\mathcal{G}i\mathcal{G}}(X_t;\nu+z-1/2,(Y_t-\delta)^2,\gamma^2+2c)
g_{\mathcal{BT}_1^{*}}(z;\tilde\vartheta_1,N_{t},Y_t),
\end{align*}
where  $h_1(z,Y_t)=2\phi(z,Y_t)K_{\psi(z)}(\sqrt{(Y_{t}-\delta)^2(\gamma^2+2c)})((Y_{t}-\delta)^2/(\gamma^2+2c))^{\psi(z)/2}$ with $\phi(z,Y_t)=\Gamma(\nu+z)^{-1}c^{\nu+z}(2\pi)^{-1/2}\exp\{\gamma(Y_{t}-\delta)\}$ and $\psi(z)=\nu+z-1/2$. The marginal smoothed probability is
\begin{align*} &f(X_t|Y_{t},N_t,N_{t+1})\propto f(X_t|Y_t,N_t)f(N_{t+1}|X_t)\\
&\propto \sum_{z=N_t}^{\infty}h_1(z,Y_t)f_{\mathcal{G}i\mathcal{G}}(X_t;\nu+z-1/2,(Y_t-\delta)^2,\gamma^2+2c)
g_{\mathcal{BT}}(z;\lambda,N_{t})\frac{1}{N_{t+1}!}e^{-\beta X_t}(\beta X_t)^{N_{t+1}}\\
&\propto \sum_{z=N_t}^{\infty}h_1(z,Y_t,N_{t+1})f_{\mathcal{G}i\mathcal{G}}(X_t;\nu+z-1/2+N_{t+1},(Y_t-\delta)^2,\gamma^2+2c+2\beta)
g_{\mathcal{BT}}(z;\lambda,N_{t})\\
&\propto \sum_{z=N_t}^{\infty}f_{\mathcal{G}i\mathcal{G}}(X_t;\nu+z-1/2+N_{t+1},(Y_t-\delta)^2,\gamma^2+2c+2\beta)\\
&\quad\cdot g_{\mathcal{BT}^{**}_1}(z;\tilde\vartheta_1,N_{t},Y_{t},N_{t+1}),
\end{align*}
where we define 
\begin{align*}
 h_1(z,y,m)&=\frac{2\phi(z,y)\beta^m}{\Gamma(m+1)}
 K_{\psi(z)+m}\left(\sqrt{(y-\delta)^2(\gamma^2+2c+2\beta)}\right)\left(\frac{(y-\delta)^2}{\gamma^2+2c+2\beta}\right)^{(\psi(z)+m)/2}.
\end{align*}

\par\noindent ($\mathcal{M}_2$) For the stochastic duration model, the marginal filtered probability is
\begin{align*} &f(X_t|Y_t,N_t)\propto f(Y_t|X_t)f(X_t|N_t)\\
&=\frac{1}{\Gamma(\kappa)}Y_{t}^{\kappa-1}(\gamma X_t)^{\kappa}e^{-\gamma X_t Y_t}\sum_{z=N_t}^{\infty}\frac{1}{\Gamma(\nu+z)}c^{\nu+z}X_{t}^{\nu+z-1}e^{-cX_{t}}g_{\mathcal{BT}}(z;\lambda,N_{t})\\
&=\sum_{z=N_t}^{\infty}\phi(z,Y_t)X_{t}^{\nu+z+\kappa-1}e^{-(\gamma Y_t+c)X_t}g_{\mathcal{BT}}(z;\lambda,N_{t})\\
&=\sum_{z=N_t}^{\infty}h_2(z,Y_t)f_{\mathcal{G}a}(X_t;\nu+z+\kappa,\gamma Y_t+c)
g_{\mathcal{BT}}(z;\lambda,N_{t})\\
&\propto\sum_{z=N_t}^{\infty}f_{\mathcal{G}a}(X_t;\nu+z+\kappa,\gamma Y_t+c)g_{\mathcal{BT}^{*}_2}(z;\tilde \vartheta_2,N_{t},Y_t),
\end{align*}
where
\begin{align*}
h_2(z,Y_t)&=\phi(z,Y_t)\Gamma(\nu+z+\kappa)(c+\gamma Y_t)^{-(\nu+z+\kappa)},\\
\phi(z,Y_t)&=\frac{c^{\nu+z}\gamma^{\kappa}Y_t^{\kappa-1}}{\Gamma(\nu+z)\Gamma(\kappa)}.
\end{align*}
The marginal smoothed probability is
\begin{align*} &f(X_t|Y_{t},N_t,N_{t+1})\propto f(X_t|Y_t,N_t)f(N_{t+1}|X_t)\\
&\propto \sum_{z=N_t}^{\infty}h_2(z,Y_t)f_{\mathcal{G}a}(X_t;\nu+z+\kappa,\gamma Y_t+c)
g_{\mathcal{BT}}(z;\lambda,N_{t})\frac{1}{N_{t+1}!}e^{-\beta X_t}(\beta X_t)^{N_{t+1}}\\
&\propto \sum_{z=N_t}^{\infty}h_2(z,Y_t,N_{t+1})f_{\mathcal{G}a}(X_t;\nu+z+\kappa+N_{t+1},\gamma Y_t+c+\beta)
g_{\mathcal{BT}}(z;\lambda,N_{t})\\
&\propto \sum_{z=N_t}^{\infty}f_{\mathcal{G}a}(X_t;\nu+z+\kappa+N_{t+1},\gamma Y_t+c+\beta)
g_{\mathcal{BT}^{**}_2}(z;\tilde \vartheta_2,N_{t},Y_{t},N_{t+1}),
\end{align*}
where we define
\[
 h_2(z,y,m)=\frac{\phi(z,y)\beta^m\Gamma(\nu+z+\kappa+m)}{\Gamma(m+1)}
 (c+\gamma y+\beta)^{-(\nu+z+\kappa+m)}.
\]

\par\noindent ($\mathcal{M}_3$) For the stochastic count model, the marginal filtered probability is
\begin{align*} &f(X_t|Y_t,N_t)\propto f(Y_t|X_t)f(X_t|N_t)\\
&=\frac{1}{\Gamma(Y_t+1)}e^{-\gamma X_t}(\gamma X_t)^{Y_t}\sum_{z=N_t}^{\infty}\frac{1}{\Gamma(\nu+z)}c^{\nu+z}X_{t}^{\nu+z-1}e^{-cX_{t}}g_{\mathcal{BT}}(z;\lambda,N_{t})\\
&=\sum_{z=N_t}^{\infty}\phi(z,Y_t)X_{t}^{\nu+z+Y_t-1}e^{-(\gamma+c)X_t}g_{\mathcal{BT}}(z;\lambda,N_{t})\\
&=\sum_{z=N_t}^{\infty}h_3(z,Y_t)f_{\mathcal{G}a}(X_t;\nu+z+Y_t,\gamma+c)
g_{\mathcal{BT}}(z;\lambda,N_{t})\\
&\propto\sum_{z=N_t}^{\infty}f_{\mathcal{G}a}(X_t;\nu+z+Y_t,\gamma+c)
g_{\mathcal{BT}^{*}_3}(z;\tilde \vartheta_3,N_{t},Y_t),
\end{align*}
where
\begin{align*}
&h_3(z,Y_t)=\phi(z,Y_t)\Gamma(\nu+z+Y_t)(c+\gamma)^{-(\nu+z+Y_t)}\\
&\phi(z,Y_t)=\Gamma(\nu+z)^{-1}c^{\nu+z} \Gamma(Y_t+1)^{-1}\gamma^{Y_{t}}.
\end{align*}
The marginal smoothed probability is
\begin{align*} &f(X_t|Y_{t},N_t,N_{t+1})\propto f(X_t|Y_t,N_t)f(N_{t+1}|X_t)\\
&\propto \sum_{z=N_t}^{\infty}h_3(z,Y_t)f_{\mathcal{G}a}(X_t;\nu+z+Y_t,\gamma +c)
g_{\mathcal{BT}}(z;\lambda,N_{t})\frac{1}{N_{t+1}!}e^{-\beta X_t}(\beta X_t)^{N_{t+1}}\\
&\propto \sum_{z=N_t}^{\infty}h_3(z,Y_t,N_{t+1})f_{\mathcal{G}a}(X_t;\nu+z+Y_t+N_{t+1},\gamma+c+\beta)
g_{\mathcal{BT}}(z;\lambda,N_{t})\\
&\propto \sum_{z=N_t}^{\infty}f_{\mathcal{G}a}(X_t;\nu+z+Y_t+N_{t+1},\gamma+c+\beta)g_{\mathcal{BT}^{**}_3}(z;\tilde\vartheta_3,N_{t},Y_{t},N_{t+1})
\end{align*}
where we define 
\[
 h_3(z,y,m)=\frac{\phi(z,y)\beta^m\Gamma(\nu+z+y+m)}{\Gamma(m+1)}
 (c+\gamma+\beta)^{-(\nu+z+y+m)}.
\]

\end{proof}

\vfill
\newpage

\renewcommand{\thesection}{C}
\renewcommand{\theequation}{C.\arabic{equation}}
\renewcommand{\thedefinition}{C.\arabic{definition}}
\renewcommand{\thefigure}{C.\arabic{figure}}
\renewcommand{\thetable}{C.\arabic{table}}
\setcounter{table}{0}
\setcounter{figure}{0}
\setcounter{equation}{0}
\setcounter{definition}{0}

\section{Further Numerical Results}\label{app:numresults}
\begin{figure}[h!]
    \centering
    \setlength{\tabcolsep}{1pt}
    \begin{tabular}{ccc}    
    \multicolumn{3}{c}{(a) Correctly specified model}\\
    \scriptsize $\mu$&\scriptsize  $\varrho$ &\scriptsize  $\zeta$\\
    \includegraphics[width=0.3\linewidth]{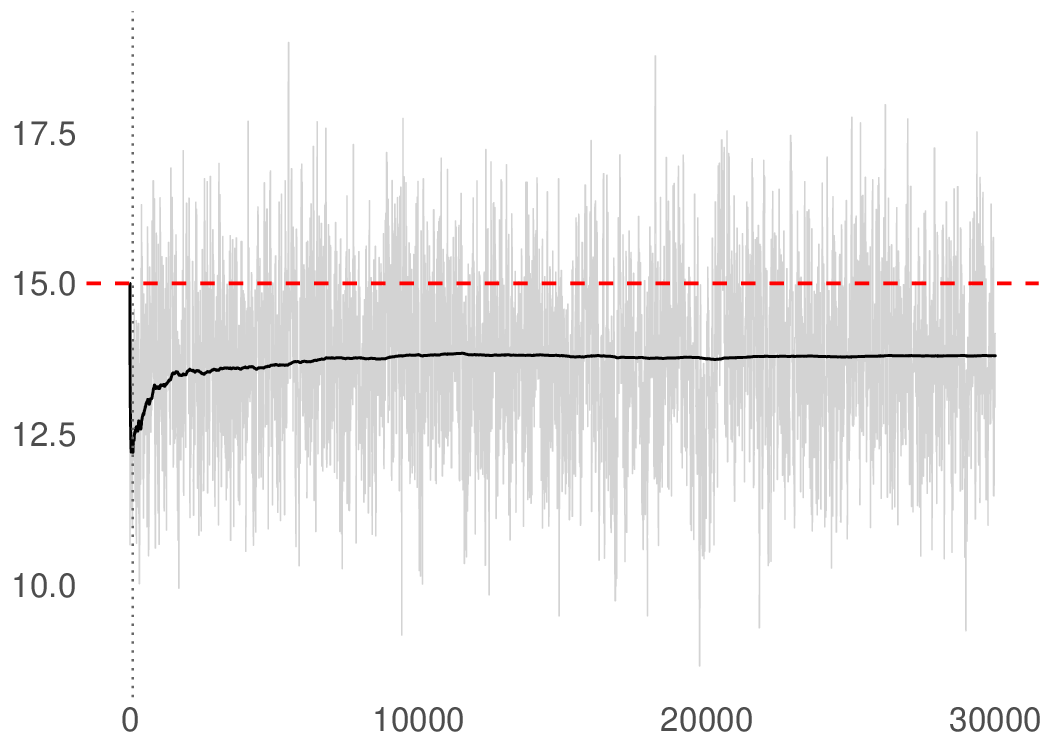}&\includegraphics[trim={0cm 0cm 0cm 0cm}, clip,width=0.3\linewidth]{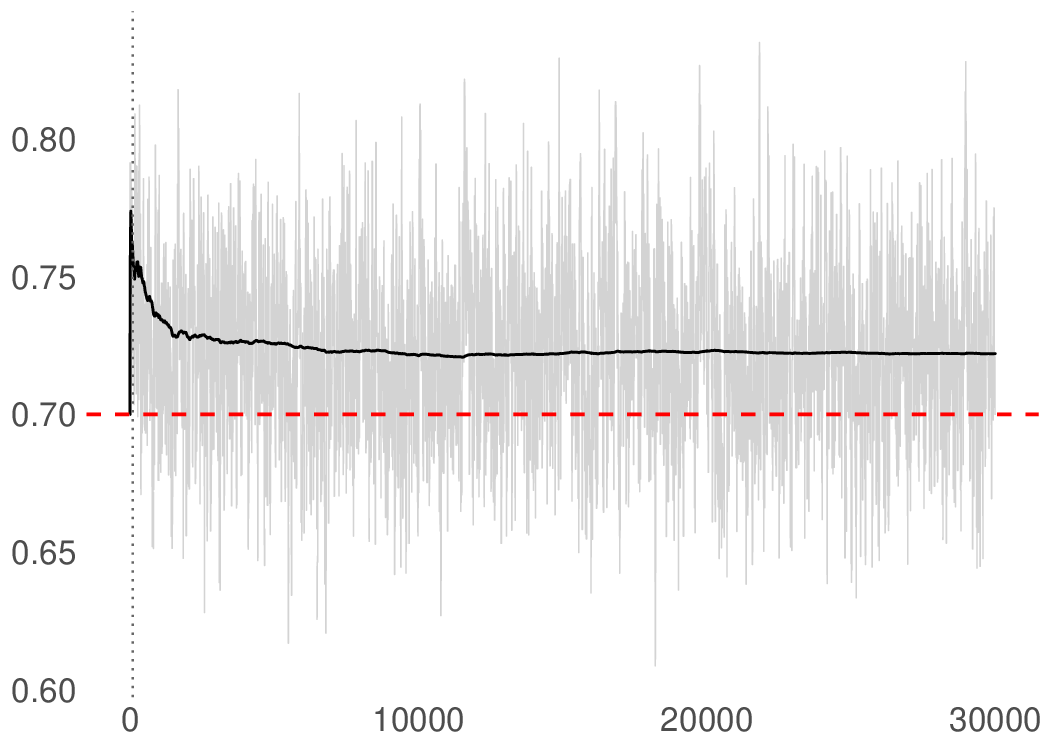}&\includegraphics[trim={0cm 0cm 0cm 0cm}, clip,width=0.3\linewidth]{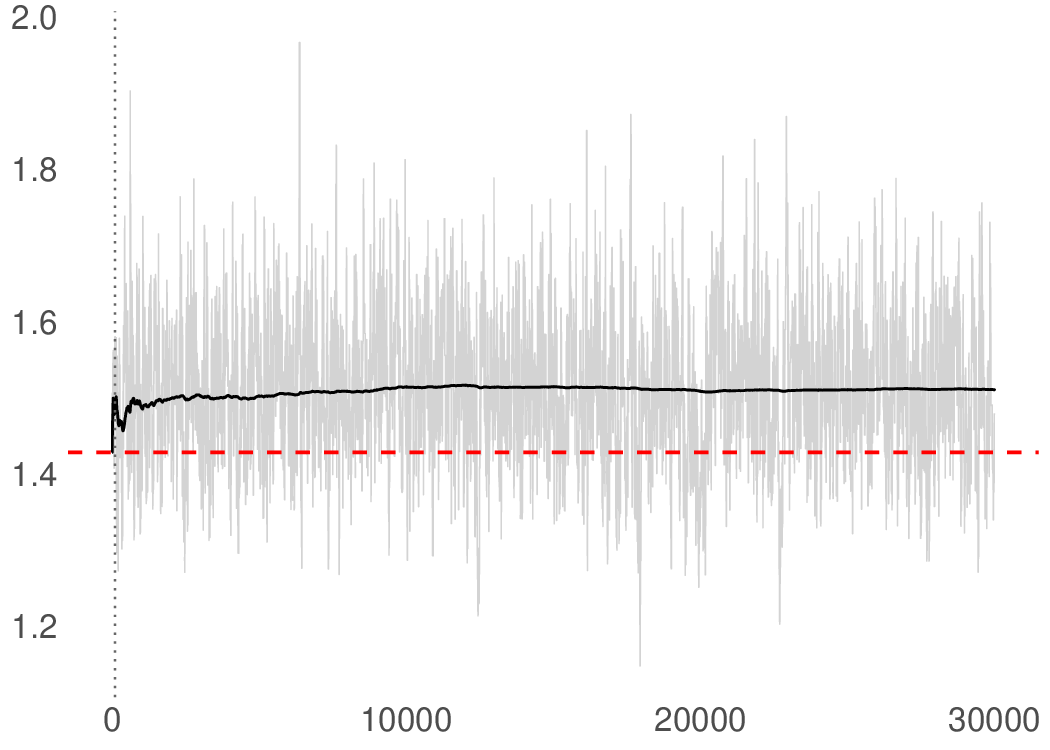}\\
    \multicolumn{3}{c}{(b) Misspecified model}\\
    \scriptsize  $\mu$ with $\lambda=0.3$&\scriptsize  $\mu$ with  $\lambda=0.6$ &\scriptsize  $\mu$ with  $\lambda=0.9$\\
    \includegraphics[width=0.3\linewidth]{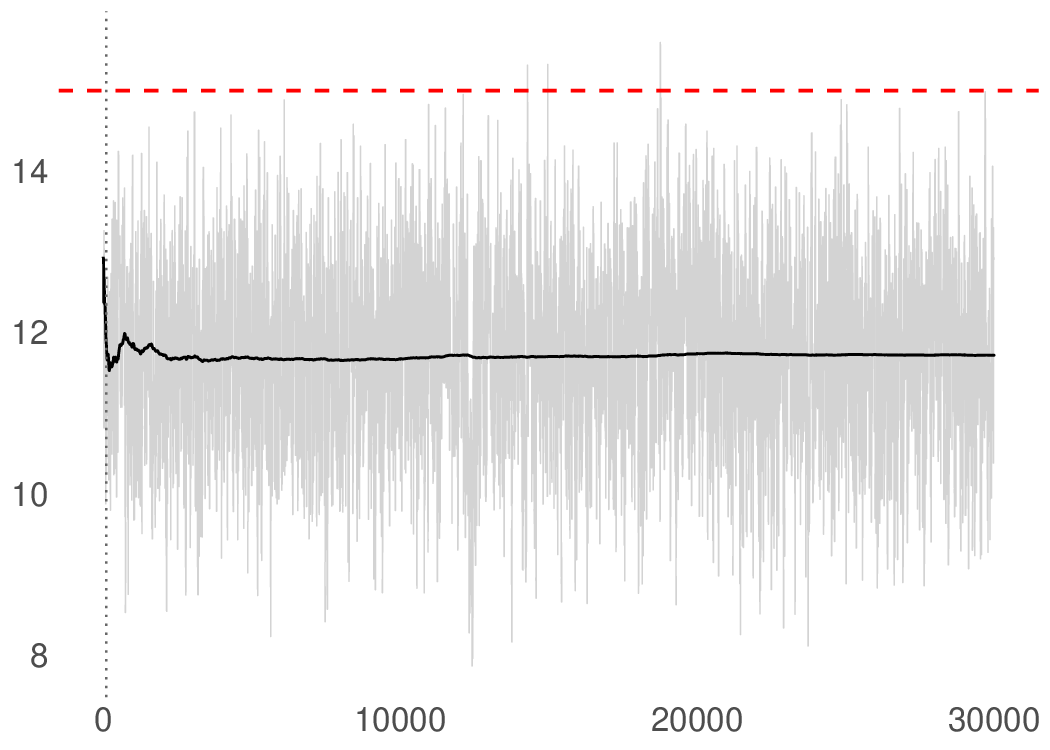}&\includegraphics[trim={0cm 0cm 0cm 0cm}, clip,width=0.3\linewidth]{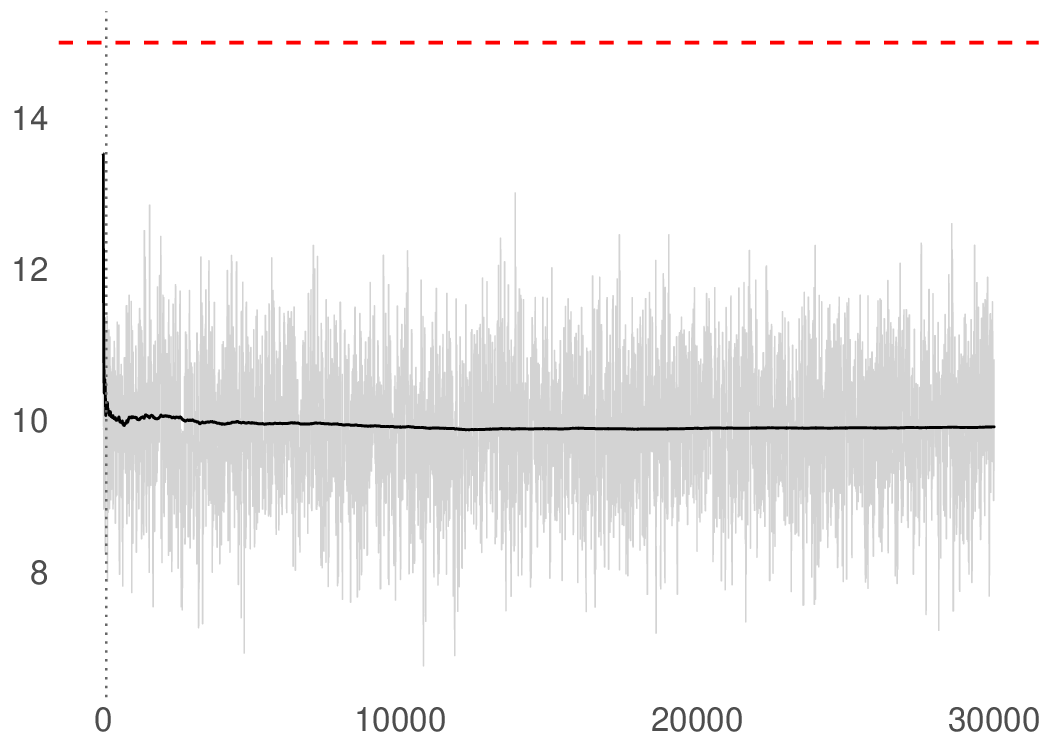}&\includegraphics[trim={0cm 0cm 0cm 0cm}, clip,width=0.3\linewidth]{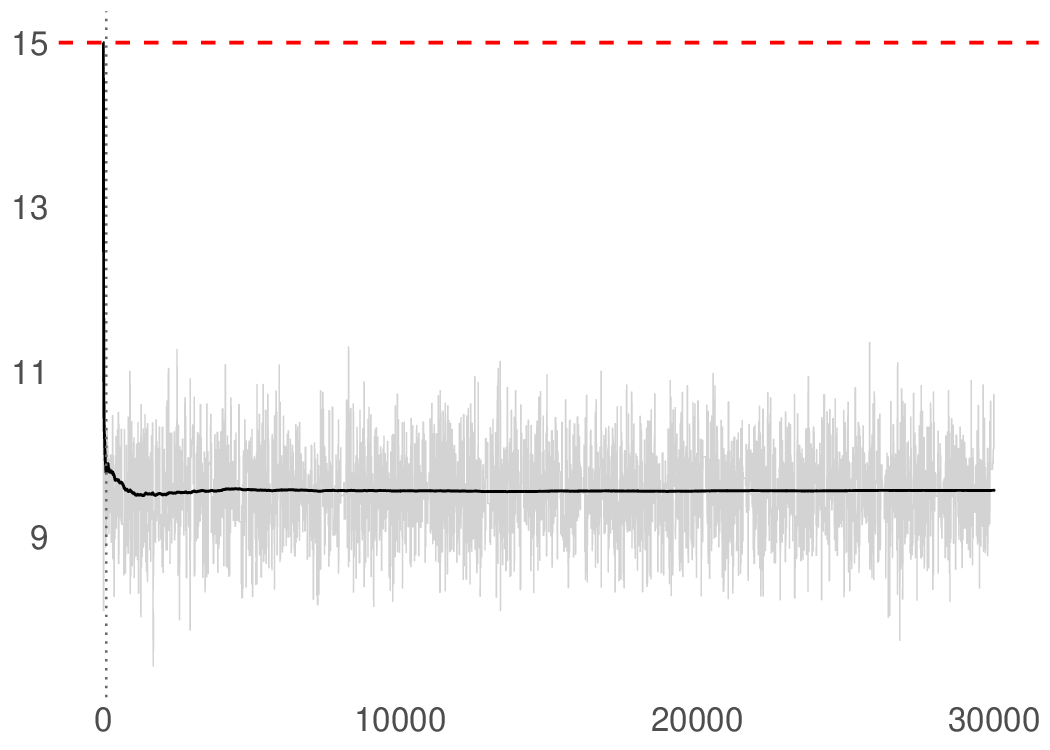}\\
        \scriptsize  $\varrho$ with $\lambda=0.3$&\scriptsize  $\varrho$ with  $\lambda=0.6$ &\scriptsize $\varrho$ with  $\lambda=0.9$\\
    \includegraphics[width=0.3\linewidth]{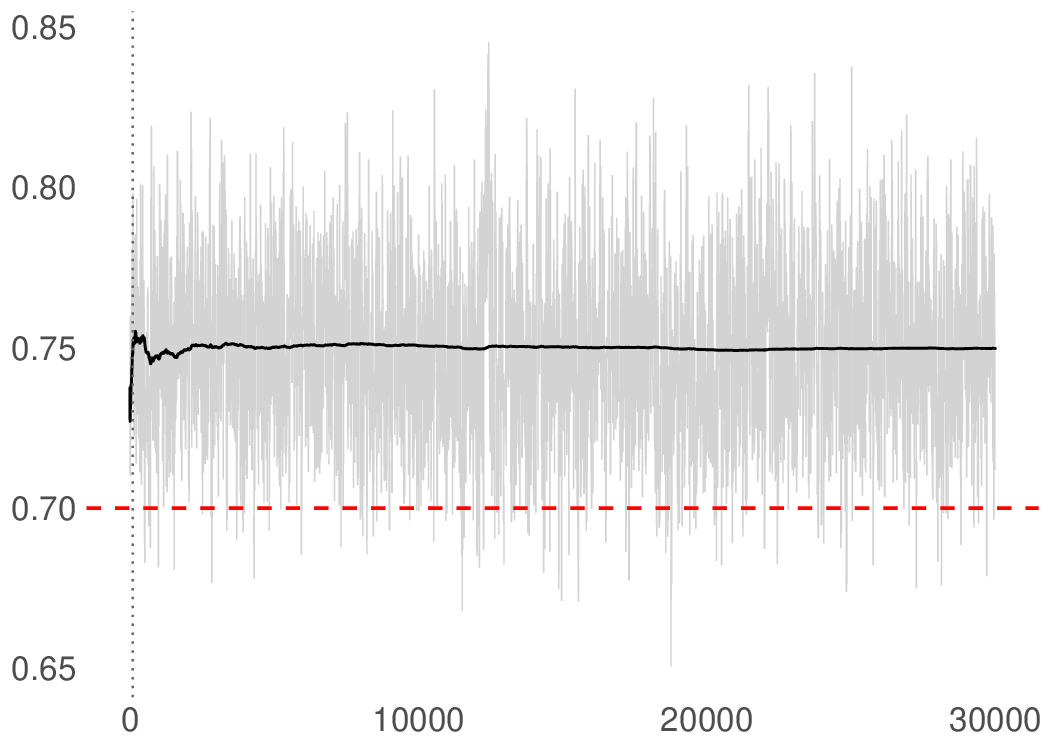}&\includegraphics[trim={0cm 0cm 0cm 0cm}, clip,width=0.3\linewidth]{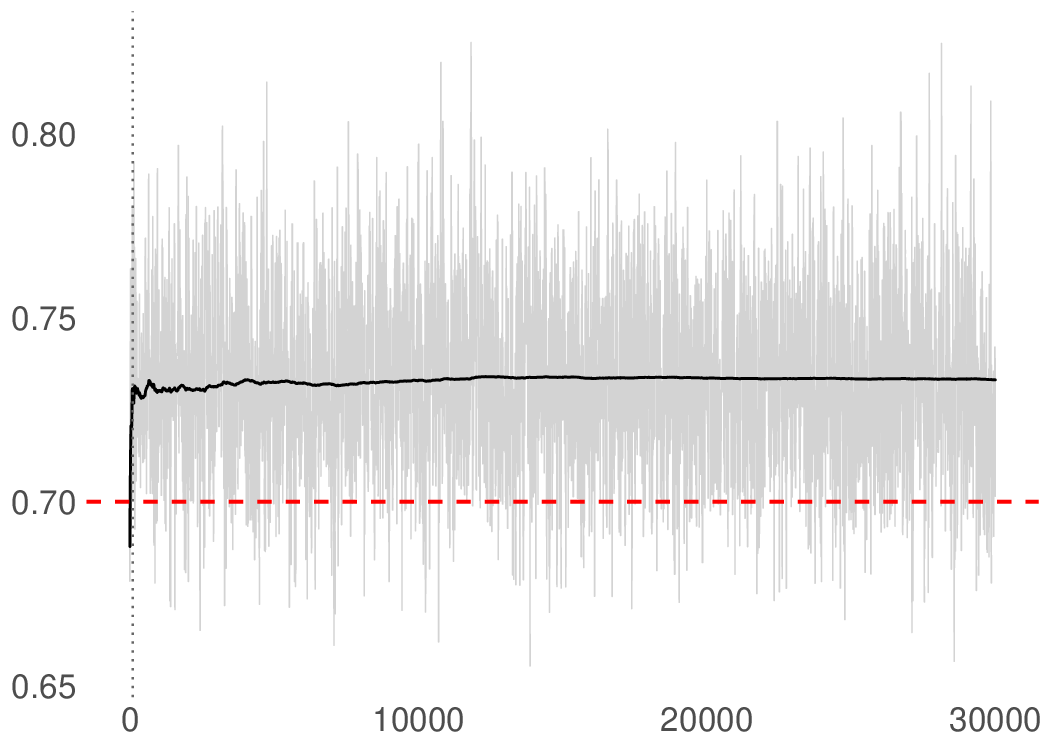}&\includegraphics[trim={0cm 0cm 0cm 0cm}, clip,width=0.3\linewidth]{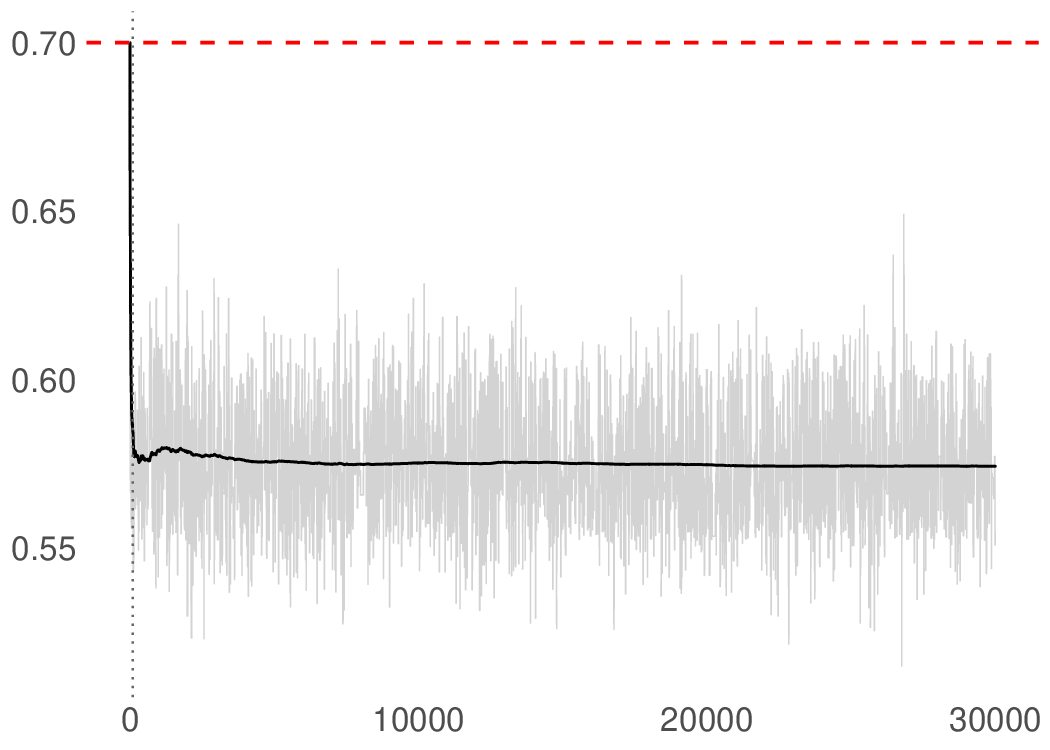}    
\end{tabular}
    \caption{Estimated GARG$(1)$ parameter in the correctly specified and mispecified case. In each panel, the MCMC draws of the parameters from their posterior distributions and the true values of the parameters (horizontal dashed lines).}
    \label{fig:GARGbiasMCMC}
\end{figure}

\clearpage

\renewcommand{\thesection}{D}
\renewcommand{\theequation}{D.\arabic{equation}}
\renewcommand{\thedefinition}{C.\arabic{definition}}
\renewcommand{\thefigure}{D.\arabic{figure}}
\renewcommand{\thetable}{D.\arabic{table}}
\setcounter{table}{0}
\setcounter{figure}{0}
\setcounter{equation}{0}
\setcounter{definition}{0}

\section{Stochastic Volatility GARG Details}
\subsection{Data-augmented of
\texorpdfstring{$\mathcal{M}_1$}{M1}}
\label{sec:latent_GARG_sampler}

We consider the case in which $X_{1:T}$ is an unobserved  process, as
in stochastic-volatility models. The observation equation is
\begin{equation*}
\label{eq:M1_observation_equation}
Y_t \mid X_t,\delta,\gamma
\sim
\mathcal{N}\left(\delta+\gamma X_t,X_t\right),
\qquad t=1,\ldots,T,
\end{equation*}
where $Y_t=\log(S_t/S_{t-1})$ denotes the log-return of the stock price
$S_t$. The GARG transition density admits the data-augmentation representation
\begin{align}
Z_t\mid X_{t-1},\beta,\lambda
&\sim
\mathcal{GP}\left(\beta X_{t-1},\lambda\right),
\label{eq:GARG_Z_augmentation}\\
X_t\mid Z_t,\nu,c
&\sim
\mathcal{G}a\left(\nu+Z_t,c\right).
\label{eq:GARG_X_augmentation}
\end{align}

Conditional on $X_0$, the augmented complete-data likelihood is
\begin{equation}
\label{eq:latent_GARG_augmented_likelihood}
\begin{split}
L_{\mathrm{aug}}
(&\delta,\gamma,\beta,\lambda,\nu,c;
 Y_{1:T},X_{1:T},Z_{1:T}\mid X_0)
\\
&=
\prod_{t=1}^{T}
f_{\mathcal N}
\left(Y_t;\delta+\gamma X_t,X_t\right)
g_{\mathcal{GP}}
\left(Z_t;\beta X_{t-1},\lambda\right)
f_{\mathcal{G}a}
\left(X_t;\nu+Z_t,c\right).
\end{split}
\end{equation}

\subsection{Reparameterization and prior choice}

To separate the persistence and conditional-mean parameters of the latent
process, we employ the reparameterization
\begin{equation}
\label{eq:GARG_reparameterization}
\varrho
=
\frac{\beta}{c(1-\lambda)},
\qquad
\mu
=
\frac{\nu}{c},
\end{equation}
whose inverse is
\begin{equation}
\label{eq:GARG_inverse_reparameterization}
\beta=\varrho c(1-\lambda),
\qquad
\nu=\mu c.
\end{equation}
Under this parameterization, the conditional mean of the latent process is
\begin{equation}
\mathbb{E}(X_t\mid X_{t-1})
=
\mu+\varrho X_{t-1}.
\end{equation}
Hence, $\varrho$ directly controls the persistence of the latent process,
whereas $\mu$ represents its conditional-mean intercept. The stationarity
restriction is imposed by requiring $0<\varrho<1$. In particular, the
stationary mean, when it exists, is $\mu/(1-\varrho)$.

Let $\psi=(\delta,\gamma,\varrho,\lambda,\mu,c)$. A flat prior is assigned to the observation-equation parameters:
\begin{equation}
\pi(\delta,\gamma)\propto 1,
\qquad
(\delta,\gamma)\in\mathbb{R}^{2}.
\end{equation}
For the transition parameters, we introduce
$\phi=\frac{1}{c}$, $\zeta-1=\frac{\lambda}{1-\lambda}$, and specify the mutually independent priors
\begin{equation}
\label{eq:independent_transition_priors}
\begin{aligned}
\mu &\sim \mathcal{G}a(a_\mu,b_\mu),
&\qquad
\varrho &\sim \mathcal{B}e(a_\varrho,b_\varrho),\\
\phi=\frac{1}{c}
&\sim \mathcal{G}a(a_\phi,b_\phi),
&\qquad
\zeta-1=\frac{\lambda}{1-\lambda}
&\sim \mathcal{G}a(a_\zeta,b_\zeta).
\end{aligned}
\end{equation}
All Gamma distributions are parameterized in terms of shape and rate, and
all prior hyperparameters are finite and strictly positive.  The ARG
specification is obtained by fixing $\lambda=0$; in that case, no prior is
assigned to $\zeta-1$ because $\lambda$ is not sampled.

Expressed in terms of $(\varrho,\lambda,\mu,c)$, the prior density is
\begin{equation}
\label{eq:GARG_transition_prior}
\begin{split}
\pi(\varrho,\lambda,\mu,c)
\propto{}&
f_{\mathcal{B}e}
\left(
\varrho;a_\varrho,b_\varrho
\right)
f_{\mathcal{G}a}
\left(
\mu;a_\mu,b_\mu
\right)
\\
&\times
f_{\mathcal{G}a}
\left(
\frac{1}{c};a_\phi,b_\phi
\right)c^{-2}
\\
&\times
f_{\mathcal{G}a}
\left(
\frac{\lambda}{1-\lambda};
a_\zeta,b_\zeta
\right)(1-\lambda)^{-2}
\\
&\times
\mathbb{I}
\left\{
0<\varrho<1,\;
0<\lambda<1,\;
\mu>0,\;
c>0
\right\}.
\end{split}
\end{equation}
The factors $c^{-2}$ and $(1-\lambda)^{-2}$ are the Jacobians associated
with the transformations $
\phi=\frac{1}{c}$, $\zeta-1=\frac{\lambda}{1-\lambda}$, respectively.

Under the Poisson-Borel-Tanner augmentation, the joint augmented posterior
is
\begin{equation}
\label{eq:latent_GARG_augmented_posterior}
\begin{split}
\pi\big(
&\psi,X_{1:T},Z_{1:T},N_{1:T}
\mid Y_{1:T},X_0
\big)
\propto
\prod_{t=1}^{T}
\bigg[
f_{\mathcal N}
\left(
Y_t;\delta+\gamma X_t,X_t
\right)
\\
&\qquad\qquad\times
f_{\mathcal P}
\left(
N_t;\beta X_{t-1}
\right)
f_{\mathcal{BT}}
\left(
Z_t;\lambda,N_t
\right)
f_{\mathcal{G}a}
\left(
X_t;\nu+Z_t,c
\right)
\bigg]
\\
&\qquad\times
\pi(\varrho,\lambda,\mu,c),
\end{split}
\end{equation}
where, at every evaluation of the augmented posterior, the natural
parameters are recovered through
$\beta=\varrho c(1-\lambda)$ and $\nu=\mu c$.

For the ARG model, $\lambda=0$ is held fixed, the Borel-Tanner component
degenerates at $Z_t=N_t$, and the prior factor involving $\lambda/(1-\lambda)$ and its Jacobian are omitted.

\subsection{MCMC updates}

Each MCMC iteration consists of five steps: sampling the auxiliary counts
$Z_{1:T}$, sampling the Poisson counts $N_{1:T}$, updating the
latent states $X_{1:T}$ by exact Gibbs sampling, drawing $(\delta,\gamma)$
by Gibbs sampling, and updating the transition parameters $(\varrho,\lambda,\mu,c)$ by componentwise Metropolis-Hastings steps.

\subsubsection{Update of \texorpdfstring{$Z_{1:T}$}{Z1:T}}

Conditional on $X_{t-1}$, $X_t$, and the transition parameters, the full
conditional distribution of $Z_t$ is
\begin{equation*}
\label{eq:Z_full_conditional}
\Pr(Z_t=z\mid X_{t-1},X_t,\beta,\lambda,\nu,c)
\propto
w_t(z),
\qquad z=0,1,\ldots,
\end{equation*}
where
$w_t(z) = g_{\mathcal{GP}}
\left(z;\beta X_{t-1},\lambda\right)
f_{\mathcal{G}a}
\left(X_t;\nu+z,c\right)$.

The observation density does not enter this conditional distribution once
$X_t$ is given.

The unnormalized weights are evaluated recursively using
\begin{equation*}
\label{eq:conditional_weight_ratio}
\begin{split}
\log\frac{w_t(z+1)}{w_t(z)}
={}&
\log c+\log X_t-\log(\nu+z)-\lambda-\log(z+1)
\\
&+
\log\left(\beta X_{t-1}+\lambda z\right)
+
z\log\left(
1+\frac{\lambda}{\beta X_{t-1}+\lambda z}
\right).
\end{split}
\end{equation*}

The algorithm first locates the rightmost conditional mode by identifying the
final crossing at which$\log\{w_t(z+1)/w_t(z)\}$
changes from positive to non-positive. Starting from the mode, the weights are
then constructed recursively to the left down to $z=0$ and to the right until
a geometric upper bound for the omitted right tail is sufficiently small.

More precisely, if
\[
r_{t,K}=\frac{w_t(K+1)}{w_t(K)}<1,
\]
the omitted unnormalized right tail is bounded by
\begin{equation*}
\label{eq:conditional_tail_bound}
\sum_{z=K+1}^{\infty}w_t(z)
\leq
w_t(K)\frac{r_{t,K}}{1-r_{t,K}}.
\end{equation*}
Expansion continues until the corresponding bound is no larger than
$\alpha_{\mathrm{tr}}/2$, after scaling the weights relative to their mode.
Since the normalized mass is at least the relative mass at the mode, this
also controls the omitted normalized probability. A minimum number of
candidate states is inspected, and a finite upper limit $K_{\max}$ is used as
a numerical safeguard.

Finally, $Z_t$ is drawn from the normalized weights over the adaptively
selected finite support. Conditional on $X_{0:T}$ and the parameters, the
variables $Z_1,\ldots,Z_T$ are mutually independent and are therefore updated
one at a time from \eqref{eq:Z_full_conditional}.

\subsubsection{Update of \texorpdfstring{$N_{1:T}$}{N1:T}}

Using the Poisson-Borel-Tanner representation of the generalized Poisson
distribution,
\[
N_t\mid X_{t-1}\sim\mathcal P(\beta X_{t-1}),
\qquad
Z_t\mid N_t\sim\mathcal{BT}(\lambda,N_t).
\]
Conditional on $Z_t$ and $X_{t-1}$, the distribution of $N_t$ is available
in closed form. In particular, when $Z_t>0$,
\begin{equation}
N_t\mid Z_t,X_{t-1},\beta,\lambda
\overset{d}{=}
1+\operatorname{Bin}\left(
Z_t-1,
\frac{\beta X_{t-1}}
     {\beta X_{t-1}+\lambda Z_t}
\right).
\label{eq:N_full_conditional}
\end{equation}
When $Z_t=0$, one has $N_t=0$. For the ARG specification, for which
$\lambda=0$, the conditional distribution degenerates at $N_t=Z_t$.
Conditional on $Z_{1:T}$, $X_{0:T-1}$, and the transition parameters, the
variables $N_1,\ldots,N_T$ are mutually independent.

\subsubsection{Update of \texorpdfstring{$X_{1:T}$}{X1:T}}

Conditional on the augmented variables $Z_{1:T}$ and $N_{1:T}$, the latent
states have generalized inverse Gaussian full conditional distributions. For $t<T$, combining the observation density, the Gamma density associated
with the current transition, and the Poisson density associated with the
subsequent transition gives
\begin{equation}
\begin{split}
X_t\mid Z_{1:T},N_{1:T},X_{-t},Y_{1:T},\boldsymbol\theta
\sim
\mathcal{G}i\mathcal{G}\bigg(
&\nu+Z_t+N_{t+1}-\frac{1}{2},(Y_t-\delta)^2,\,
\gamma^2+2c+2\beta
\bigg).
\end{split}
\label{eq:X_GIG_full_conditional}
\end{equation}

At the final time point, there is no contribution from a subsequent
transition, and hence
\begin{equation}
X_T\mid Z_{1:T},N_{1:T},X_{-T},Y_{1:T},\boldsymbol\theta
\sim
\mathcal{G}i\mathcal{G}\left(
\nu+Z_T-\frac{1}{2},
(Y_T-\delta)^2,
\gamma^2+2c
\right).
\label{eq:X_GIG_full_conditional_final}
\end{equation}

Consequently, all latent states are updated by exact Gibbs sampling. These
full conditional distributions follow from Proposition~\ref{prop:filtsmooth}
after introducing the Poisson--Borel--Tanner augmentation.

\subsubsection{Update of \texorpdfstring{$(\delta,\gamma)$}{(delta,gamma)}}

Conditional on $X_{1:T}$, the observation equation is a heteroscedastic
Gaussian regression. Define
\[
\xi=
\begin{pmatrix}
\delta\\
\gamma
\end{pmatrix},
\qquad
\mathbf D=
\begin{pmatrix}
1 & X_1\\
\vdots & \vdots\\
1 & X_T
\end{pmatrix},
\qquad
\mathbf W=
\operatorname{diag}
\left(X_1^{-1},\ldots,X_T^{-1}\right).
\]
Under the flat prior on $(\delta,\gamma)$, $\xi\mid X_{1:T},Y_{1:T}
\sim
\mathcal N_2(\mathbf m_\xi,\mathbf V_\xi)$, where $\mathbf V_\xi
=
(\mathbf D^\prime\mathbf W\mathbf D)^{-1}$,
$\mathbf m_\xi
=
\mathbf V_\xi\mathbf D^\prime\mathbf W\mathbf Y$. Hence, $\delta$ and $\gamma$ are updated jointly by an exact Gibbs step.

\subsubsection{Updates of the transition parameters}

Conditional on $X_{0:T}$, $Z_{1:T}$, and $N_{1:T}$, the fully augmented
transition log-likelihood is
\begin{equation}
\label{eq:augmented_transition_loglik}
\begin{split}
\ell_{\mathrm{tr}}(\varrho,\lambda,\mu,c)
=
\sum_{t=1}^{T}\bigg(
&\log f_{\mathcal P}
\left(
N_t;\beta X_{t-1}
\right)
+
\log f_{\mathcal{BT}}
\left(
Z_t;\lambda,N_t
\right)
\\
&+
\log f_{\mathcal{G}a}
\left(
X_t;\nu+Z_t,c
\right)
\bigg),
\end{split}
\end{equation}
where $\beta=\varrho c(1-\lambda)$ and $\nu=\mu c$, $f_{\mathcal P}(\cdot;\theta)$ denotes the Poisson probability mass
function with mean $\theta$, and
$f_{\mathcal{BT}}(\cdot;\lambda,n)$ denotes the Borel--Tanner probability
mass function with parameter $\lambda$ and $n$ ancestors. The  log-prior contribution is
\begin{equation}
\label{eq:transition_logprior_repar}
\begin{split}
\ell_{\mathrm{pr}}(\varrho,\lambda,\mu,c)
={}&
\log f_{\mathcal{B}e}
\left(
\varrho;a_\varrho,b_\varrho
\right)
+
\log f_{\mathcal{G}a}
\left(
\mu;a_\mu,b_\mu
\right)
\\
&+
\log f_{\mathcal{G}a}
\left(
\frac{1}{c};a_\phi,b_\phi
\right)
-2\log c
\\
&+
\log f_{\mathcal{G}a}
\left(
\frac{\lambda}{1-\lambda};
a_\zeta,b_\zeta
\right)
-2\log(1-\lambda).
\end{split}
\end{equation}
The terms $-2\log c$ and $-2\log(1-\lambda)$ are the logarithms of the
Jacobians associated, respectively, with the transformations
$\phi=1/c$ and $\zeta-1=\lambda/(1-\lambda)$.

Define the augmented transition log-posterior kernel as
\begin{equation}
\label{eq:transition_logposterior}
\ell_{\mathrm{post}}(\varrho,\lambda,\mu,c)
=
\ell_{\mathrm{tr}}(\varrho,\lambda,\mu,c)
+
\ell_{\mathrm{pr}}(\varrho,\lambda,\mu,c).
\end{equation}
The transition parameters are updated sequentially using componentwise
Metropolis-Hastings steps.

For $\varrho$, a Gaussian random walk is applied on the logit scale:
\begin{equation}
\operatorname{logit}(\varrho^\star)
=
\operatorname{logit}(\varrho)
+s_\varrho\varepsilon_\varrho,
\qquad
\varepsilon_\varrho\sim\mathcal N(0,1).
\end{equation}
The corresponding log acceptance ratio is
\begin{equation}
\label{eq:rho_MH_acceptance}
\begin{split}
\log A_\varrho
={}&
\ell_{\mathrm{post}}
\left(
\varrho^\star,\lambda,\mu,c
\right)
-
\ell_{\mathrm{post}}
\left(
\varrho,\lambda,\mu,c
\right)
+
\log\left\{
\varrho^\star(1-\varrho^\star)
\right\}
-
\log\left\{
\varrho(1-\varrho)
\right\}.
\end{split}
\end{equation}
The last two terms account for the proposal-density asymmetry induced by the
inverse-logit transformation.

For the GARG parameter $\lambda$, the proposal is similarly defined by
\begin{equation}
\operatorname{logit}(\lambda^\star)
=
\operatorname{logit}(\lambda)
+s_\lambda\varepsilon_\lambda,
\qquad
\varepsilon_\lambda\sim\mathcal N(0,1),
\end{equation}
with log acceptance ratio
\begin{equation}
\label{eq:lambda_MH_acceptance}
\begin{split}
\log A_\lambda
={}&
\ell_{\mathrm{post}}
\left(
\varrho,\lambda^\star,\mu,c
\right)
-
\ell_{\mathrm{post}}
\left(
\varrho,\lambda,\mu,c
\right)
+
\log\left\{
\lambda^\star(1-\lambda^\star)
\right\}
-
\log\left\{
\lambda(1-\lambda)
\right\}.
\end{split}
\end{equation}
When $\lambda$ is sampled, both its current and proposed values lie strictly
inside $(0,1)$. The ARG model is obtained as the special case $\lambda=0$.
In this case, $\lambda$ is held fixed, its Metropolis--Hastings update is
omitted, and neither the prior on $\zeta-1$ nor the corresponding
transformation Jacobian is included in
$\ell_{\mathrm{pr}}(\varrho,\lambda,\mu,c)$.

The parameter $\mu$ is updated using a Gaussian random walk on the logarithmic
scale:
\begin{equation}
\log\mu^\star
=
\log\mu+s_\mu\varepsilon_\mu,
\qquad
\varepsilon_\mu\sim\mathcal N(0,1).
\end{equation}
Its log acceptance ratio is
\begin{equation}
\label{eq:mu_MH_acceptance}
\begin{split}
\log A_\mu
={}&
\ell_{\mathrm{post}}
\left(
\varrho,\lambda,\mu^\star,c
\right)
-
\ell_{\mathrm{post}}
\left(
\varrho,\lambda,\mu,c
\right)
+
\log\mu^\star-\log\mu.
\end{split}
\end{equation}

Finally, $c$ is updated using
\begin{equation}
\log c^\star
=
\log c+s_c\varepsilon_c,
\qquad
\varepsilon_c\sim\mathcal N(0,1).
\end{equation}
The corresponding log acceptance ratio is
\begin{equation}
\label{eq:c_MH_acceptance}
\begin{split}
\log A_c
={}&
\ell_{\mathrm{post}}
\left(
\varrho,\lambda,\mu,c^\star
\right)
-
\ell_{\mathrm{post}}
\left(
\varrho,\lambda,\mu,c
\right)
+
\log c^\star-\log c.
\end{split}
\end{equation}
The prior on $\phi=1/c$ and the Jacobian of the transformation from $\phi$ to
$c$ are already included in $\ell_{\mathrm{post}}$. The final logarithmic
difference in \eqref{eq:c_MH_acceptance} accounts only for the asymmetry of
the log--normal proposal.

Each proposed value is accepted with probability
$\min\left\{1,\exp(\log A_\theta)\right\}$, $\theta\in\{\varrho,\lambda,\mu,c\}$. After each parameter update, recompute the parameters entering the augmented transition distributions using $\beta=\varrho c(1-\lambda)$ and $\nu=\mu c$.

\renewcommand{\thesection}{E}
\renewcommand{\theequation}{E.\arabic{equation}}
\renewcommand{\thedefinition}{E.\arabic{definition}}
\renewcommand{\thefigure}{E.\arabic{figure}}
\renewcommand{\thetable}{E.\arabic{table}}
\setcounter{table}{0}
\setcounter{figure}{0}
\setcounter{equation}{0}
\setcounter{definition}{0}

\clearpage

\section{Realized Volatility Truncation Diagnostics}

\begin{table}[!htbp]
\centering
\resizebox{\textwidth}{!}{
\begin{tabular}{llrrrrrrrr}
  \hline
Stock & Model & $\mathbb{E}[\bar K]$ & $K^{\max}$ & $B_{\mathrm{GP}}^{\max}$ & $\mathbb{E}[\Delta_{\max}]$ & $\Delta^{\max}$ & $\mathbb{E}[s_{\epsilon}]$ & $\mathbb{E}[\bar d]$ & $d^{\max}$ \\ 
  \hline
AAPL & $\mathrm{GARG}(1)$ & 1,164.7 & 3,562 & $10.00\times 10^{-9}$ & $4.36\times 10^{-14}$ & $3.54\times 10^{-11}$ & 1.000 & $8.98\times 10^{-18}$ & $8.55\times 10^{-12}$ \\ 
  AAPL & $\mathrm{ARG}(1)$ & 18.1 & 128 & $10.00\times 10^{-9}$ & $5.20\times 10^{-2}$ & $1.30\times 10^{-1}$ & 0.993 & $2.90\times 10^{-5}$ & $5.68\times 10^{-2}$ \\ 
  GOOGL & $\mathrm{GARG}(1)$ & 628.5 & 1,748 & $10.00\times 10^{-9}$ & $7.66\times 10^{-2}$ & $3.33\times 10^{0}$ & 0.999 & $3.58\times 10^{-6}$ & $9.23\times 10^{-2}$ \\ 
  GOOGL & $\mathrm{ARG}(1)$ & 14.4 & 118 & $10.00\times 10^{-9}$ & $4.97\times 10^{-2}$ & $1.46\times 10^{-1}$ & 0.995 & $5.50\times 10^{-5}$ & $1.27\times 10^{-1}$ \\ 
   \hline
\multicolumn{10}{p{\textwidth}}{\footnotesize \textit{Notes:} $\alpha_{\mathrm{tr}}=10^{-8}$ and $\epsilon=10^{-6}$. For each retained posterior draw, $\bar K$ denotes the truncation level averaged over transitions, $\Delta_{\max}=\max_t\Delta_t$, $s_{\epsilon}$ is the fraction of transitions satisfying $\Delta_t\leq\epsilon$, and $\bar d$ is the average normalised contribution of the final retained mixture component. The operator $\mathbb{E}$ denotes averaging over the retained posterior draws.} \\
 \hline
\end{tabular}}
\caption{Diagnostics for the adaptive truncation of the Generalized-Poisson mixture.} 
\label{tab:GARG_truncation_diagnostics}
\end{table}

\section{Further Empirical Results}
\subsection{Forecasting Performance Metrics}
Let $\widehat{y}_t$ denote the one-step-ahead forecast made at $t-1$ for the variable $y_t$ available at time $t$.  We use the following metrics to evaluate in-sample and out-of-sample point--forecast performances, Mean Absolute Error (MAE), Quasi-Likelihood Loss (QLIKE), and density--forecast performances, Continuous Ranked Probability Score(CRPS), and $\mathrm{Coverage}_{95\%}$, that are defined as follows.
\begin{itemize}
\item The MAE measures the average absolute difference between the observed and predicted values:
    $$\mathrm{MAE}= \frac{1}{T}\sum_{t=1}^{T}\left|y_t-\widehat{y}_t\right|.$$ 
\item The QLIKE is used to assess volatility forecasts and is relatively robust to noise in realised volatility measures (see \citealp{patton2011volatility}):
$$\mathrm{QLIKE}= \frac{1}{T}\sum_{t=1}^{T} \left(\log \widehat{y}_t+\frac{y_t}{\widehat{y}_t}\right).$$  
\item The CRPS evaluates the entire predictive distribution, accounting  for calibration and sharpness
   (see \citealp{gneiting2007strictly}):
    $$\mathrm{CRPS}(F_t,y_t)
    = \int_{-\infty}^{\infty}
    \left[
    F_t(z)-\mathbb{I}\{y_t\leq z\}
    \right]^2\,dz,$$
    with the average score given by
   $\overline{\mathrm{CRPS}} = \frac{1}{T}\sum_{t=1}^{T}\mathrm{CRPS}(F_t,y_t)$. 
\item The Coverage close to $0.95$ indicates appropriately calibrated predictive uncertainty (see \citealp{gneiting2007probabilistic}):
    $$\mathrm{Coverage}_{95\%} =
    \frac{1}{T}\sum_{t=1}^{T}
    \mathbb{I}\!\left\{
    L_{t,0.025}\leq y_t\leq U_{t,0.975}
    \right\},$$
    where $L_{t,0.025}$ and $U_{t,0.975}$ are the lower and upper quantiles of the
    95\% predictive interval. 
\end{itemize}

\begin{figure*}[p]
    \centering
    \setlength{\tabcolsep}{0pt}
    \renewcommand{\arraystretch}{1.0}

    \begin{tabular}{c}

        \textbf{MAE: In-sample and Out-of-sample}
        \\[-1mm]
        \includegraphics[
            width=0.95\textwidth,
            height=0.34\textheight,
            keepaspectratio
        ]{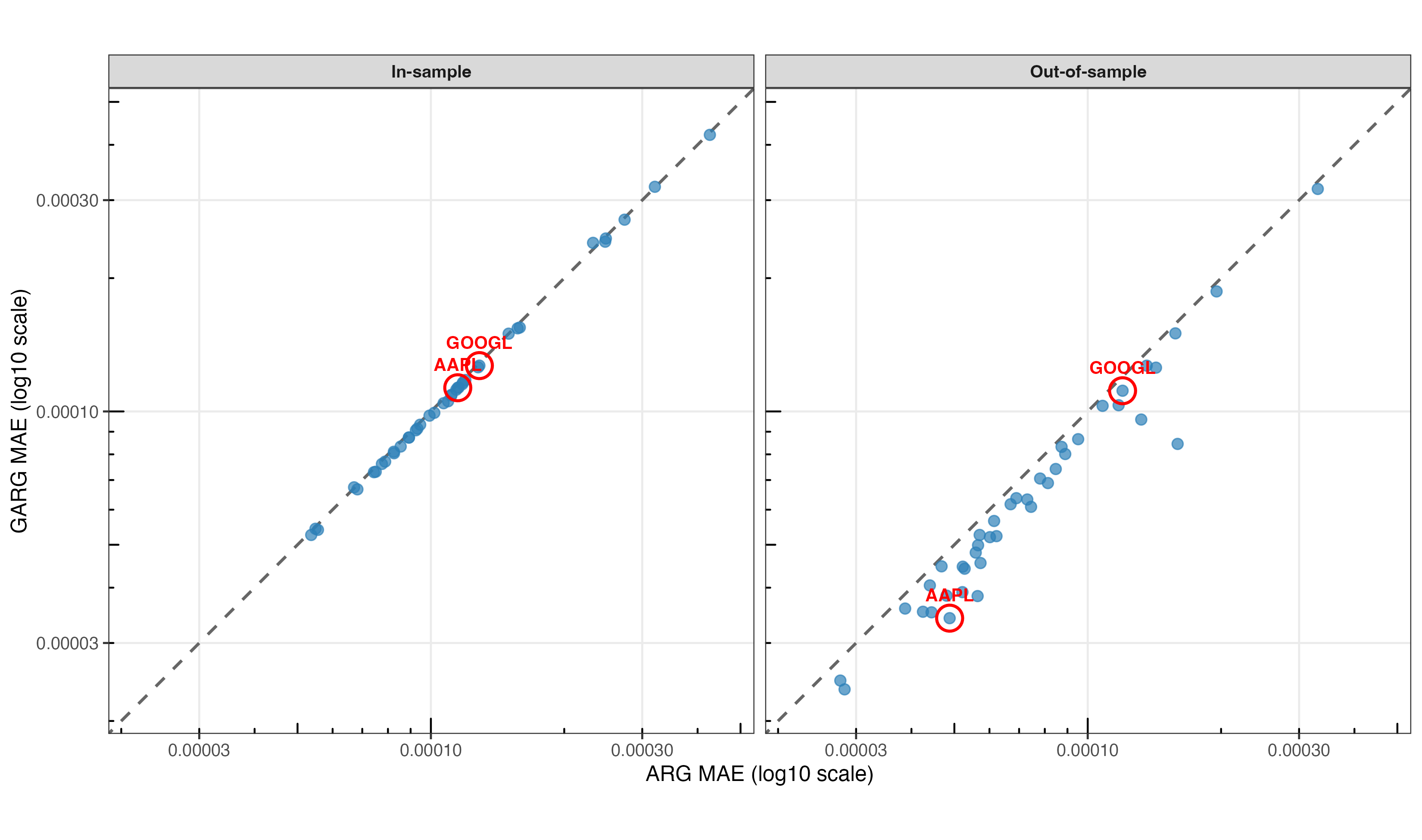}
        \\[3mm]

        \textbf{QLIKE: In-sample and Out-of-sample}
        \\[-1mm]
        \includegraphics[
            width=0.95\textwidth,
            height=0.34\textheight,
            keepaspectratio
        ]{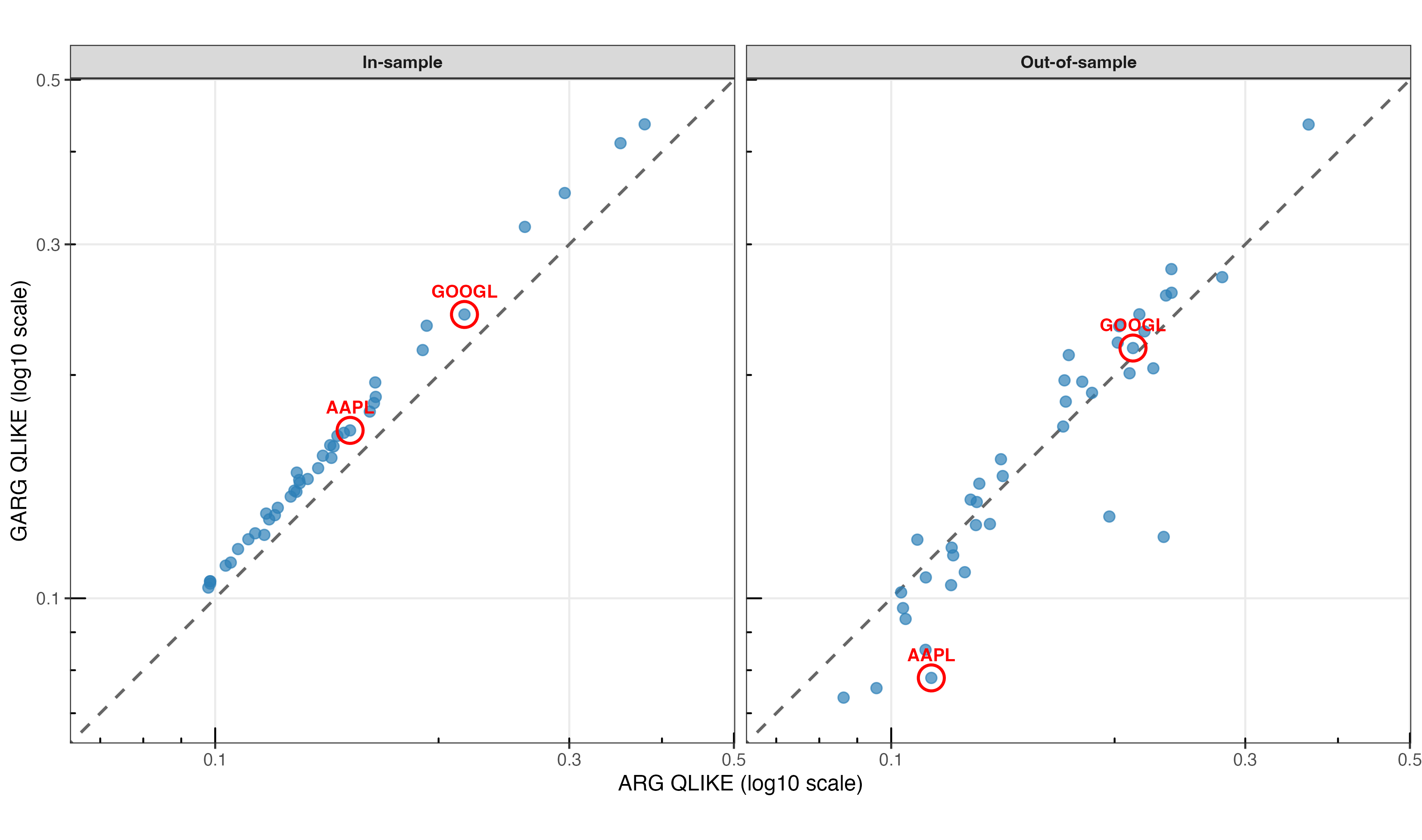}

    \end{tabular}

    \caption{
        Comparison of realized ARG and GARG point-forecast performance.
        ARG values are shown on the horizontal axis and GARG values on the
        vertical axis. Both axes use logarithmic scales. For MAE and QLIKE,
        points below the dashed 45-degree line favor GARG, while points above
        the line favor ARG.
    }
    \label{fig:realized-arg-garg-point}
\end{figure*}

\begin{figure*}[p]
    \centering
    \setlength{\tabcolsep}{0pt}
    \renewcommand{\arraystretch}{1.0}

    \begin{tabular}{c}

        \textbf{CRPS: In-sample and Out-of-sample}
        \\[-1mm]
        \includegraphics[
            width=0.95\textwidth,
            height=0.34\textheight,
            keepaspectratio
        ]{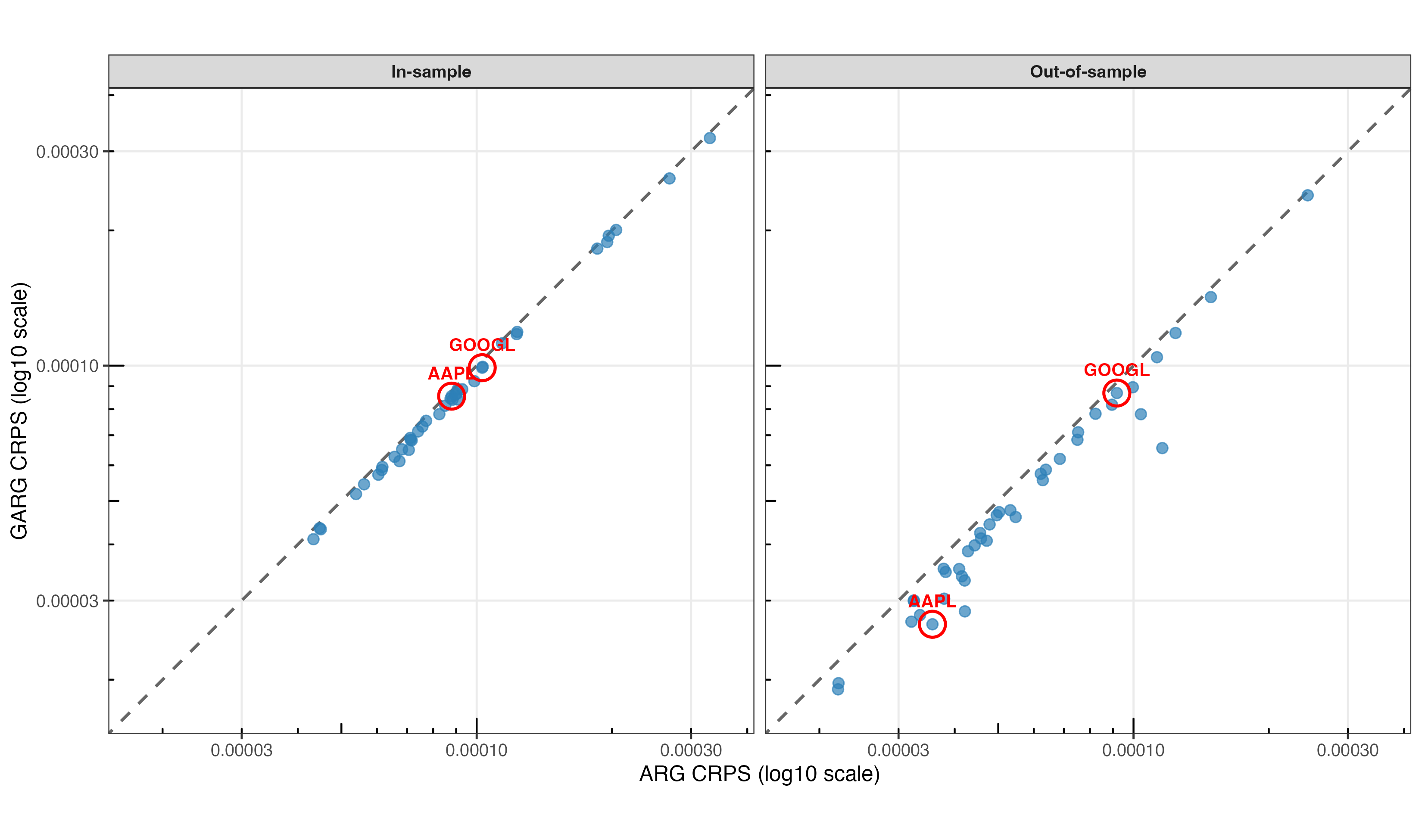}
        \\[3mm]

        \textbf{95\% Coverage: In-sample and Out-of-sample}
        \\[-0.5mm]
        \includegraphics[
            width=0.95\textwidth,
            height=0.34\textheight,
            keepaspectratio
        ]{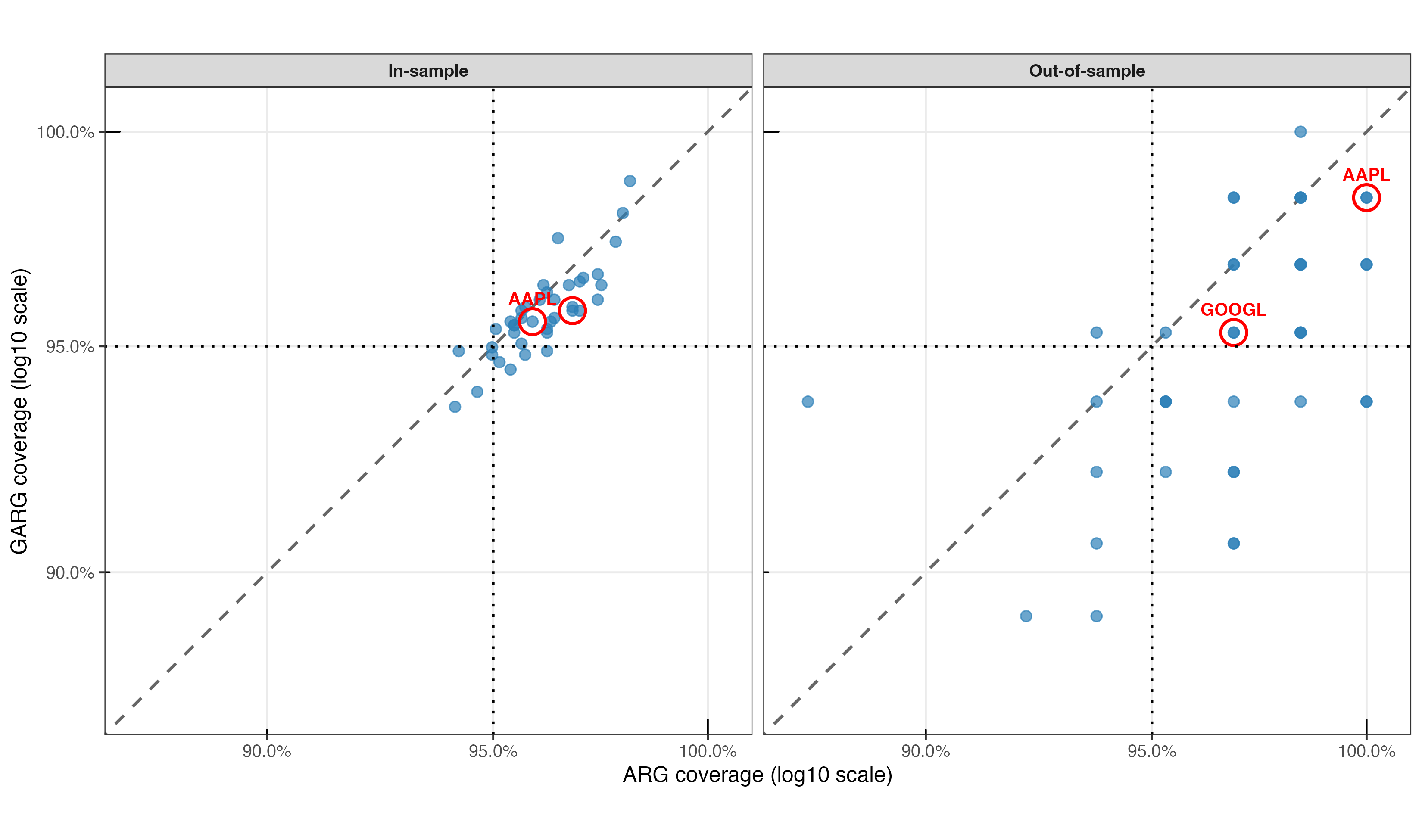}

    \end{tabular}

    \caption{
        Comparison of realized ARG and GARG distributional-forecast
        performance. ARG values are shown on the horizontal axis and GARG
        values on the vertical axis. Both axes use logarithmic scales. For
        CRPS, points below the dashed 45-degree line favor GARG. For coverage,
        performance is determined by proximity to the nominal 95\% level.
    }
    \label{fig:realized-arg-garg-distributional}
\end{figure*}

\begin{figure*}[p]
    \centering
    \setlength{\tabcolsep}{0pt}
    \renewcommand{\arraystretch}{1.0}

    \begin{tabular}{c}

        \textbf{MAE: In-sample and Out-of-sample}
        \\[-0.5mm]
        \includegraphics[
            width=0.95\textwidth,
            height=0.34\textheight,
            keepaspectratio
        ]{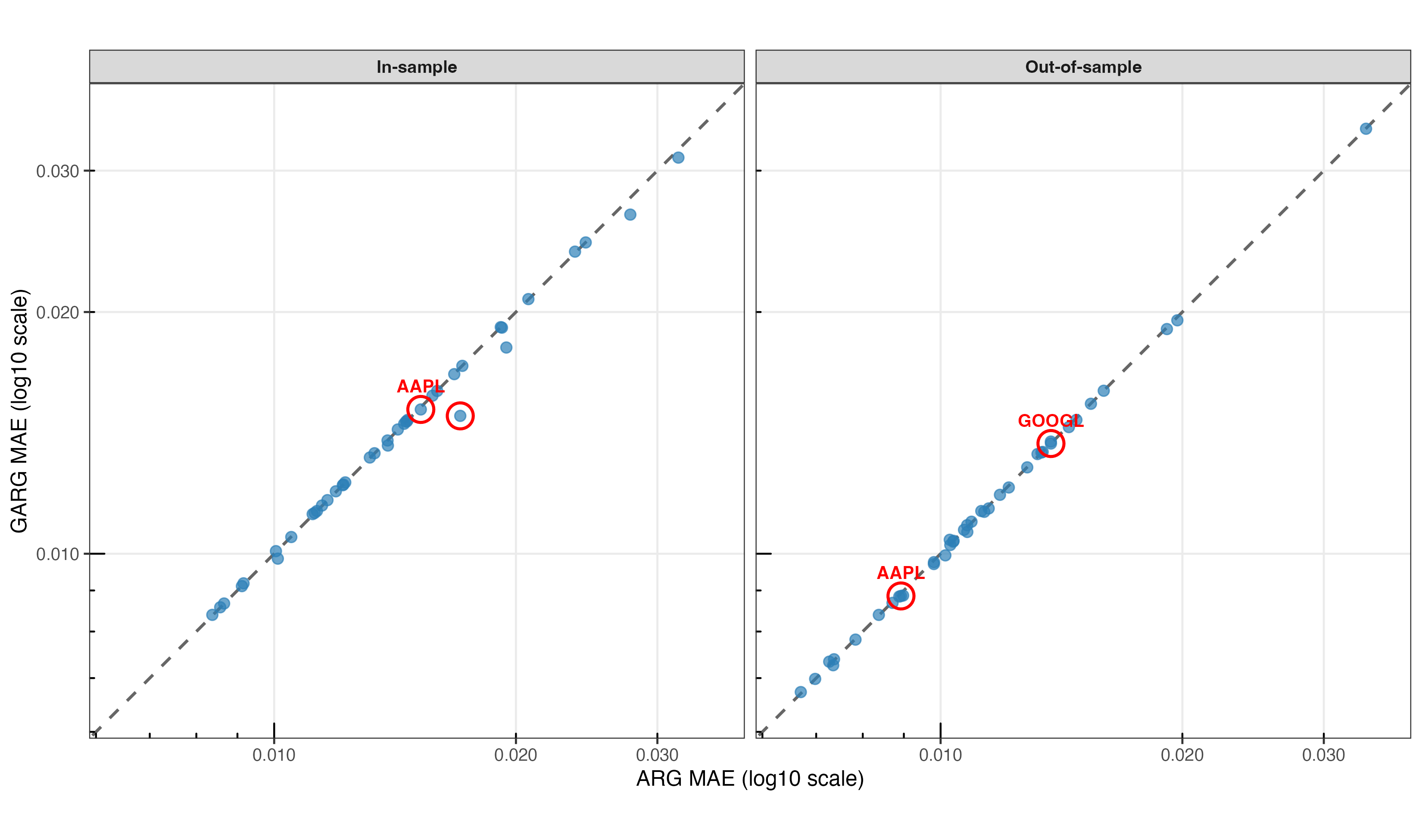}
        \\[3mm]

        \textbf{Volatility QLIKE: In-sample and Out-of-sample}
        \\[-0.5mm]
        \includegraphics[
            width=0.95\textwidth,
            height=0.34\textheight,
            keepaspectratio
        ]{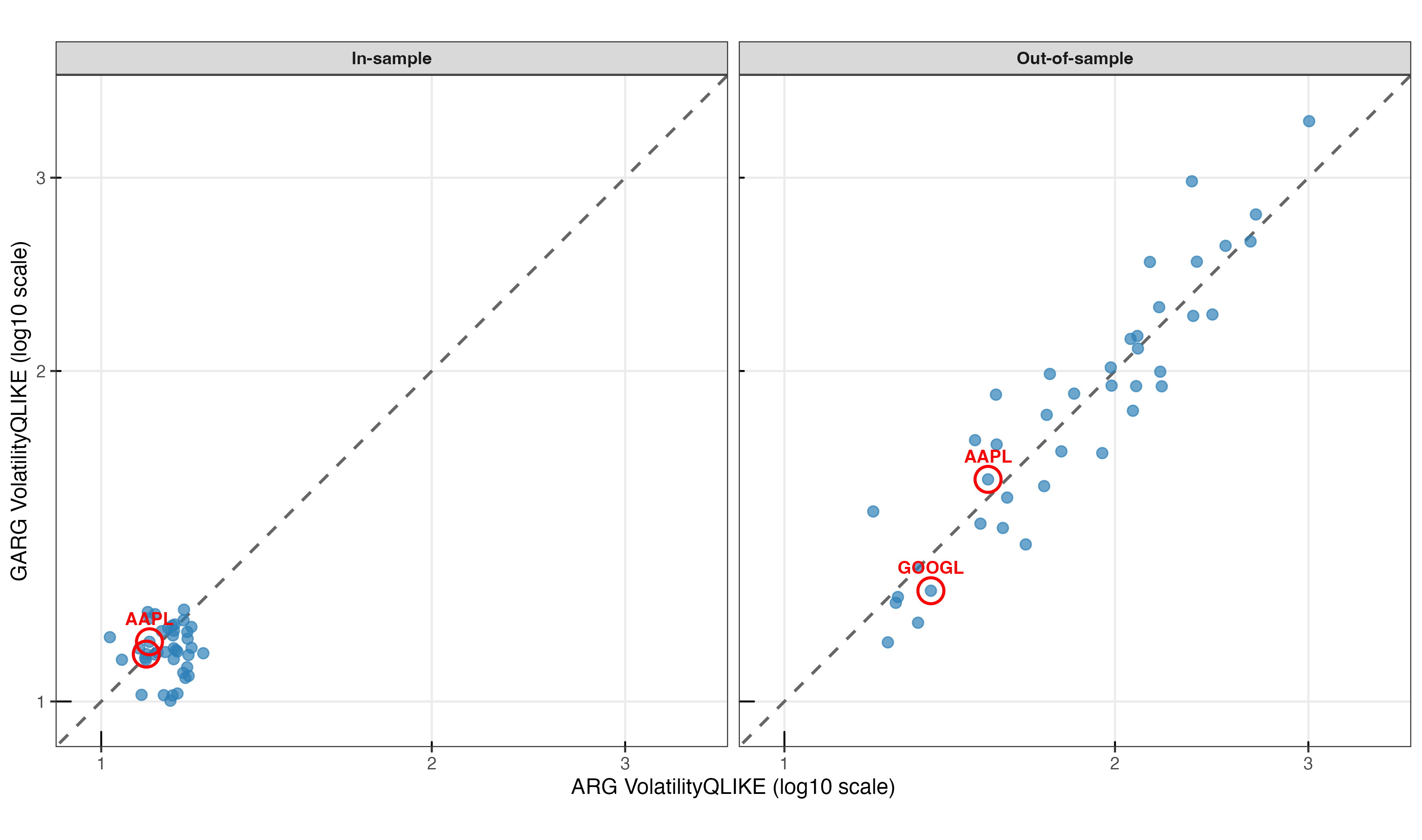}

    \end{tabular}

    \caption{
        Comparison of latent ARG and GARG point-forecast performance.
        ARG values are shown on the horizontal axis and GARG values on the
        vertical axis. Both axes use logarithmic scales. For MAE and
        volatility QLIKE, points below the dashed 45-degree line favor GARG,
        while points above the line favor ARG.
    }
    \label{fig:latent-arg-garg-point}
\end{figure*}

\begin{figure*}[p]
    \centering
    \setlength{\tabcolsep}{0pt}
    \renewcommand{\arraystretch}{1.0}

    \begin{tabular}{c}

        \textbf{CRPS: In-sample and Out-of-sample}
        \\[-0.5mm]
        \includegraphics[
            width=0.95\textwidth,
            height=0.34\textheight,
            keepaspectratio
        ]{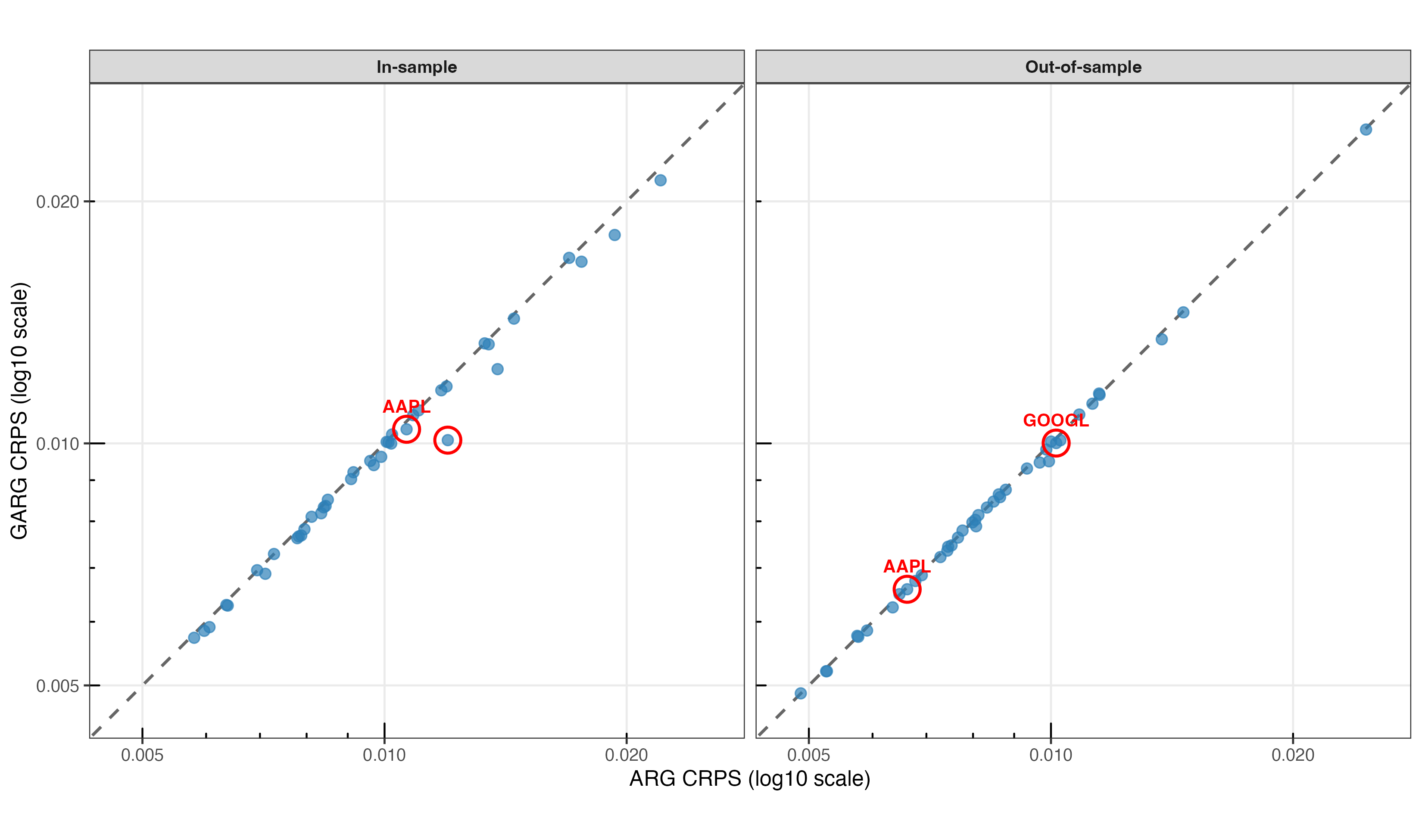}
        \\[3mm]

        \textbf{95\% Coverage: In-sample and Out-of-sample}
        \\[-0.5mm]
        \includegraphics[
            width=0.95\textwidth,
            height=0.34\textheight,
            keepaspectratio
        ]{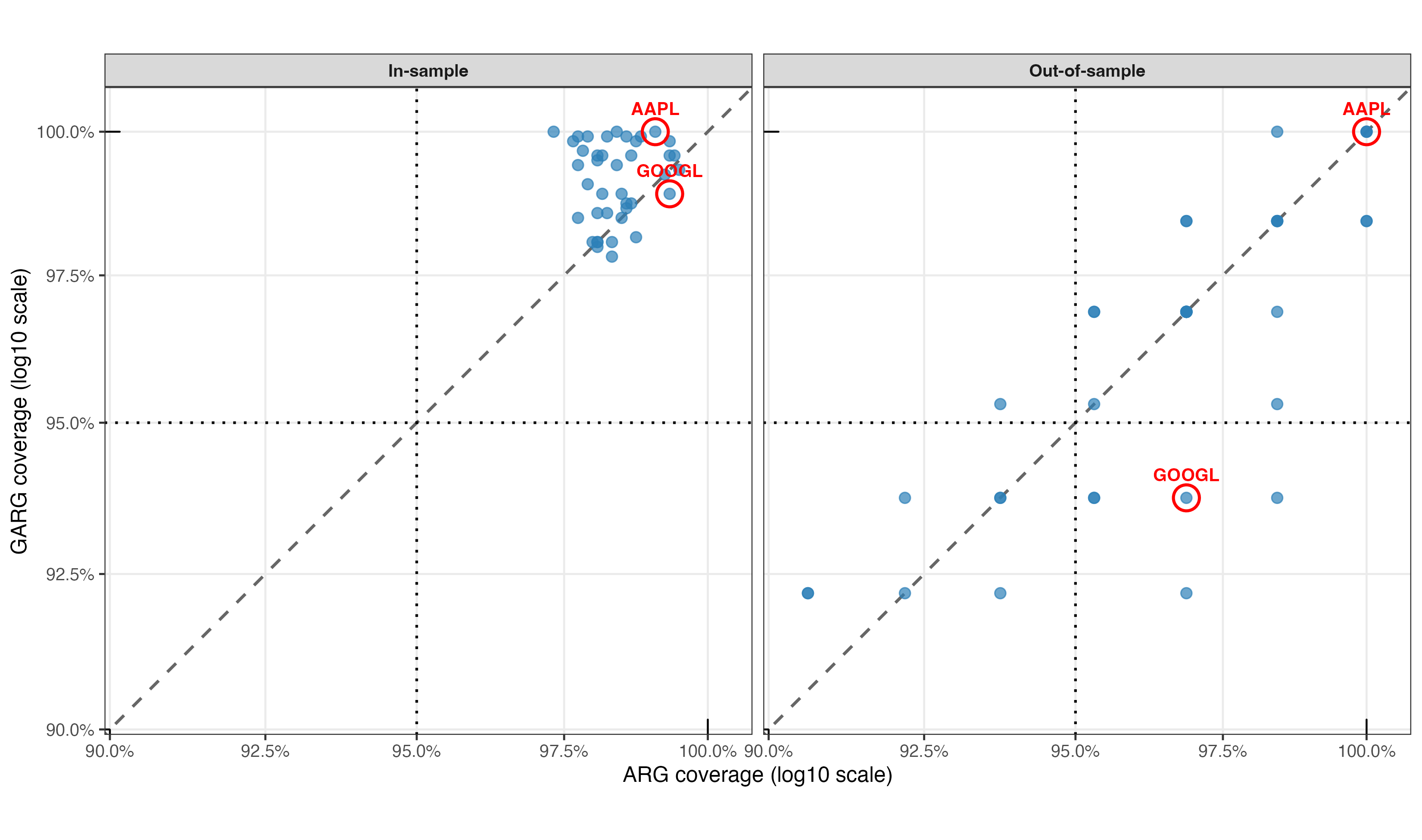}

    \end{tabular}

    \caption{
        Comparison of latent ARG and GARG distributional-forecast
        performance. ARG values are shown on the horizontal axis and GARG
        values on the vertical axis. Both axes use logarithmic scales. For
        CRPS, points below the dashed 45-degree line favor GARG. For coverage,
        performance is determined by proximity to the nominal 95\% level.
    }
    \label{fig:latent-arg-garg-distributional}
\end{figure*}

\end{document}